\documentclass[11pt]{amsart}
\usepackage{amsmath,amssymb,amsthm}
\usepackage{graphicx}
\usepackage[margin=1in]{geometry}

\numberwithin{equation}{section}
\theoremstyle{plain}
\newtheorem{theorem}{Theorem}[section]
\newtheorem{lemma}[theorem]{Lemma}
\newtheorem{proposition}[theorem]{Proposition}
\newtheorem{corollary}[theorem]{Corollary}
\newtheorem{remark}[theorem]{Remark}
\newenvironment{plain}{\begin{quote}\small\textbf{In plain English.}\ }{\end{quote}}
\newcommand{\hS}{\hat S}
\newcommand{\hpsi}{\hat\psi}
\newcommand{\tr}{\tilde r}
\newcommand{\tc}{\tilde c}
\newcommand{\ts}{\tilde\sigma}
\newcommand{\Cp}{\overline{\mathbb C_+}}
\newcommand{\cH}{\mathcal H}
\newcommand{\hl}{\hat\lambda}
\newcommand{\rad}{\mathrm{rad}}
\newcommand{\cT}{\mathcal T}
\DeclareMathOperator{\re}{Re}
\DeclareMathOperator{\im}{Im}
\DeclareMathOperator{\supp}{supp}
\DeclareMathOperator{\trace}{tr}
\newcommand{\br}{\mathrm{br}}
\newcommand{\Mt}{\widetilde M}
\DeclareMathOperator{\sgn}{sgn}
\DeclareMathOperator{\sech}{sech}
\DeclareMathOperator{\diag}{diag}

\begin{document}

\title[The focusing NLS non-homogeneous Robin problem]{Near integrability and long time asymptotics for the focusing NLS non-homogeneous Robin problem}
\author[D.~C. Antonopoulou, A. Chatziafratis, S. Kamvissis]{D.~C. Antonopoulou$^{\$}$, A. Chatziafratis$^{**}$, S. Kamvissis$^{*}$}
\thanks{$^*$ Mathematics Building, University of Crete, GR--700 13 Heraklion, Greece, and, Institute of Applied and Computational Mathematics, FORTH, GR--711 10 Heraklion, Greece, email: spyros@tem.uoc.gr}
\thanks{$^\$$ Department of Mathematics, University of Athens, Greece, email: danton@math.uoa.gr}
\thanks{$^{**}$ Waseda Research Institute for Science and Engineering, Waseda University, Tokyo, Japan, email: chatziafrati@math.uoa.gr}
\date{}

\begin{abstract}
We present an infinite set of explicit solutions of the integrable focusing NLS equation on the half-line that are rapidly decaying and satisfy a homogeneous Robin condition, but have very different behaviors on the wall $x=0$. We then note that numerical evidence, backed by some rigorous results, suggests a similar phenomenon for the non-homogeneous Robin problem: even under a small, smooth, decaying non-homogeneity the breathers survive at the boundary. We argue that this renders a potential application of the unified transform method to non-homogeneous Robin problems impossible: the method needs the asymptotic form of the boundary values, and these are not determined. We then show that the problem itself is nevertheless tractable. For non-homogeneities that decay, together with their first derivative, exponentially or algebraically faster than $t^{-2}$, the solution is close on $x\ge0$ to a full-line solution with fixed scattering data, which are limits of quantities computed from half-line spectral functions only. The key identity is an explicit Robin symmetry of the $t$-part of the Lax pair at the wall, which makes all boundary terms cancel. Unitarity on the real axis, combined with the Phragm\'en--Lindel\"of principle in the spectral variable, then gives drift bounds uniform in time. The breathers survive as discrete data. The result needs a spectral condition on the limit data: the limit eigenvalues are simple and lie on the imaginary axis, and there are no spectral singularities. This is a condition on the data of the problem, but in general an implicit one, since the limit data depend on the whole evolution. We prove that it holds whenever the same condition, which is then explicit, holds for the initial data and the non-homogeneity is small in an integrated norm; this covers, for $q\ne0$, forcings that vanish at $t=0$ acting on the zero solution or on any Robin breather. The proof uses the linear estimates of Himonas and Mantzavinos for the Robin problem and the known theory of the homogeneous problem. The main text ends with a comment on the sense in which the non-homogeneous problem can be called integrable, in comparison with the perturbation theory of Deift and Zhou.
\end{abstract}

\maketitle

\section{Introduction}
A unified transform theory has been initiated by Fokas about 30 years ago \cite{F} aiming at a generalization of the inverse scattering method (that has been applied to the solution and understanding of the behavior of solutions to initial value problems for completely integrable systems) to initial-boundary value problems. This was a daring idea since generically the abundance of conservation laws that are crucial to the behavior of IVP solutions disappears when boundary terms are introduced. There is of course a special class of boundary conditions that Fokas calls ``linearizable'' where the problem is effectively reduced to an IVP problem. In general however this is not possible. The Fokas method treats the two linear problems (Lax pairs) together and applies inverse scattering ideas to both Lax operators simultaneously without prioritizing one of them (the x-operator).

A complete rigorous investigation \cite{FIS} of the NLS problem on the quarter-plane appeared in 2005, up to any finite time. Linearizable cases have been discovered and a Riemann-Hilbert problem encoding the new inverse scattering method has been presented in the general case. The nonlinear steepest descent is then expected to apply and extract long time \cite{FIS} or semiclassical (\cite{K}, \cite{FK}) asymptotics.

A new problem arises with the implementation of the unified transform theory however. Unlike the usual inverse scattering theory that applies to IVPs, it requires more data than available for a well-posed IBVP\footnote{except of course in the linearizable case; but linearizable cases can be studied with older, more standard methods; usually the IBVP can be extended to the full line}. An effective way of expressing the unknown data in terms of the known data seems to be impossible. This raises two serious problems. Firstly, for any scattering theory to apply one has to work on well-defined function spaces and in particular one has to know about regularity and decay properties of the unknown data\footnote{Decay to zero, or at least to a specific fixed asymptotic expression.}. Second, for any asymptotic formulae to be useful, one needs to know that they somehow change continuously with the physical parameters (e.g.\ $x,t$). For example, long time asymptotics are usually defined on half-lines with constant slope. It is important to know in advance that, say, the leading asymptotics vary continuously as the slope changes. So, some kind of continuity (and not all kinds will do!) is desirable for the map that takes the known data (often initial + Dirichlet) to the unknown ``data'' (e.g.\ Neumann).

Although the Fokas formalism has been studied for many IBVPs, applied to many PDEs, very few systematic studies have tried to address the above issues seriously. In \cite{AK1}, \cite{AK2}, some results concerning the Dirichlet-to-Neumann problem for NLS have been addressed suggesting that the unified transform can be useful in nonlinearizable cases. More recently, the same Dirichlet problem for defocusing NLS with decaying data was treated in \cite{ACK} without the unified transform: the solution is extended to an odd function on the full line, the boundary acts as a localized force, and the ordinary full-line scattering data are followed in time. This bypasses the unknown Neumann data altogether and gives the full long time asymptotics, uniformly up to the boundary $x=0$.

In this work, we consider the Robin problem for focusing NLS, with a non-homogeneous Robin condition. Although the homogeneous case is linearizable and can be studied with either a continuation to the full line \cite{DP} or via unified transform ideas \cite{LL}, there is (literally!) a barrier in the non-linearizable case. Namely, very nice smooth decaying data can give rise to a huge class of different quasi-periodic behaviors (for the solution) at the boundary $x=0$. Now, while a unified transform with decaying Dirichlet and Neumann traces is possible, and conceivable even with exponential or ``finite-gap'' periodic traces, it looks hopeless when a continuum of different Dirichlet and Neumann arise (as we will see) and small changes in the given data give rise to different (quasi-periodic) behaviors of the boundary data.\footnote{Kamvissis, Shepelsky and Zielinski \cite{KSZ} have considered the Robin problem for fNLS with oscillating initial data; similar phenomena are expected in that case.}

The obstruction concerns a transform built from the boundary values, not the problem itself. In Section~\ref{sec:reduction} we show that for non-homogeneities decaying fast enough a different idea works. We subtract from the solution an explicit function, supported near the wall, that carries the non-homogeneity. The remainder satisfies the homogeneous Robin condition, and the non-homogeneity reappears as a force in the equation, acting only near the wall. We then follow in time the Lee--Lenells scattering data of the remainder, computed from half-line spectral functions only. The boundary terms cancel identically because the new problem satisfies the homogeneous Robin condition: at the wall, the $t$-part of the Lax pair satisfies $T(-k)N(k)=N(k)T(k)$ with $N$ constant. This cancellation in the forced problem is due to Degasperis, Manakov and Santini \cite{DMS02,DMS}: for the boundary condition considered here they
derived, formally and leaving the discrete spectrum aside, an evolution equation for a combination of the $x$-scattering matrix at $k$ and at $-k$ in which only the given non-homogeneity appears, and they noted its use for small non-homogeneities and for large times.
What we add is a rigorous setting, the discrete spectrum (the zeros of $\Delta$ and the norming constants), uniform-in-time estimates, and the resulting theorem on long-time behaviour; see Remark~\ref{rem:DMS}. The data therefore drift only through a localized forcing, by an amount bounded uniformly in time by its size, and, under a spectral condition on the limit, they converge. On $x\ge0$ the solution is then close to a full-line solution with the limit data, and its asymptotics, including the quasi-periodic behaviour at the wall, follow from the full-line theory \cite{BJM} used in \cite{LL}. No information about the boundary values is needed, and the continuum of wall behaviours is simply a continuum of discrete spectral data.

\subsection*{Some terminology}
\begin{itemize}
\item \emph{IVP, IBVP.} An initial value problem is posed on the whole line, with the solution given at $t=0$. An initial-boundary value problem is posed on the half-line $x>0$, with the solution given at $t=0$ and one condition imposed at the ``wall'' $x=0$.
\item \emph{Dirichlet, Neumann and Robin conditions.} They prescribe, respectively, the value $u(0,t)$, the slope $u_x(0,t)$, or a combination $u_x(0,t)+q\,u(0,t)$. The condition is \emph{homogeneous} if the prescribed function is zero. The functions $u(0,t)$ and $u_x(0,t)$ are called the Dirichlet and Neumann \emph{traces} of the solution.
\item \emph{Lax pair.} A pair of linear systems, one in $x$ and one in $t$, whose compatibility is equivalent to the nonlinear equation. Inverse scattering on the line uses the $x$-system: it replaces the solution at a fixed time by \emph{scattering data}, which evolve in an explicit way. The unified transform uses the $t$-system at the wall as well, and for this it needs both traces for all $t>0$.
\item \emph{Linearizable.} A boundary condition for which the missing trace can be eliminated, so that the problem is as explicit as one on the line. The homogeneous Robin condition is of this kind.
\item \emph{Soliton, breather.} A soliton is a localized wave that keeps its shape. A soliton of zero speed stays where it is while its phase rotates; several of them at the same place produce a wave that pulsates in time, a ``breather''.
\item \emph{Quasi-periodic.} A superposition of oscillations with finitely many basic frequencies. If the frequencies are not rationally related, the function never repeats.
\end{itemize}

\subsection*{How to read this paper}
Section~2 contains the explicit examples and the obstruction for the unified transform. Section~\ref{sec:idea} explains the reduction to the full line without proofs; it begins with a short account of how the equation is solved on the whole line. Section~\ref{sec:reduction} contains the precise statements; each result is followed by a short summary headed ``In plain English''. Only a few short proofs are given there. Section~\ref{sec:num} reports a numerical experiment. Section~\ref{sec:int} compares the result with the perturbation theory of Deift and Zhou \cite{DZ} and of McKean and Shatah \cite{MKS}, and says in what sense the forced problem is nearly integrable; the Conclusion follows it. Appendix~\ref{app:notation} lists the notation, Appendix~\ref{app:facts} the standard facts that are used, Appendix~\ref{app:proofs} contains the longer proofs, Appendix~\ref{app:wp} proves the well-posedness statements (Lemmas~\ref{lem:lin} and \ref{lem:wp}), and Appendix~\ref{app:dense} states and proves the density of the generic conditions (Proposition~\ref{prop:dense}).

\section{NLS and the $N$-soliton}
We consider the focusing NLS equation, with given initial data and a simple inhomogeneous Robin condition:
\begin{equation}\label{eq:robin}
iu_t+u_{xx}+2|u|^2u=0\ \ (x>0,\ t>0),\quad u_x(0,t)+q\,u(0,t)=h(t),\quad u(x,0)=u_0(x),
\end{equation}
with $q\in\mathbb R$. The homogeneous case $h(t)=0$ is famously known to be integrable and to have soliton solutions. We present a specific formula below.

The equation is \emph{focusing}: the nonlinear term pulls the wave together, and this is what makes solitons possible. The boundary condition prescribes a combination of the slope and the value of $u$ at the wall. For $q=0$ it is a Neumann condition, and the Dirichlet condition is the limit $q\to\infty$. The function $h$ is the non-homogeneity, or forcing: it describes how the wall is driven from outside.

\subsection{The full-line $N$-soliton}
Let $\zeta_j=i\eta_j$ with $\eta_1>\dots>\eta_N>0$, and let $c_j\in\mathbb R\setminus\{0\}$. Put
\[
\theta_j=-i\zeta_jx-2i\zeta_j^2t,\qquad v_j=\bigl(c_je^{\theta_j},\,e^{-\theta_j}\bigr),\qquad M_{jk}=\frac{\overline{v_{j1}}v_{k1}+\overline{v_{j2}}v_{k2}}{\zeta_k-\overline{\zeta_j}},
\]
and define the reflectionless $N$-breather \cite{Y1}, \cite{Y2} (throughout, $u$ denotes a general solution of \eqref{eq:robin} and $u^{\br}$ this explicit breather)
\begin{equation}\label{eq:breather}
u^{\br}(x,t)=2i\sum_{j,k=1}^Nv_{j1}\,(M^{-1})_{jk}\,\overline{v_{k2}}.
\end{equation}
For $N=1$ this is $u^{\br}(x,t)=-2\sgn(c)\,\eta\,\sech\bigl(2\eta x+\log|c|\bigr)\,e^{4i\eta^2t}$. This is a single bump of height $2\eta$ and width about $1/\eta$, centred at $x_0=-\log|c|/(2\eta)$. It does not move. Only its phase rotates, at the frequency $4\eta^2$.

The numbers $\zeta_j$ are the eigenvalues of the associated Zakharov--Shabat operator. By choosing them purely imaginary we ensure that the solitons have zero speed and lie ``on top of each other''. They do oscillate in time, hence the name ``breather''. We write $A_j=2\eta_j$ for the amplitudes and $\omega_j=A_j^2=4\eta_j^2$ for the frequencies. Since $\zeta_k-\overline{\zeta_j}=i(\eta_j+\eta_k)$, $iM$ is a Gram matrix with kernel $1/(\eta_j+\eta_k)$, which is positive definite. Hence $\det M\ne0$ for every $x$, $t$.

\subsection{The half-line $N$-soliton}
Restricted to $x>0$, $u^{\br}$ solves \eqref{eq:robin} with $h=0$ in the following cases \cite{BB}:
\begin{itemize}
\item $q=0$ and $c_j=\pm1$; the Robin condition degenerates into a Neumann condition.
\item $q\ne0$, $|q|<2\eta_j$ for all $j$, with $c_j=\pm\bigl(\frac{2\eta_j+q}{2\eta_j-q}\bigr)^{(-1)^{N+1}/2}$, the signs being arbitrary.
\end{itemize}
We call these solutions \emph{Robin $N$-breathers}; for $N=0$, $u^{\br}\equiv0$.

For $N=1$ the second case can be checked by hand. With $\gamma=\log|c|$ we have $u^{\br}_x/u^{\br}=-2\eta\tanh(2\eta x+\gamma)$, so the homogeneous Robin condition at $x=0$ reads $\tanh\gamma=q/(2\eta)$, that is, $c^2=(2\eta+q)/(2\eta-q)$. So the boundary condition fixes where the bump sits: its centre $x_0=-\gamma/(2\eta)$ is behind the wall if $q>0$ and inside the half-line if $q<0$. Its value at the wall is
\[
u^{\br}(0,t)=\mp\sqrt{A^2-q^2}\;e^{iA^2t},\qquad A=2\eta,
\]
a pure oscillation of constant amplitude and frequency $A^2$.

The trace $u^{\br}(0,\cdot)$ is exactly quasi-periodic, with frequencies in the $\mathbb Z$-module generated by $\omega_1,\dots,\omega_N$. Indeed, at $x=0$, $v_{j1}=c_je^{i\omega_jt/2}$ and $v_{j2}=e^{-i\omega_jt/2}$. With $D=\diag(e^{i\omega_jt/2})$ we have $M=D\Mt D^{-1}$, where
\[
\Mt_{jk}=\frac{c_jc_k\,e^{i(\omega_k-\omega_j)t}+1}{i(\eta_j+\eta_k)},\qquad\text{hence}\qquad u^{\br}(0,t)=2i\sum_{j,k=1}^Nc_j\,e^{i\omega_jt}\,(\Mt^{-1})_{jk}.
\]
The matrix $i\Mt=D^{-1}(iM)D$ is positive definite for arbitrary values of the phases, so $u^{\br}(0,t)$ is a rational function of the $e^{i\omega_jt}$ with non-vanishing denominator, and all its frequencies are of the form $\sum_jn_j\omega_j$ with $n_j\in\mathbb Z$ and $\sum_jn_j=1$. For $N=2$ the spectrum of the trace is contained in the set of lines $\omega_1+n(\omega_1-\omega_2)$, $n\in\mathbb Z$.

There is no decaying radiation term\footnote{There are solutions of the Robin problem \cite{LL} where the Dirichlet trace is only asymptotically quasi-periodic.} because the data are reflectionless. So the quasi-periodicity is exact for all $t\ge0$. If the $\omega_j$ are rationally independent, the trace has $N$ independent frequencies. Since the $\eta_j$ are arbitrary, there are different smooth, exponentially decaying data that give different frequency sets of any size.

\begin{plain}
A Robin $N$-breather is $N$ stationary solitons sitting on top of each other at the wall. Each one contributes its own ``tone'' $\omega_j=4\eta_j^2$ to what is observed at the wall, and the nonlinearity adds combination tones. The observer at the wall hears this chord for ever; it does not die out. Which chord it is depends on the numbers $\eta_j$, that is, on the initial data, and the data can be changed continuously. So the long-time behaviour of the boundary values is not one fixed function, nor one of a finite list: it is any member of a continuous family.
\end{plain}

\begin{remark}
The above elementary example shows that (in any reasonable sense) the map taking the data for the IBVP (initial data and the constant $q$) to the Dirichlet trace is very unstable in terms of long time asymptotics. Small changes in (the parameters of) the initial data can give non-decaying changes in the Dirichlet trace.
\end{remark}

\begin{remark}
If $h$ is not zero the problem is non-linearizable in the sense of \cite{FIS}. Numerical evidence, backed by some rigorous results, suggests that the phenomenon described above persists: even under a small, smooth, decaying perturbation $h$, breathers survive at the boundary, and the Dirichlet trace remains asymptotically quasi-periodic, with frequencies that depend on the data. The present paper proves part of this. If the initial datum is a Robin breather with $q\ne0$ and the non-homogeneity vanishes at $t=0$ and is small in the norm $\|h\|_{\cH}$ of \eqref{eq:hyp}, then by Corollary~\ref{cor:small} and Theorem~\ref{thm:main} the solution approaches, uniformly on the half-line, a full-line solution whose solitons are stationary at the wall, with eigenvalues close to those of the breather and depending on the data, and possibly one additional stationary soliton with eigenvalue near $i|q|/2$ and small norming constant, hence small on $x\ge0$ (Remark~\ref{rem:exc}); so the breathers survive. The quasi-periodic behaviour of the Dirichlet trace then follows from the known asymptotics of that full-line solution, which we quote in Theorem~\ref{thm:main}(iii). Non-homogeneities that are small only pointwise, or do not vanish at $t=0$, are not covered. Any scattering theory for the boundary values requires a fixed asymptotic $t$-behavior, and here there is instead a continuum of different asymptotically quasi-periodic behaviors. Hence the unified transform method is inapplicable to the non-homogeneous Robin problem; see \cite{ACK2}.
\end{remark}

\section{The idea of the reduction}\label{sec:idea}
This section explains, without proofs, why the forced problem can be reduced to a problem on the full line although the unified transform is not available. The precise statements are in Section~\ref{sec:reduction}.

\subsection{Background: how the equation is solved on the whole line}
\emph{A linear model.} Consider first the linear equation $iu_t+u_{xx}=0$ on the whole line. The Fourier transform $\hat u(\kappa,t)=\int e^{-i\kappa x}u(x,t)\,dx$ turns it into $i\hat u_t=\kappa^2\hat u$, so
\[
\hat u(\kappa,t)=e^{-i\kappa^2t}\,\hat u(\kappa,0).
\]
Each Fourier coefficient only rotates, by an explicit phase. To solve the equation one transforms the initial data, multiplies by the phase, and transforms back. The long-time behaviour, decay like $t^{-1/2}$, is read off from the oscillatory integral.

\emph{The nonlinear equation.} The focusing NLS equation on the whole line is solved by a nonlinear version of the same three steps. It rests on the following fact. There are two linear systems of ordinary differential equations for a $2\times2$ matrix $\psi(x,t,k)$,
\[
\psi_x=X\psi,\qquad\psi_t=\mathcal T\psi,\qquad X=-ik\sigma_3+\begin{pmatrix}0&u\\-\bar u&0\end{pmatrix},\qquad\sigma_3=\begin{pmatrix}1&0\\0&-1\end{pmatrix},
\]
where $\mathcal T$ is an explicit matrix built from $k$, $u$ and $u_x$, and $k$ is a complex parameter. The two systems can be solved together exactly when $u$ solves NLS. This pair is called the \emph{Lax pair}; the first system is its $x$-part and the second its $t$-part.

\emph{The transform.} Fix a time $t$ and look only at the $x$-part. Where $u$ is small, far to the right, its solutions are the plane waves $e^{\pm ikx}$. The solution that equals such plane waves at $x=+\infty$ is called the \emph{Jost solution}. Following it to the other end of the line, one records how much of each wave arrives. This gives the \emph{scattering data} of $u(\cdot,t)$:
\begin{itemize}
\item a function $a(k)$, the inverse of the transmission coefficient, analytic in the upper half-plane, and a \emph{reflection coefficient} $r(k)$ for real $k$. For small $u$, $r$ is essentially the Fourier transform of $u$, with $\kappa=2k$. It describes the part of the solution that behaves like a linear wave, the \emph{radiation}.
\item the zeros $\xi_j$ of $a$ in the upper half-plane, finitely many in the cases we consider, each with a complex number $c_j$ called its \emph{norming constant}. Each zero is one \emph{soliton}, a localized wave that keeps its shape. The imaginary part of $\xi_j$ gives its amplitude and the real part its velocity; a zero on the imaginary axis is a soliton that stands still. The constant $c_j$ gives its position and phase. Solitons have no counterpart in the linear model.
\end{itemize}

\emph{The evolution.} Using the $t$-part of the Lax pair one finds that, when $u$ solves NLS, the function $a$ and its zeros do not change in time, and
\[
r(k,t)=e^{4ik^2t}r(k,0),\qquad c_j(t)=e^{4i\xi_j^2t}c_j(0).
\]
This is the analogue of $\hat u(\kappa,t)=e^{-i\kappa^2t}\hat u(\kappa,0)$.

\emph{The inverse transform.} The function $u(\cdot,t)$ is recovered from its scattering data by solving a \emph{Riemann--Hilbert problem}: one looks for a matrix function of $k$, analytic off the real axis, whose values from above and from below the axis differ by a factor built from $r$, with poles at the $\xi_j$ determined by the $c_j$. The long-time behaviour is read off from this problem, by a method that plays the role of stationary phase: the solution splits into its solitons plus radiation that decays like $t^{-1/2}$.

\subsection{What a wall does}
On the half-line $x\ge0$ one can still define, at each time, a Jost solution coming from $x=+\infty$. The natural data are now its values at the wall $x=0$; this is the matrix that is called $\hS$ in Section~\ref{sec:reduction}. The $t$-part of the Lax pair gives its evolution:
\[
\partial_t\hS=T\,\hS,\qquad T=\text{the matrix }\mathcal T\text{ at }x=0 .
\]
Here is the difficulty. The matrix $T$ contains both $u(0,t)$ and $u_x(0,t)$. A well-posed problem prescribes only one relation between them, here $u_x+qu=h$. So the evolution of the data is not explicit.

\emph{The unified transform} deals with this by treating the boundary values $u(0,t)$ and $u_x(0,t)$, for all $t>0$, as functions to be transformed in the time variable. Like a Fourier transform in time, this can only be set up if one knows how these functions behave as $t\to\infty$: that they decay, or that they approach one known oscillation. Section~2 indicates that for the Robin problem they approach a quasi-periodic function whose frequencies are not known in advance and vary continuously with the data. This is the obstruction.

\emph{The transform in the space variable has no such difficulty.} At each fixed time the solution is a decaying function of $x$, whatever happens at the wall. So we use only the $x$-part of the Lax pair, as on the full line, and we follow its scattering data in time. What must be understood is how these data move, although $T$ is not known.

\subsection{Why the homogeneous Robin condition is special: a linear model}
Take again the linear equation $iu_t+u_{xx}=0$, now on $x\ge0$ with $u_x(0,t)+qu(0,t)=0$. A plane wave $e^{-i\kappa x}$ travelling towards the wall is reflected:
\[
e^{-i\kappa x}+\rho(\kappa)\,e^{i\kappa x}\quad\text{satisfies the Robin condition if}\quad\rho(\kappa)=\frac{i\kappa-q}{i\kappa+q}.
\]
The wall turns the wave number $-\kappa$ into $\kappa$ and multiplies the wave by a fixed factor $\rho(\kappa)$, which does not depend on time or on the solution. So the problem is solved by a Fourier-type transform that combines the coefficients at $\kappa$ and at $-\kappa$ with the weight $\rho$. With $\kappa=2k$ the factor is
\[
\rho=\frac{2k+iq}{2k-iq}.
\]
The nonlinear problem has the same structure. The $t$-part of the Lax pair at the wall, taken at $k$ and at $-k$, is related by the constant matrix
\[
N(k)=\begin{pmatrix}2k+iq&0\\0&-(2k-iq)\end{pmatrix},\qquad T(-k)\,N(k)=N(k)\,T(k),
\]
whenever $u_x(0,t)+qu(0,t)=0$ (Lemma~\ref{lem:robin}). Its entries are the numerator and the denominator of $\rho$. Because of this relation, the combination
\[
\Omega(k)=\hS(-k)^{-1}\,N(k)\,\hS(k)
\]
does not feel $T$ at all: in $\partial_t\Omega$ the two terms containing $T$ cancel. The unknown boundary values have disappeared. This is what ``linearizable'' means for the homogeneous Robin condition, and it underlies the solution of that problem by Lee and Lenells \cite{LL}. The same combination was used by Degasperis, Manakov and Santini \cite{DMS02,DMS}, who observed that in the non-homogeneous problem its evolution contains the given non-homogeneity only. From $\Omega$ they read off scattering data of the same kind as on the full line; these are listed in Table~\ref{tab:data}. The function $\Delta(k)$ takes the place of $a(k)$.

\begin{table}[ht]
\caption{The scattering data of the half-line Robin problem \cite{LL}.}\label{tab:data}
\begin{tabular}{p{0.2\textwidth}p{0.38\textwidth}p{0.32\textwidth}}
\hline
Object&What it describes&Evolution without forcing\\\hline
$\Delta(k)$&plays the role that the coefficient $a(k)$ plays on the full line&constant\\
zeros $\xi_j$ of $\Delta$, $\im\xi_j>0$&solitons; a zero $i\eta$ on the imaginary axis is a stationary one, with basic frequency $4\eta^2$ at the wall&constant\\
$r(k)$, $k$ real&reflection coefficient: the radiation, which disperses&explicit phase $e^{4ik^2t}$\\
$c_j$&norming constants: position and phase of each soliton&explicit phase $e^{4i\xi_j^2t}$\\\hline
\end{tabular}
\end{table}

\subsection{The steps for the forced problem}
Now let $h\ne0$. The relation $T(-k)N=NT(k)$ fails, because it uses $u_x+qu=0$. The proof restores it and then deals with the consequences.
\begin{enumerate}
\item \emph{Move the forcing into the equation.} Choose a fixed smooth function $\varphi(x)$ that vanishes for $x\ge1$ and satisfies $\varphi'(0)+q\varphi(0)=1$. Put
\[
v(x,t)=u(x,t)-h(t)\varphi(x).
\]
Then $v_x(0,t)+qv(0,t)=h-h=0$: the new function satisfies the \emph{homogeneous} Robin condition at every time. In exchange it no longer solves NLS exactly, but
\[
iv_t+v_{xx}+2|v|^2v=G,
\]
where the force $G$ vanishes for $x\ge1$ and is as small as $h$ and $h'$. For $x\ge1$ nothing has changed: $v=u$.
\item \emph{Use the scattering data of the homogeneous problem.} At each time $t$ compute from $v(\cdot,t)$ the matrix $\Omega$ and the data of Table~\ref{tab:data}. If $G$ were zero they would evolve as in the table.
\item \emph{The boundary terms still cancel.} The relation $T(-k)N=NT(k)$ is an identity between matrices at one instant. It needs the homogeneous Robin condition at that instant, and nothing else. So it holds for $v$. When $\Omega$ is differentiated in time, the terms with the unknown wall values cancel as before. What remains comes from $G$ alone:
\[
\partial_t\Omega=K(-k)\,\Omega-\Omega\,K(k),\qquad K=\text{an integral of }G\text{ over }0\le x\le1\text{ against Jost solutions.}
\]
\item \emph{The data drift slowly, uniformly in time.} We need $|K|\le C\,(\text{size of }G)$ with a constant that does not depend on $t$, although the solution may be large and has evolved for a long time. For real $k$ this is automatic. The matrix $X$ of the $x$-part is then anti-Hermitian, so the Jost solutions are unitary matrices: they have constant length, however large $v$ is. This is a feature of the focusing equation. So the data move at a speed bounded by the size $g(t)$ of the force, with an additional factor $1+t$ for the norming constants (Proposition~\ref{prop:drift}).
\item \emph{The data converge.} As $h$ decays, the total drift $\int_0^\infty g(t)\,dt$ is finite. So $\Delta$ converges to a limit $\Delta_\infty$. If $\Delta_\infty$ has no real zeros and simple zeros on the imaginary axis, then the zeros, the reflection coefficient and the norming constants, with their explicit phases removed, converge as well (Corollary~\ref{cor:limit}).
\item \emph{Return to the solution.} The limit data are the scattering data of a solution $U$ of NLS on the full line. At a late time $t$, the data of $v(\cdot,t)$ and the data of $U(\cdot,t)$ differ by the drift that is still to come, which is small. The inverse transform is stable: close data give close functions (Proposition~\ref{prop:lip}). Hence $u$ and $U$ are close on $x\ge0$, at a rate determined by the decay of $h$ (Theorem~\ref{thm:main}(ii)).
\end{enumerate}

\subsection{What the result says}
After the forcing has died out, the solution on the half-line is, up to a small error, a solution $U$ of the focusing NLS equation on the whole line: stationary solitons at the wall, of the same kind as those that make up the breathers of Section~2, plus radiation that disperses. The parameters of the solitons are the limits $\xi_{j,\infty}$. They depend on the whole history of the forcing and cannot be read off from the data. This is the same continuum of wall behaviours that blocks the unified transform. For the reduction it is harmless, because the boundary values are never used: a different frequency at the wall is simply a different zero of $\Delta_\infty$.

The result is proved under two main hypotheses. The forcing must decay fast enough, see \eqref{eq:hyp}. The limit data must satisfy a spectral condition, discussed in Remark~\ref{rem:hyp}. The limit data are determined by $u_0$ and $h$, so this is a condition on the data of the problem; but it is implicit, because the limit data depend on the whole evolution and cannot in general be computed from $u_0$ and $h$ without solving the problem. For small forcing the condition becomes explicit: it follows from the same condition on the spectral function of the initial datum alone (Corollary~\ref{cor:small}).

\section{Decaying non-homogeneity: reduction to the full line}\label{sec:reduction}
The unified transform needs, as input, the asymptotic form of the unknown boundary values. Section~2 indicates that these can be any of a continuum of quasi-periodic functions, so this input is not available. We now show that it is not needed. When $h$ decays fast enough, the solution is, on $x\ge0$ and up to a small error, the solution of a full-line-type Riemann--Hilbert problem with fixed data. These data are limits of quantities computed from half-line spectral functions only. The breathers appear only as discrete spectral data.

\subsection{Two ingredients}\label{sec:ingredients}
\emph{Finite-time well-posedness.} Let $h\in C^1([0,T])$, $u_0\in H^2(\mathbb R_+)$ and $u_0'(0)+qu_0(0)=h(0)$. A \emph{strong solution} of \eqref{eq:robin} on $[0,T']$ is a function $u\in C([0,T'];H^2(\mathbb R_+))\cap C^1([0,T'];L^2(\mathbb R_+))$ with $u(0)=u_0$ that satisfies the equation in $L^2(\mathbb R_+)$ for every $t$ and the boundary condition for every $t$. We use the following four statements, to which we refer as (WP).
\begin{itemize}
\item[(1)] There is a unique strong solution on $[0,\tau]$, where $\tau\in(0,T]$ depends only on $q$, $T$ and a bound for $\|u_0\|_{H^2}+\|h\|_{C^1}$.
\item[(2)] The strong solution can be continued, as a strong solution, as long as its $H^1$ norm stays bounded.
\item[(3)] Near a strong solution that exists on $[0,T']$, strong solutions depend Lipschitz continuously on $(u_0,h)$, in the norms of $H^1(\mathbb R_+)$ and $W^{1,1}(0,T')$, with a constant depending on $T'$ and on that solution.
\item[(4)] The same holds for the time-reversed problem: if $u$ is a strong solution on $[0,T_0]$ with boundary datum $h$, then $\overline{u(x,T_0-t)}$ is a strong solution with boundary datum $\overline{h(T_0-t)}$. The complex conjugation is essential, and it preserves the Robin condition because $q$ is real.
\end{itemize}
The local well-posedness of the Robin problem in $H^s(\mathbb R_+)$, $1/2<s\le5/2$, $s\ne3/2$, for every real $q$ and with boundary data in $H^{(2s-1)/4}(0,T)$, is the theorem of Himonas and Mantzavinos \cite[Theorem 1.1]{HM}. Their solution is defined as a fixed point of an integral map, and it is not shown there in which sense it satisfies the equation and the boundary condition. Since we differentiate the solution in time, we need strong solutions. In Lemmas~\ref{lem:lin} and \ref{lem:wp} of Appendix~\ref{app:wp} we therefore prove (1) to (4), using the linear estimates of \cite{HM} for $s=1$ and $s=2$ and repeating their contraction argument. Statements (1) and (2) are used in Lemma~\ref{lem:apriori}; Lemma~\ref{lem:reg} is formulated for strong solutions; (3) is used only in Proposition~\ref{prop:dense}, and (4) in Propositions~\ref{prop:weakrobin} and \ref{prop:dense}. For the Dirichlet problem the corresponding statements are in \cite[Corollary 3.18]{BSZ}.

\emph{The spectral function of Lee and Lenells.} For data $u_0\in H^{1,1}(\mathbb R_+)=\{f\in L^2:\ f_x,\,xf\in L^2\}$ let $a(k),b(k)$, $\im k\ge0$, be the half-line spectral functions of \cite{LL}: $(b,a)^T$ is the value at $x=0$ of the second column of the solution of the $x$-part of the Lax pair normalized by $e^{ikx}(0,1)^T$ as $x\to\infty$. The asymptotics of the homogeneous Robin problem are governed by \cite[(2.4)]{LL}
\begin{equation}\label{eq:Delta}
\Delta(k)=(2k-iq)\,a(k)\overline{a(-\bar k)}-(2k+iq)\,b(k)\overline{b(-\bar k)}\qquad\text{(focusing case)},
\end{equation}
which satisfies $\overline{\Delta(-\bar k)}=-\Delta(k)$ and $\Delta(k)=2k+O(1)$ \cite{LL}. On the imaginary axis,
\begin{equation}\label{eq:Deltaiy}
\Delta(iy)=i\bigl[(2y-q)|a(iy)|^2-(2y+q)|b(iy)|^2\bigr],\qquad y>0.
\end{equation}
Three elementary consequences: (a) $\Delta(-iq/2)=0$ iff $a(-iq/2)=0$ (when $q<0$); (b) if $\Delta(iy)=0$ and $y\ne-q/2$ then $a(iy)\ne0$, since otherwise also $b(iy)=0$, and $(b,a)$ would be the value at $x=0$ of a non-trivial solution of a linear ODE; (c) every zero $iy$ of $\Delta$ on $i\mathbb R_+$ has $y\ge|q|/2$. Indeed, at a zero the two terms in \eqref{eq:Deltaiy} are equal. If $y<|q|/2$ they have opposite signs, so both vanish, and then $a(iy)=b(iy)=0$, which is impossible as in (b). If $y=|q|/2$, one of the two terms vanishes, hence both, so $b(iq/2)=0$ when $q>0$ and $a(-iq/2)=0$ when $q<0$. We call $i|q|/2$ the \emph{exceptional point}.

\subsection{A priori bounds}
Throughout this section we are in the focusing case ($\lambda=-1$ in the notation of \cite{LL}), $q\ne0$, and
\begin{equation}\label{eq:hyp}
h\in C^1([0,\infty)),\qquad\|h\|_{\cH}:=\int_0^\infty(1+t)\bigl(|h(t)|+|h'(t)|\bigr)\,dt<\infty.
\end{equation}
Exponential decay is a special case. The initial datum is $u_0\in H^2(\mathbb R_+)$ with $xu_0\in L^2$, compatible with the boundary condition: $u_0'(0)+qu_0(0)=h(0)$. All results of this section are stated for such data.

\emph{Regularity.} By (WP) the solution is a strong solution on every interval on which it exists, and by Lemma~\ref{lem:apriori} it exists for all times. Several computations below differentiate in time quantities for which this regularity is not obviously enough: the energy, the weighted norm, the Jost solution, and its $k$-derivative. They are written as formal computations in the proofs, and they are justified, for exactly this class of solutions, in Lemma~\ref{lem:reg} of Appendix~\ref{app:proofs}.

\begin{lemma}\label{lem:apriori}
The solution of \eqref{eq:robin} is global, and $\sup_{t\ge0}\|u(t)\|_{H^1(\mathbb R_+)}\le C$, where $C$ depends on $\|u_0\|_{H^1}$, $q$ and $\|h\|_{W^{1,1}}$. Moreover $xu(t)\in L^2$ for every $t$.
\end{lemma}
The proof is in Appendix~\ref{app:proofs}.

\begin{plain}
The forcing puts mass and energy into the system through the wall, but only a bounded amount in total, because $h$ and $h'$ are integrable in time. So the solution stays bounded in the energy norm for all time, whatever its size. In the focusing case the energy is not positive, so it does not bound $\|u_x\|$ by itself; the proof uses the mass and the inequality $\int_0^\infty|u|^4\,dx\le C\|u\|^3\|u_x\|$ to control the negative term.
\end{plain}

\subsection{From the boundary condition to a force, and the spectral functions at the wall}
Fix $\varphi\in C_c^\infty([0,1))$ with $\varphi'(0)+q\varphi(0)=1$, and put $v=u-h\varphi$. Then
\[
iv_t+v_{xx}+2|v|^2v=G,\qquad v_x(0,t)+qv(0,t)=0,
\]
with $G=-ih'\varphi-h\varphi''-2(|u|^2u-|v|^2v)$. Thus $\supp G(t)\subset[0,1]$, and by Lemma~\ref{lem:apriori},
\[
g(t):=\|G(t)\|_{H^1}\le C\bigl(|h|+|h'|\bigr)(t).
\]

\begin{plain}
Subtracting $h\varphi$ moves the non-homogeneity from the boundary condition into the equation. The new unknown $v$ satisfies the homogeneous Robin condition at every time, and feels instead an external force $G$ that lives in $0\le x\le1$ and is as small as $h$ and its first derivative. For $x\ge1$, $u=v$.
\end{plain}
Let $\psi(x,t,k)$ be the Jost solution of the $x$-part $\psi_x=(-ik\sigma_3+Q)\psi$, $Q=\begin{pmatrix}0&v\\-\bar v&0\end{pmatrix}$, normalized by $\psi\sim e^{-ikx\sigma_3}$ as $x\to+\infty$. Its first and second columns extend analytically to $\mathbb C_-$ and $\mathbb C_+$ respectively. Put
\[
\hpsi=\psi\,e^{-2ik^2t\sigma_3},\qquad\hS(t,k)=\hpsi(0,t,k).
\]
The second column of $\psi(0,t,k)$ is $(b,a)^T(k;t)$, the half-line spectral functions of $v(\cdot,t)$ in the sense of \cite{LL} and Section~\ref{sec:ingredients}.

\begin{lemma}[two bounds]\label{lem:two}
For $y\ge0$:
\begin{itemize}
\item if $k\in\mathbb R$, then $\psi(y,t,k)\in SU(2)$;
\item if $k\in\Cp$, then $|\psi_2(y,t,k)|\le\sqrt2$;
\item if $k\in\overline{\mathbb C_-}$, then $|\psi_1(y,t,k)|\le\sqrt2$.
\end{itemize}
Moreover, the transfer matrix $\Phi(0,y,t,k)$ from $y$ to $0$ satisfies $|\Phi|\le C_E$ for $y\in[0,1]$ and $k$ in a compact set $E$, uniformly in $t$.
\end{lemma}
\begin{proof}
For real $k$, $-ik\sigma_3+Q\in\mathfrak{su}(2)$. The function $m_2=\psi_2e^{-iky}$ is analytic and bounded in $\mathbb C_+$ (for fixed $t$, $v(t)\in L^1$), its components have modulus at most $1$ on $\mathbb R$, and it tends to $e_2$ at infinity. By the Phragm\'en--Lindel\"of principle the components are bounded by $1$ in $\mathbb C_+$, and $|e^{iky}|\le1$ there. The same argument applies to $\psi_1$ in $\mathbb C_-$. The bound on $\Phi$ is Gronwall's inequality on $[0,1]$, using $\sup|v|\le C\|v\|_{H^1}$ and Lemma~\ref{lem:apriori}.
\end{proof}

\begin{plain}
The Jost solutions are the waves of frequency $k$ after they have passed through $v$. For real $k$ their size is exactly preserved, however large $v$ is and however long it has evolved. This is special to the focusing equation, where the matrix of the $x$-system is anti-Hermitian. In the half-plane where a column is analytic, its entries are no larger than on the real axis. None of these bounds contains a constant that depends on $t$, and this is the source of all uniformity in time below.
\end{plain}

\begin{lemma}[evolution at the wall]\label{lem:wall}
Let $T(t,k)$ be the $t$-part of the Lax pair evaluated at $x=0$:
\[
T=\begin{pmatrix}-2ik^2+i|v(0)|^2&2kv(0)+iv_x(0)\\-(2k\bar v(0)-i\bar v_x(0))&2ik^2-i|v(0)|^2\end{pmatrix},
\]
and let $R=\begin{pmatrix}0&-iG\\-i\bar G&0\end{pmatrix}$. Then, for $j=1,2$ and $k$ in the domain of $\psi_j$,
\[
\partial_t\hS_j(t,k)=T(t,k)\hS_j(t,k)-F_j(t,k),\qquad F_j(t,k)=\int_0^1\Phi(0,y,t,k)R(y,t)\hpsi_j(y,t,k)\,dy.
\]
For real $k$ this reads $\partial_t\hS=T\hS-\hS K$, with $K=\int_0^1\hpsi^{-1}R\hpsi\,dy$. The matrices $T(t,k)$ and $K(t,k)$ are anti-Hermitian for real $k$.
\end{lemma}
\begin{proof}
Let $X=-ik\sigma_3+Q$, and let $\cT$ be the $t$-part with $(v,v_x)$ at the point $x$. For the forced equation, $v_t=iv_{xx}+2i|v|^2v-iG$, so $X_t-\cT_x+[X,\cT]=R$. Put $W=\hpsi_t-\cT\hpsi$. Then $W_x=XW+R\hpsi$, and $W\to0$ as $x\to\infty$ (for complex $k$, in the sense that $W_1e^{ikx}\to0$ and $W_2e^{-ikx}\to0$, each in the domain of its column), because $\hpsi\sim e^{-i(kx+2k^2t)\sigma_3}$ and $\cT\to-2ik^2\sigma_3$ there. Hence
\[
W(x)=-\int_x^\infty\Phi(x,y)R(y)\hpsi(y)\,dy,
\]
and the formula follows at $x=0$, column by column. (The differentiation of $\hpsi$ in $t$ is justified in Lemma~\ref{lem:reg}(iii).) For real $k$ the matrices $T$ and $R$ are anti-Hermitian, as one sees from their entries: the diagonal of $T$ is purely imaginary, and in each matrix the lower-left entry is minus the conjugate of the upper-right one. Then $K$ is anti-Hermitian too, because $\hpsi$ is unitary.
\end{proof}

\begin{plain}
$\hS$ collects the values at the wall of the Jost solutions, with the free oscillation removed. Without a force, $\hS$ would evolve by the matrix $T$, which contains only the wall values $v(0,t)$ and $v_x(0,t)$. The force adds the terms $F_j$. They are integrals over $0\le y\le1$ and are of the size of $G$.
\end{plain}

\begin{lemma}[Robin symmetry]\label{lem:robin}
Let $N(k)=\diag\bigl(2k+iq,\,-(2k-iq)\bigr)$. If $v_x(0,t)+qv(0,t)=0$, then $T(t,-k)N(k)=N(k)T(t,k)$. Consequently
\[
\Omega(t,k):=\hS(t,-k)^{-1}N(k)\hS(t,k)\quad(k\in\mathbb R)\qquad\text{satisfies}\qquad\partial_t\Omega=K(t,-k)\,\Omega-\Omega\,K(t,k),
\]
and, for $k\in\Cp$,
\[
\partial_t\det\bigl[\hS_1(t,-k),N(k)\hS_2(t,k)\bigr]=-\det\bigl[F_1(t,-k),N\hS_2(t,k)\bigr]-\det\bigl[\hS_1(t,-k),NF_2(t,k)\bigr].
\]
\end{lemma}
\begin{proof}
With $v_x(0)=-qv(0)$, the off-diagonal entries of $T(t,k)$ are $(2k-iq)v(0)$ and $-(2k+iq)\bar v(0)$. Those of $T(t,-k)$ are $-(2k+iq)v(0)$ and $(2k-iq)\bar v(0)$, and the diagonals agree. Conjugation by $N(k)$ multiplies the $(1,2)$ entry by $-(2k+iq)/(2k-iq)$ and the $(2,1)$ entry by its inverse, which gives the identity.

The evolution of $\Omega$ is now a direct computation. By Lemma~\ref{lem:wall}, $\partial_t\hS(k)=T(k)\hS(k)-\hS(k)K(k)$, and the same at $-k$. The derivative of an inverse matrix is $\partial_t(A^{-1})=-A^{-1}(\partial_tA)A^{-1}$, so
\[
\partial_t\bigl[\hS(-k)^{-1}\bigr]=-\hS(-k)^{-1}T(-k)+K(-k)\,\hS(-k)^{-1}.
\]
The product rule for $\Omega=\hS(-k)^{-1}N\hS(k)$, with $N$ constant, gives
\[
\partial_t\Omega=\hS(-k)^{-1}\bigl[-T(-k)N+NT(k)\bigr]\hS(k)+K(-k)\,\Omega-\Omega\,K(k).
\]
The bracket contains all the terms with $T$, that is, all the unknown wall values. It vanishes by the identity just proved, and the stated formula remains. For the determinant, the $T$-terms give
\[
\det[T(-k)\hS_1,N\hS_2]+\det[\hS_1,T(-k)N\hS_2]=\trace T(-k)\cdot\det[\cdots]=0.
\]
The phases $e^{\mp2ik^2t}$ of $\hS_1(-k)$ and $\hS_2(k)$ cancel in the determinant.
\end{proof}

This is the linearizability of the homogeneous Robin condition, made explicit. It holds at each instant at which the boundary condition is homogeneous, whether or not $v$ solves the unforced equation. So the boundary terms disappear identically, and only the forcing $R$ remains.

\begin{plain}
The matrix $T$ contains the unknown wall values, so we cannot compute how $\hS$ itself evolves. But the combination $\Omega$ of $\hS$ at $k$ and at $-k$ does not see $T$ at all: its evolution involves only the force. This is how the homogeneous Robin problem becomes solvable, and it remains true here because $v$ satisfies the homogeneous condition at each instant.
\end{plain}
\begin{remark}[Relation to the work of Degasperis, Manakov and Santini]\label{rem:DMS}
In \cite[Section 4]{DMS} the boundary condition is $a_1u(0,t)+a_2u_x(0,t)=f(t)$, which is ours with $a_2=1$, $a_1=q$, $f=h$. With $S(k,t)$ the $x$-scattering matrix of the half-line and $A(k)=a_1I+2ika_2\sigma_3$, they introduce
$\tilde S(k,t)=A(k)^{-1}S(-k,t)^{-1}A(k)S(k,t)$ and obtain \cite[(4.3)]{DMS}
\[
\tilde S_t=2ik^2[\sigma_3,\tilde S]+4k\,A(k)^{-1}S(-k,t)^{-1}F(t)S(k,t),
\]
where $F(t)$ is the off-diagonal matrix built from $f(t)$. The unknown boundary values do not appear. The construction is presented already in \cite{DMS02}; we quote the formulas from \cite{DMS}. Our $\Omega$ is the analogue of $\tilde S$, with $N(k)$ in the place of $A(k)$, and Lemma~\ref{lem:robin} is the analogue of this equation; conventions and normalizations differ.
The derivation in \cite{DMS02,DMS} is formal and for rapidly decaying data. Their evolution equation is obtained before any assumption on the spectrum is made, so it holds whether or not there are eigenvalues.
The assumption that no poles occur in the upper half-plane is made only in their next step, the recovery of $S$ from $\tilde S$ by a Riemann--Hilbert problem \cite[p.~235]{DMS}. Consequently \cite{DMS02,DMS} contain nothing on solitons at the wall:
the breathers of Section~2, their quasi-periodic traces, and the motion of eigenvalues and norming constants under the non-homogeneity are not considered there. They point out that $f=0$ gives the linearizable case, that the formulation is useful when $f$ is small, and that it gives access to the behaviour for large times when $f$ decays.
The differences here are the following. We first move the non-homogeneity into a force supported in $0\le x\le1$, so that the function $v$ satisfies the homogeneous condition at every instant; then the data of Lee and Lenells \cite{LL} and their Riemann--Hilbert problem apply to $v(\cdot,t)$ as they stand, and the forcing term $K$
is bounded using unitary Jost solutions. We work in the spaces of Section~\ref{sec:ingredients}, include the zeros of $\Delta$ and the norming constants, prove the drift estimates of Proposition~\ref{prop:drift} uniformly in time, and deduce Theorem~\ref{thm:main}.
\end{remark}

\begin{lemma}[the Lee--Lenells data in terms of $\Omega$]\label{lem:LL}
Let $\Delta(k;t)$ be \eqref{eq:Delta} computed from $(a,b)(\cdot;t)$, and let $r(k;t)$ be given by \cite[(2.3)]{LL}; the norming constants are defined in (iii). Then:
\begin{itemize}
\item[(i)] $\Delta(k;t)=-\det\bigl[\hS_1(t,-k),N(k)\hS_2(t,k)\bigr]$ for $k\in\Cp$, and $\Delta(k;t)=-\Omega_{22}(t,k)$ for $k\in\mathbb R$;
\item[(ii)] $\tr(k;t):=e^{-4ik^2t}r(k;t)=-\overline{\Omega_{12}(t,k)}/\Omega_{22}(t,k)$ for $k\in\mathbb R$;
\item[(iii)] let $N^\flat(k)=\diag\bigl(2k-iq,\,-(2k+iq)\bigr)$, so that $N^\flat N=(4k^2+q^2)I$. At every zero $\xi$ of $\Delta(\cdot;t)$ in $\mathbb C_+$ there is a number $\hl$ with $N^\flat(\xi)\hS_1(t,-\xi)=\hl\,\hS_2(t,\xi)$. If the zero is simple we put
\[
\tc:=\frac{\hl}{\dot\Delta(\xi;t)}.
\]
If $a(\xi)\ne0$, then $\tc=c\,e^{-4i\xi^2t}$, where $c$ is the norming constant of \cite[(2.10)]{LL}. If $\xi=iy$ lies on $i\mathbb R_+$, then $|\hl|=\sqrt{4y^2-q^2}$. In particular $\tc=0$ exactly when $\xi$ is the exceptional point $i|q|/2$.
\end{itemize}
In particular, by Lemma~\ref{lem:robin}, for $h\equiv0$ all of $\Delta$, $\tr$, the zeros $\xi_j$ and the $\tc_j$ are constant in $t$.
\end{lemma}
The proof is in Appendix~\ref{app:proofs}.

\begin{plain}
The scattering data of Table~\ref{tab:data} are read off from $\Omega$ and from the determinant in (i). Without forcing, $\Delta$ and its zeros do not move, and $r$ and the $c_j$ only rotate by explicit phases. The quantities $\tr$ and $\tc_j$ are $r$ and $c_j$ with these phases removed, so they are constant without forcing.
\end{plain}

\subsection{Drift of the data}
\begin{proposition}\label{prop:drift}
Let $\ts(t)=\bigl(\tr(\cdot;t),\{\xi_j(t),\tc_j(t)\}\bigr)$. Then:
\begin{itemize}
\item[(a)] For every compact $E\subset\Cp$, $\sup_E|\partial_t\Delta(k;t)|\le C_Eg(t)$, and $|\partial_t\Delta(k;t)|\le C(1+|k|)g(t)$ for $k\in\mathbb R$.
\item[(b)] Let $c>0$. At every time $t$ at which $|\Delta(k;t)|\ge c(1+|k|)$ for all real $k$, we have
\[\|\partial_t\tr(\cdot;t)\|_{L^\infty(\mathbb R)}\le Cg(t),\]
with $C$ depending on $c$.
\item[(c)] Let $\delta>0$. At every time $t$ at which the zeros $\xi_j(t)$ of $\Delta(\cdot;t)$ in $\mathbb C_+$ lie on $i\mathbb R_+$ and satisfy $|\xi_j(t)|\le1/\delta$ and $|\dot\Delta(\xi_j(t);t)|\ge\delta$, we have $|\dot\xi_j(t)|\le Cg(t)$ and $|\partial_t\tc_j(t)|\le C(1+t)g(t)$, with $C$ depending on $\delta$.
\item[(d)] Suppose that the condition of (b) holds at every time of an interval $[t_1,t_2]$ or $[t_1,\infty)$. Then for $t$ in this interval
\[\|\partial_t\tr(\cdot;t)\|_{L^1\cap L^2(\mathbb R)}+\|k\,\partial_t\tr(\cdot;t)\|_{L^2(\mathbb R)}\le Cg(t),\qquad\|\partial_k\partial_t\tr(\cdot;t)\|_{L^2(\mathbb R)}\le C(1+t)g(t),\]
where the constant in the second bound depends also on $\|\partial_k\tr(\cdot;t_1)\|_{L^2}$. (The first bound holds at every single time at which the condition of (b) holds.)
In particular $\|\partial_t\tr(\cdot;t)\|_{H^{1,1}(\mathbb R)}\le C(1+t)g(t)$.
\end{itemize}
All constants are independent of $t$.
\end{proposition}
The proof is in Appendix~\ref{app:proofs}.

\begin{plain}
These are speed limits. Each piece of the scattering data moves at a rate bounded by the size $g(t)$ of the force at that time, times a constant that does not grow with $t$. For the norming constants and for the $k$-derivative in (d) there is one additional factor $1+t$. It comes from differentiating the explicit phases $e^{\pm2ik^2t}$ in $k$ and, in (d), also from the growth of the $k$-derivative of the Jost matrix.
\end{plain}

\begin{corollary}\label{cor:limit}
Suppose that $\Delta_\infty:=\lim\Delta(\cdot;t)$ has no real zeros, and that its zeros in $\mathbb C_+$ are simple and lie on $i\mathbb R_+$. Then $\ts(t)\to\ts_\infty$. More precisely, there is $t_0$ such that for all $t\ge t_0$,
\[
\|\tr(t)-\tr_\infty\|_{L^1\cap L^\infty}+|\xi_j(t)-\xi_{j,\infty}|\le C\int_t^\infty g(s)\,ds,\qquad|\tc_j(t)-\tc_{j,\infty}|\le C\int_t^\infty(1+s)g(s)\,ds.
\]
Moreover $\tr_\infty\in H^{1,1}$. For $t\ge t_0$ the function $\Delta(\cdot;t)$ has no real zeros, and it has as many zeros in $\mathbb C_+$ as $\Delta_\infty$; they are simple and lie on $i\mathbb R_+$. (Without the assumption that the zeros lie on $i\mathbb R_+$, the statements about $\Delta$ and $\tr$ remain true, except of course the location of the zeros on $i\mathbb R_+$; only the bounds for $\xi_j$ and $\tc_j$, which come from Proposition~\ref{prop:drift}(c), use it.)
\end{corollary}
\begin{proof}
By (a), $\Delta(\cdot;t)$ converges locally uniformly on $\Cp$, and on $\mathbb R$ with weight $(1+|k|)^{-1}$. In fact the convergence is uniform on all of $\Cp$ with this weight. Here is the proof. Put $F_t(k)=\Delta(k;t)/(k+i)$ and fix $s<t$.
\begin{itemize}
\item $F_t$ is analytic in $\mathbb C_+$ and continuous on $\Cp$, because $a(\cdot;t)$ and $b(\cdot;t)$ are, and $k\mapsto-\bar k$ maps $\Cp$ to itself.
\item $F_t$ is bounded on $\Cp$, uniformly in $t$. By Lemma~\ref{lem:two}, $|a|\le1$ and $|b|\le1$ on $\Cp$, so by \eqref{eq:Delta} $|\Delta(k;t)|\le2(2|k|+|q|)\le C|k+i|$.
\item On the real axis, by (a) and $1+|k|\le\sqrt2\,|k+i|$,
\[
|F_t(k)-F_s(k)|\le\frac1{|k+i|}\int_s^t|\partial_\tau\Delta(k;\tau)|\,d\tau\le C\int_s^tg(\tau)\,d\tau,\qquad k\in\mathbb R .
\]
\item A function that is bounded and analytic in $\mathbb C_+$ and continuous on $\Cp$ is bounded in $\mathbb C_+$ by its supremum on $\mathbb R$ (the Phragm\'en--Lindel\"of principle). Applied to $F_t-F_s$, this gives $\sup_{\Cp}|F_t-F_s|\le C\int_s^tg(\tau)\,d\tau$.
\end{itemize}
Since $g$ is integrable, $F_t$ is a Cauchy family in the supremum norm on $\Cp$. So it converges uniformly on $\Cp$ to a limit $F_\infty=\Delta_\infty/(k+i)$, with $\sup_{\Cp}|F_t-F_\infty|\le C\int_t^\infty g(\tau)\,d\tau$. Consequently $F_\infty$ is analytic in $\mathbb C_+$, continuous on $\Cp$, and tends to $2$ at infinity, like each $F_t$.

Since $F_\infty$ has no real zeros and tends to $2$, it is bounded away from $0$ on $\mathbb R$. So for $t\ge t_0$ the closed curves $F_t(\mathbb R\cup\{\infty\})$ and $F_\infty(\mathbb R\cup\{\infty\})$ have the same winding number about $0$, and by the argument principle $\Delta(\cdot;t)$ and $\Delta_\infty$ have the same number of zeros in $\mathbb C_+$. By Rouch\'e's theorem, for $t\ge t_0$ there is exactly one zero of $\Delta(\cdot;t)$, and it is simple, in a small disc about each zero of $\Delta_\infty$. As the numbers agree, there is no other zero. A disc centred on $i\mathbb R_+$ is invariant under $k\mapsto-\bar k$; by the symmetry $\overline{\Delta(-\bar k)}=-\Delta(k)$, if $\xi$ is the zero in such a disc then so is $-\bar\xi$, and uniqueness forces $\xi=-\bar\xi\in i\mathbb R_+$. The zeros $\xi_j(t)$ stay in these discs, and $\dot\Delta(\xi_j(t);t)\to\dot\Delta_\infty(\xi_{j,\infty})\ne0$ by the Cauchy estimates. So the hypotheses of (b)--(d) hold for $t\ge t_0$, with some $c>0$ and $\delta>0$. Integrate (b)--(d), using $\int_0^\infty(1+t)g(t)\,dt<\infty$, which holds by \eqref{eq:hyp}.
\end{proof}

\begin{plain}
Bounded speeds and a force that is integrable in time, with the weights in \eqref{eq:hyp}, give a finite total displacement: the data converge. The limit data are what remains when the wall has stopped acting. They are not known in advance; they depend on the whole history of $h$.
\end{plain}

\subsection{Lipschitz dependence of the inverse problem}
For data $\sigma=(r,\{\xi_j,c_j\})$ let $m_\sigma(x,t,k)$ solve the Riemann--Hilbert problem \cite[(2.8), (2.9)]{LL}: the jump $\begin{pmatrix}1+|r|^2&\bar re^{-2i\theta}\\re^{2i\theta}&1\end{pmatrix}$ on $\mathbb R$, residue conditions at $\xi_j,\bar\xi_j$, $m\to I$ at infinity, and $\theta=kx+2k^2t$. Put $u_\sigma=2i\lim_{k\to\infty}k(m_\sigma)_{12}$. We write $\sigma_\infty(t)$ for $\ts_\infty$ evolved freely to time $t$. The residue condition at a zero $\xi_j$ is
\[
\operatorname*{Res}_{k=\xi_j}m(k)=\lim_{k\to\xi_j}m(k)\begin{pmatrix}0&0\\c_je^{2i\theta(\xi_j)}&0\end{pmatrix},
\]
and the condition at $\bar\xi_j$ follows from the symmetry $m(k)=\sigma_2\overline{m(\bar k)}\sigma_2$. If $c_j=0$ the condition says that there is no pole at $\xi_j$; such a zero does not contribute to $m_\sigma$ or to $u_\sigma$.

\begin{lemma}[reconstruction at a fixed time]\label{lem:rep}
Fix $t\ge0$. Suppose that $\Delta(\cdot;t)$ has no real zeros and that its zeros $\xi_j$ in $\mathbb C_+$ are simple. Let $\sigma(t)=(r,\{\xi_j,c_j\})$ with $r=e^{4ik^2t}\tr$ and $c_j=e^{4i\xi_j^2t}\tc_j$, where $\tr$ and $\tc_j$ are given by Lemma~\ref{lem:LL}. For $x\ge0$ and $k\in\mathbb C_+$ put
\[
M(x,k)=\Bigl(\Phi(x,0,t,k)\,N^\flat(k)\,\psi_1(0,t,-k)\,\frac{e^{ikx}}{\Delta(k;t)}\,,\ \psi_2(x,t,k)\,e^{-ikx}\Bigr),
\]
where $\Phi(x,0,t,k)$ is the transfer matrix of the $x$-part from $0$ to $x$, and put $M(x,k)=\sigma_2\overline{M(x,\bar k)}\sigma_2$ for $k\in\mathbb C_-$. Then $M(x,\cdot)=m_{\sigma(t)}(x,0,\cdot)$, and consequently
\[
v(x,t)=u_{\sigma(t)}(x,0)\qquad(x\ge0).
\]
\end{lemma}
The proof is in Appendix~\ref{app:proofs}. When $a\ne0$ at all the zeros, this is \cite[Theorem 1]{LL} at its initial time. The proof given here does not need that condition, so it covers a zero at the exceptional point as well.

\begin{plain}
At each fixed time the function $v(\cdot,t)$ on the half-line is recovered from the data $\sigma(t)$ by solving a Riemann--Hilbert problem of the same form as on the full line. A zero of $\Delta$ whose norming constant vanishes plays no role in this. We call it a ``ghost soliton'': the zero is present in $\Delta$, but no soliton appears in the solution.
\end{plain}

\begin{lemma}[uniform bound at the limit data]\label{lem:uniform}
Let $r_\infty\in H^{1,1}$, and let $m^{\rad}$ be the solution with data $(r_\infty,\emptyset)$, i.e.\ without poles. Then
\[
\sup_{t\ge0,\ x\in\mathbb R}\|m^{\rad}_\pm(x,t,\cdot)\|_{L^\infty(\mathbb R)}<\infty.
\]
Moreover $m^{\rad}$ is bounded, with bounded $k$-derivative, on compact subsets of $\mathbb C_+$, uniformly in $(x,t)$.
\end{lemma}
The proof is in Appendix~\ref{app:proofs}.

\begin{proposition}\label{prop:lip}
Suppose $\tr_\infty\in H^{1,1}(\mathbb R)$ and the zeros of $\ts_\infty$ are simple and lie on $i\mathbb R_+$; norming constants are allowed to vanish. There are $\epsilon>0$ and $C$ such that the following holds for every $t\ge0$ and every $\sigma=(r,\{\xi_j,c_j\})$ with $r\in H^{1,1}(\mathbb R)$ and the same number of zeros, all on $i\mathbb R_+$, for which the right-hand side below is less than $C\epsilon$:
\[
\sup_{x\ge0}|u_\sigma(x,0)-u_{\sigma_\infty(t)}(x,0)|\le C\Bigl(\|r-r_\infty(t)\|_{L^1\cap L^\infty}+\sum_j\bigl(|\xi_j-\xi_{j,\infty}|+|c_j-c_{j,\infty}(t)|\bigr)\Bigr).
\]
Here the reconstruction is at time $0$. The data $\sigma_\infty(t)=(e^{4ik^2t}\tr_\infty,\{\xi_{j,\infty},e^{4i\xi_{j,\infty}^2t}\tc_{j,\infty}\})$ evolve in time, so that $u_{\sigma_\infty(t)}(x,0)=U(x,t)$.
\end{proposition}
The proof is in Appendix~\ref{app:proofs}.

\begin{plain}
Solving the inverse problem is a stable operation near the limit data: data that are close give solutions that are close, uniformly on $x\ge0$ and uniformly in time. Step 1 of the proof treats the solitons by explicit linear algebra, and Step 2 of the proof treats the radiation by a small-norm argument. Lemma~\ref{lem:uniform} says that the radiation part of the problem stays bounded for all $x$ and $t$; it rests on the same fact as Lemma~\ref{lem:two}, the constant length of the Jost solutions.
\end{plain}

\subsection{The main result}
\begin{theorem}\label{thm:main}
Let $u_0\in H^2(\mathbb R_+)$ with $xu_0\in L^2$ and $u_0'(0)+qu_0(0)=h(0)$. Let $q\ne0$ and assume \eqref{eq:hyp}. Suppose that $\Delta_\infty=\lim_{t\to\infty}\Delta(\cdot;t)$ has no real zeros, and that its zeros in $\mathbb C_+$ are simple and lie on $i\mathbb R_+$. Let $\ts_\infty$ be the limit data of Corollary~\ref{cor:limit} and $U(x,t)=u_{\sigma_\infty(t)}(x,0)$. (If the exceptional point $i|q|/2$ is a zero $\xi_{j,\infty}$ of $\Delta_\infty$, then $\tc_{j,\infty}=0$, because $|\hl_j(t)|=\sqrt{4|\xi_j(t)|^2-q^2}\to0$ by Lemma~\ref{lem:LL}(iii); this zero does not contribute to $U$.) Then:
\begin{itemize}
\item[(i)] $\tr_\infty\in H^{1,1}(\mathbb R)$, and $U$ is the solution of NLS on the whole line, in $C(\mathbb R;H^1(\mathbb R))$, whose scattering data at time $t$ are $\sigma_\infty(t)$ (zeros with vanishing norming constant omitted); it is given by the full-line Riemann--Hilbert problem, and $U(\cdot,t)\in H^{1,1}(\mathbb R)$ for every $t$.
\item[(ii)] For all $t\ge0$,
\[
\sup_{x\ge0}|u(x,t)-U(x,t)|\le C\int_t^\infty(1+s)g(s)\,ds+\|\varphi\|_\infty|h(t)|.
\]
In particular the error is $O\bigl((1+t)e^{-\gamma t}\bigr)$ if $|h|+|h'|\le Ce^{-\gamma t}$, and $O(t^{2-p})$ if $|h|+|h'|\le C(1+t)^{-p}$ with $p>2$.
\item[(iii)] Consequently every asymptotic formula for $U$ on $x\ge0$ holds for $u$, with the additional error of (ii). The long-time asymptotics of $U$ are those of a full-line solution with stationary solitons and radiation \cite{BJM}; in the form used in \cite[Theorem 5]{LL} they are uniform for $x/t$ in compact subsets of $[0,\infty)$, with a radiation term of order $t^{-1/2}$ and an error $O(t^{-3/4})$. So the soliton part of $u$ is determined up to the error of (ii), and the radiation term of $u$ is resolved when the error of (ii) is $o(t^{-1/2})$, for instance when $|h|+|h'|\le C(1+t)^{-p}$ with $p>5/2$.
\end{itemize}
\end{theorem}
The proof is in Appendix~\ref{app:proofs}.

\medskip
\noindent\textbf{The spectral hypothesis is a condition on the data.} The function $\Delta_\infty$ is determined by $(u_0,h)$, so the hypothesis of Theorem~\ref{thm:main} on its zeros is a condition on the data of the problem. It is, however, an implicit condition: $\Delta_\infty$ depends on the whole evolution, and in general the condition cannot be read off from $u_0$ and $h$. There is one important case in which it can. For small forcing, Corollary~\ref{cor:small} below shows that the condition for $\Delta_\infty$ follows from the same condition for $\Delta_0$, and $\Delta_0$ is computed from the initial datum $u_0$ alone. Its three parts are of different nature: the absence of real zeros and the simplicity of the zeros hold on a dense set of data (Proposition~\ref{prop:dense}), whereas the requirement that all zeros lie on the imaginary axis is a genuine restriction, which says that no soliton leaves the wall; see Remark~\ref{rem:hyp}.
\medskip

The function $U$ is defined on the whole line, but on the half-line it remembers the wall.

\begin{proposition}[the limit solution and the Robin condition]\label{prop:weakrobin}
Under the hypotheses of Theorem~\ref{thm:main}, for large $t_1$ let $W_{t_1}$ be the strong solution of the \emph{homogeneous} Robin problem ($h=0$), for all $t\ge0$, that equals $v(\cdot,t_1)$ at time $t_1$. Then $W_{t_1}\to U$ as $t_1\to\infty$, uniformly for $x\ge0$ and for $t$ in bounded sets. Consequently $U$, restricted to $x\ge0$, solves the NLS equation with the homogeneous Robin condition, in the weak sense: for every $\Psi\in C_c^\infty([0,\infty)\times(0,\infty))$ with $\Psi_x(0,t)+q\Psi(0,t)=0$,
\[
\int_0^\infty\!\!\int_0^\infty\Bigl[U\,\overline{(i\Psi_t+\Psi_{xx})}+2|U|^2U\,\overline\Psi\Bigr]\,dx\,dt=0 .
\]
\end{proposition}
\begin{proof}
The state $v(\cdot,t_1)$ is in $H^2$, satisfies the homogeneous Robin condition and has $xv\in L^2$, so by (WP), applied forwards and backwards in time, and Lemma~\ref{lem:apriori} with $h=0$, the solution $W_{t_1}$ exists for all $t\ge0$. It is the solution of the Robin problem with $h\equiv0$ and initial datum $W_{t_1}(\cdot,0)$, which is in $H^2$, satisfies the homogeneous Robin condition, and has $xW_{t_1}(\cdot,0)\in L^2$; so the results of this section apply to it, with $v=W_{t_1}$ and $G=0$. Let $t_1\ge t_0$, the time of Corollary~\ref{cor:limit}, so that $\Delta(\cdot;t_1)$ has no real zeros and its zeros are simple, lie on $i\mathbb R_+$ and are as many as those of $\Delta_\infty$. Without forcing the data do not move: $\Delta$, its zeros and $\tr$ by Lemmas~\ref{lem:robin} and \ref{lem:LL} with $G=0$, and the norming constants by the computation in the proof of Proposition~\ref{prop:drift}(c) with $G=0$. So the data of $W_{t_1}$ are $\ts(t_1)$ at every time, and by Lemma~\ref{lem:rep} $W_{t_1}(x,t)=u_{\sigma^{(1)}(t)}(x,0)$, where $\sigma^{(1)}(t)$ is $\ts(t_1)$ with the phases of time $t$. The zeros are on $i\mathbb R_+$, where $\xi^2$ is real, so the phases have modulus $1$ and $|e^{4i\xi_j(t_1)^2t}\tc_j(t_1)-e^{4i\xi_{j,\infty}^2t}\tc_{j,\infty}|\le|\tc_j(t_1)-\tc_{j,\infty}|+Ct\,|\xi_j(t_1)-\xi_{j,\infty}|$. By Proposition~\ref{prop:lip} and Corollary~\ref{cor:limit}, as in the proof of Theorem~\ref{thm:main}, for all $t\ge0$ and $t_1\ge t_0$ for which the right-hand side below is small enough for Proposition~\ref{prop:lip} to apply,
\[
\sup_{x\ge0}|W_{t_1}(x,t)-U(x,t)|\le C(1+t)\int_{t_1}^\infty(1+s)g(s)\,ds .
\]
For $t\le T$ the condition holds once $t_1$ is large enough, depending on $T$, and the right-hand side tends to $0$ as $t_1\to\infty$, uniformly for $t\le T$. For the strong solution $W=W_{t_1}$, multiply the equation by $\overline\Psi$ and integrate by parts. The boundary terms at $x=0$ are $-W_x\overline\Psi+W\overline{\Psi_x}=W\,\overline{(\Psi_x+q\Psi)}=0$, because $W_x=-qW$ there and $q$ is real. This gives the displayed identity for $W_{t_1}$, and it passes to the uniform limit.
\end{proof}

\begin{plain}
Once the forcing has died out, the half-line solution cannot be told apart, up to an error controlled by what remains of the forcing, from a solution $U$ of the focusing NLS equation on the whole line. This $U$ consists of stationary solitons at the wall plus radiation that disperses. The frequencies heard at the wall are generated by the numbers $4|\xi_{j,\infty}|^2$, and the $\xi_{j,\infty}$ are limits: they cannot be read off from the data without solving the problem. This is the continuum of wall behaviours of Section~2. The reduction never uses the boundary values, so it is not affected by it.

The solution $U$ lives on the whole line, but on $x\ge0$ it is a limit of solutions of the unforced Robin problem, and it satisfies the unforced Robin condition in the weak sense. In this sense the forced problem turns, for large times, into an unforced one. Whether $U$ is smooth enough at the wall for the condition $U_x+qU=0$ to hold pointwise is a question of regularity of $U$, which we do not address.
\end{plain}

\begin{corollary}[small forcing]\label{cor:small}
Let $u_0\in H^2(\mathbb R_+)$ with $xu_0\in L^2$ satisfy the homogeneous Robin condition $u_0'(0)+qu_0(0)=0$, and let $\Delta_0$ be the function \eqref{eq:Delta} of $u_0$. Suppose that $\Delta_0$ has no real zeros, and that its zeros in $\mathbb C_+$ are simple and lie on $i\mathbb R_+$. Then there is $\varepsilon>0$, depending only on $u_0$, $q$ and $\varphi$, such that the following holds for every $h$ with $h(0)=0$ and $\|h\|_{\cH}\le\varepsilon$. For every $t\ge0$ the function $\Delta(\cdot;t)$ has no real zeros, and it has as many zeros in $\mathbb C_+$ as $\Delta_0$, one near each zero of $\Delta_0$; they are simple and lie on $i\mathbb R_+$. The same is true of $\Delta_\infty$. In particular the spectral hypotheses of Theorem~\ref{thm:main} hold.
\end{corollary}
The proof is in Appendix~\ref{app:proofs}.

\begin{plain}
Start from data whose solitons all sit at the wall, and drive the wall gently. What has to be small is the total drive over all time, measured by $\|h\|_{\cH}$, and not only its size at each instant. Then no soliton can be detached from the wall, and the number of zeros of $\Delta$ does not change. The only thing that can happen is that a ghost soliton, a zero at the exceptional point with norming constant $0$, acquires a non-zero norming constant (Remark~\ref{rem:exc}). So in this situation the spectral condition of Theorem~\ref{thm:main} is a consequence of a condition on the initial data, which can be checked. For a large drive we cannot decide in advance whether the condition holds.
\end{plain}

The simplest example is the Robin $1$-breather of Section~2.

\begin{lemma}[the spectral functions of the $1$-breather]\label{lem:onebr}
Let $u_0=u^{\br}(\cdot,0)$ be the Robin $1$-breather with parameter $\eta$, $2\eta>|q|$. Then, for $\im k\ge0$,
\[
a(k)=\frac{2k+iq}{2(k+i\eta)},\qquad b(k)=\frac{-i\,u_0(0)}{2(k+i\eta)},\qquad\Delta_0(k)=(2k+iq)\,\frac{k-i\eta}{k+i\eta}.
\]
\end{lemma}
\begin{proof}
Write $u=u_0$, a real function, and $\tau(x)=\tanh(2\eta x+\gamma)$, $\gamma=\log|c|$, so that $u'=-2\eta\tau u$ and $u^2=4\eta^2(1-\tau^2)$. The second column of the Jost solution is
\[
\psi_2(x,k)=e^{ikx}\left[\begin{pmatrix}0\\1\end{pmatrix}+\frac1{k+i\eta}\begin{pmatrix}-iu(x)/2\\ i\eta\,(\tau(x)-1)\end{pmatrix}\right].
\]
Indeed, the bracket tends to $(0,1)^T$ as $x\to\infty$, and a direct substitution, using the two relations for $u$ and $\tau$, shows that $\psi_2$ solves $\psi_x=(-ik\sigma_3+Q)\psi$. At $x=0$ the Robin condition gives $\tau(0)=q/(2\eta)$ and $u(0)^2=4\eta^2-q^2$. This gives $a$ and $b$. Both satisfy $\overline{a(-\bar k)}=a(k)$ and $\overline{b(-\bar k)}=b(k)$, so by \eqref{eq:Delta}
\[
\Delta_0=(2k-iq)a^2-(2k+iq)b^2=\frac{(2k+iq)\bigl[4k^2+q^2+u(0)^2\bigr]}{4(k+i\eta)^2}=(2k+iq)\,\frac{k-i\eta}{k+i\eta}.\qedhere
\]
\end{proof}

The same structure holds for every $N$.

\begin{proposition}[the function $\Delta$ of the Robin $N$-breathers]\label{prop:Nbr}
Let $q\ne0$ and let $u_0=u^{\br}(\cdot,0)$ be a Robin $N$-breather, $N\ge0$. Then
\[
\Delta_0(k)=\bigl(2k+(-1)^{N+1}iq\bigr)\prod_{j=1}^N\frac{k-i\eta_j}{k+i\eta_j}.
\]
In particular $\Delta_0$ has no real zeros, and its zeros in $\mathbb C_+$ are simple and lie on $i\mathbb R_+$: they are the points $i\eta_j$ and, if $(-1)^Nq>0$, the exceptional point $i|q|/2$.
\end{proposition}
The proof is in Appendix~\ref{app:proofs}.

\begin{remark}[the breathers and the exceptional point]\label{rem:exc}
\begin{itemize}
\item \textup{Small forcing of a breather.} By Proposition~\ref{prop:Nbr}, every Robin $N$-breather satisfies the hypotheses of Corollary~\ref{cor:small}. So for every sufficiently small forcing of a Robin breather, with either sign of $q$, Theorem~\ref{thm:main} holds without any assumption on the limit data. The $N$ solitons of the breather survive in $U$: the limit zero $i\eta_{j,\infty}$ near $i\eta_j$ has a non-zero norming constant, because $|\tc_{j,\infty}|=(4\eta_{j,\infty}^2-q^2)^{1/2}/|\dot\Delta_\infty(i\eta_{j,\infty})|$ and $\eta_{j,\infty}$ is close to $\eta_j>|q|/2$ (the discs in the proof of Corollary~\ref{cor:small} are chosen so as not to contain the point $i|q|/2$ when it is not a zero of $\Delta_0$). The eigenvalues are close to those of the breather, and so are the norming constants: under Corollary~\ref{cor:small} the hypotheses of Proposition~\ref{prop:drift}(c) hold for all $t\ge0$ with one $\delta$, so $|\tc_{j,\infty}-\tc_j(0)|\le C\|h\|_{\cH}$.
\item \textup{The additional zero.} If $(-1)^Nq>0$ there is one more zero, at the exceptional point. Its norming constant is $0$, so it is a ghost soliton: it is not seen in the solution, in agreement with the fact that $u^{\br}$ consists of $N$ solitons. Under forcing this zero can only move up the imaginary axis, by consequence (c) of \eqref{eq:Deltaiy}. If it does, its norming constant is no longer $0$, and $U$ contains one more stationary soliton, with eigenvalue close to $i|q|/2$ and small norming constant.
\item \textup{$N=0$.} For $u_0=0$ we have $a=1$, $b=0$ and $\Delta_0(k)=2k-iq$. If $q>0$ the zero $iq/2$ lies in $\mathbb C_+$, at the exceptional point. It corresponds to the bound state $e^{-qx}e^{iq^2t}$ of the linear problem $iu_t+u_{xx}=0$, $u_x(0,t)+qu(0,t)=0$, here with amplitude zero. A small forcing can excite it, and then $U$ contains one stationary soliton with eigenvalue close to $iq/2$.
\end{itemize}
\end{remark}

\begin{remark}[the spectral hypothesis]\label{rem:hyp}
Theorem~\ref{thm:main} assumes that $\Delta_\infty$ has no real zeros and only simple zeros in $\mathbb C_+$, and that these lie on $i\mathbb R_+$. The first two conditions are often called ``generic'' in scattering theory. Here is what we prove, and what we only expect.
\begin{itemize}
\item \textup{The hypothesis is stable as a property of the function $\Delta_\infty$} (proved). By the argument in the proof of Corollary~\ref{cor:limit}, which uses Rouch\'e's theorem and the symmetry, if $\Delta$ has no real zeros and simple zeros on $i\mathbb R_+$, the same holds for every function with the same symmetry and the same properties (analytic in $\mathbb C_+$, continuous on $\overline{\mathbb C_+}$, equal to $2k+O(1)$ at infinity) that is close enough to it on $\overline{\mathbb C_+}$, in the weighted uniform norm used there. Whether $\Delta_\infty$ depends continuously on the data in general we have not shown; for small forcing $\Delta_\infty$ stays close to $\Delta_0$, which is what the proof of Corollary~\ref{cor:small} uses.
\item \textup{It can fail} (expected). By the symmetry $\overline{\Delta(-\bar k)}=-\Delta(k)$, zeros off the imaginary axis come in pairs $\xi,-\bar\xi$. Along a one-parameter family of data two things can happen at isolated values of the parameter. Two zeros on $i\mathbb R_+$ can collide, form a double zero, and leave the axis as a pair; the corresponding solitons are then no longer stationary. Or a pair can reach the real axis; then $\Delta$ has real zeros, the so-called spectral singularities, and this is how solitons that are not stationary appear or disappear. Each event is one real condition on the data, so we expect the hypothesis to fail on a set of codimension one, which separates regions of data with different soliton content. This description is heuristic; we do not prove it. That real zeros do occur for the Zakharov--Shabat system on the full line is classical: for the potential $A\,\mathrm{sech}\,x$ there is one, at $k=0$, exactly when $A$ is a half-integer \cite{SY}.
\item \textup{The point $k=0$ is safe.} For real $k$, $|a(k)|^2+|b(k)|^2=1$, so \eqref{eq:Delta} gives $\Delta(0)=-iq\ne0$. Real zeros can only occur at $k\ne0$.
\item \textup{How many real zeros.} For fixed data, the real zeros of $\Delta_\infty$ form a closed set of measure zero: $\Delta_\infty(k)/(k+i)$ is bounded and analytic in $\mathbb C_+$, continuous up to $\mathbb R$, and not identically zero. The present arguments give no more. In particular they do not show that real zeros, when they occur, are finite in number; a sequence of real zeros converging to a real zero is not excluded. This is a statement about the variable $k$ for one set of data. It is not what ``generic'' refers to, which concerns the set of data for which real zeros occur at all.
\item \textup{The first two conditions hold on a dense set of data.} This is Proposition~\ref{prop:dense} in Appendix~\ref{app:dense}. There the distance between initial data is measured in $H^1$, the norm in which (WP) is stated (the data themselves are in the class of Theorem~\ref{thm:main}; density in the weighted norm would need continuous dependence in that norm, which we have not checked), and the third condition, that the zeros lie on $i\mathbb R_+$, is not covered. It is not a generic condition: a pair of zeros $\xi,-\bar\xi$ off the axis is as stable under small changes of $\Delta_\infty$ as a simple zero on the axis, so the third condition is a genuine restriction of the result. For the Zakharov--Shabat system on the full line the corresponding statement is classical \cite{BC}. We do not show that the exceptional set is small in a measure-theoretic sense.
\item \textup{When it fails.} Lemma~\ref{lem:rep} needs simple zeros and no real zeros, and Proposition~\ref{prop:lip} needs the zeros on the imaginary axis, so the present proof does not apply. On the full line, real spectral singularities change the long-time behaviour in the direction where the singularity is the stationary point \cite{K96}.
\item \textup{The asymptotic form of $U$.} Part (iii) of the theorem quotes the asymptotics of $U$ from the literature and does not write out the leading term. The solitons of $U$ are stationary, with zeros on the imaginary axis, so in every direction $x/t\ge0$ they all contribute. A reader who needs the explicit formula should take it from \cite{BJM}, for a cone that contains the direction $x/t=0$. Part (ii) of the theorem does not depend on these asymptotics: it compares $u$ with $U$ and is proved without knowing the asymptotic form of $U$.
\item \textup{Compared with the unified transform.} No boundary value is ever used. The continuum of wall behaviours is a continuum of limit data $\ts_\infty$.
\end{itemize}
\end{remark}

\begin{remark}[algebraic decay]
The constants in the drift bounds do not grow with time. On the real line the Jost matrices are unitary. Off it, their analytic columns are controlled by the Phragm\'en--Lindel\"of principle in the spectral half-planes (Lemma~\ref{lem:two}). So all drift bounds are uniform in $t$. Algebraic decay $|h|+|h'|\le C(1+t)^{-p}$ with $p>2$ therefore suffices: the hypothesis \eqref{eq:hyp} only asks that $(1+t)(|h|+|h'|)$ be integrable.
\end{remark}

\begin{remark}[relation to the literature]\label{rem:lit}
We list the places where the argument departs from the papers it uses.
\begin{itemize}
\item \textup{The uniform bound of Lemma~\ref{lem:uniform}.} One might expect to need the steepest-descent analysis of \cite{BJM} for a bound that is uniform in $x$ and $t$. It is not needed. In the focusing case the bound follows from the unitarity of the Jost solutions on the real axis. The results of \cite{BJM} are used only for the asymptotics in Theorem~\ref{thm:main}(iii).
\item \textup{The large-$k$ estimates of Proposition~\ref{prop:drift}(d).} For a fixed initial datum in $H^{1,1}(\mathbb R_+)$ the reflection coefficient lies in $H^{1,1}$ \cite[Lemma 3.11]{LL}. One cannot simply repeat that argument at each time: expanding $\psi(0,t,k)$ in powers of $1/k$ uniformly in $t$ would need a bound on $\|v(\cdot,t)\|_{L^1(\mathbb R_+)}$ that is uniform in $t$, and this is not available, since radiation spreads. The proof given here uses an expansion only on the interval $0\le x\le1$, and controls the rest of the solution through its mass (Lemma~\ref{lem:bL2}). It also shows that the entries $D_{11},D_{22}$ need not decay in $k$.
\item \textup{A zero of $\Delta$ at the exceptional point $i|q|/2$.} For $q>0$ this happens exactly when $b(iq/2)=0$, and for $q<0$ exactly when $a(-iq/2)=0$. In the second case the condition $a\ne0$ at the zeros of $\Delta$, which is assumed in \cite[Theorem 1]{LL}, fails. A zero at the exceptional point does occur: for the Robin $N$-breathers with $(-1)^Nq>0$, the zero solution included (Proposition~\ref{prop:Nbr}). We therefore define the norming constant through the vector relation of Lemma~\ref{lem:LL}(iii), which makes sense at every zero and agrees with \cite[(2.10)]{LL} when $a\ne0$. It vanishes at the exceptional point. Lemma~\ref{lem:rep} verifies the reconstruction directly in all cases, and the drift bound of Proposition~\ref{prop:drift}(c) is proved without a lower bound on the norming constant.
\item \textup{Zeros on $i\mathbb R$ at $x/t=0$.} See Remark~\ref{rem:hyp}.
\end{itemize}
\end{remark}

\section{A numerical illustration}\label{sec:num}
We solved the forced problem numerically in four cases and compared the outcome with Theorem~\ref{thm:main}, Corollary~\ref{cor:small} and Remark~\ref{rem:exc}. This is an illustration and a check of plausibility, not part of any proof.

\emph{Set-up.} The forcing is $h(t)=\varepsilon t^2e^{-t}$, which vanishes at $t=0$. The equation is solved on $0\le x\le320$ up to $t=30$ by a second-order splitting scheme (Crank--Nicolson for the linear part with the Robin condition, mesh sizes $0.025$ in $x$ and $0.002$ in $t$). The cases are:
(A) the $1$-breather with $\eta=0.9$, $q=0.5$, $\varepsilon=0.1$;
(B) the same breather with $q=-0.5$, $\varepsilon=0.1$, for which $\Delta_0$ has a ghost soliton at $i|q|/2$;
(C) the breather with $q=0.5$ and the larger forcing $\varepsilon=1$;
(D) $u_0=0$, $q=0.5$, $\varepsilon=1$.
Once per unit of time we compute the Jost solution of $v(\cdot,t)$ for $k=iy$ and locate the zeros of $\Delta(iy;t)$. For the comparison we do not construct $U$ from the limit data. Instead we take the unforced Robin solution through the state at $t=30$, obtained by running the same scheme backwards with $h=0$; this is the function $W_{t_1}$ of Proposition~\ref{prop:weakrobin} with $t_1=30$, and at that time the forcing itself is below $10^{-10}$ ($|h(30)|=8.4\cdot10^{-11}\varepsilon$).

\begin{figure}[ht]
\centering
\includegraphics[width=\textwidth]{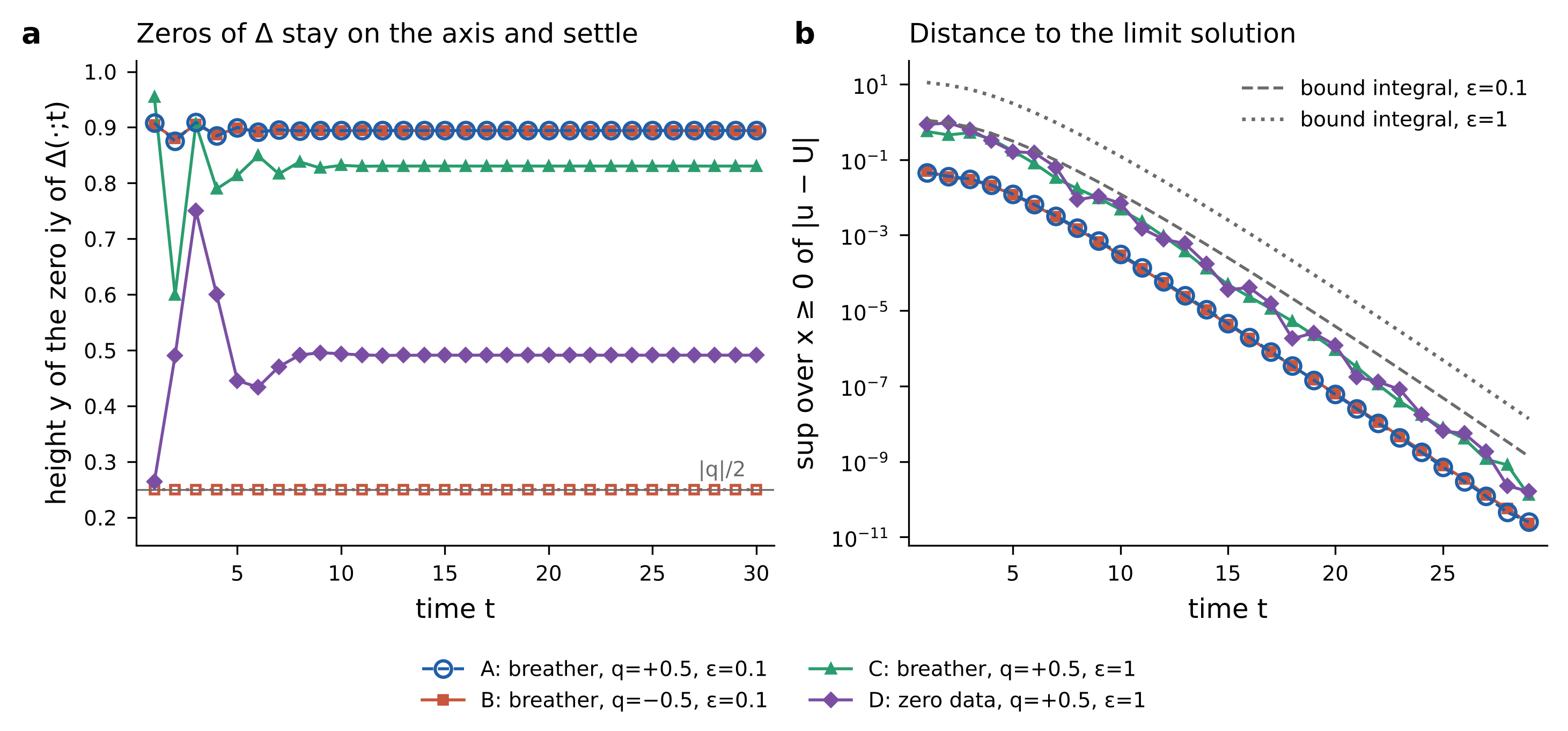}
\caption{(a) Heights $y$ of the zeros $iy$ of $\Delta(\cdot;t)$ on the imaginary axis; in case B the lower zero stays within $10^{-6}$ of the exceptional point $|q|/2$. (b) The distance $\sup_{x\ge0}|u-W_{30}|$, on a logarithmic scale; the grey curves are $\int_t^\infty(1+s)(|h|+|h'|)\,ds$, the quantity in Theorem~\ref{thm:main}(ii) without its constant, for the two values of $\varepsilon$. Case A is drawn with open circles because it nearly coincides with case B.}\label{fig:num}
\end{figure}

\emph{Observations.} The results are shown in Figure~\ref{fig:num}.
\begin{itemize}
\item In all four cases the number of zeros on the imaginary axis is the same at every sampled time (one in A, C, D; two in B), and the zeros settle: the limit heights are $0.8943$ (A), $0.8943$ and $0.25$ (B), $0.8305$ (C), $0.4912$ (D). In case B the upper zero is $0.8941$ at the mesh sizes above and $0.8943$ after halving both mesh sizes and extrapolating; the unforced breather, whose zero is exactly $0.9$, gives $0.8998$ at the coarser mesh, so in this case the discretization error of the zero is $2\cdot10^{-4}$.
\item No zero is found below $|q|/2$, in agreement with consequence (c) of \eqref{eq:Deltaiy}.
\item The distance to the unforced solution decreases from between $0.03$ and $0.9$ at $t=2$ to less than $10^{-8}$ at $t=25$. At every sampled time it lies between $1.3\%$ and $10\%$ of the integral in Theorem~\ref{thm:main}(ii). In fact it follows $|h(t)|$ itself, with a ratio between $0.4$ and $2.3$; so in these examples the bound of the theorem is not sharp, by about one power of $t$.
\item In case B the zero at the exceptional point moves, but very little: at $t=30$ it is at $y=0.2500004$, on both meshes, whereas the unforced run gives $0.25000003$. So it is no longer a ghost: its norming constant is about $8\cdot10^{-4}$, against $2\cdot10^{-4}$ in the unforced run, which is the resolution of the computation. This is what Remark~\ref{rem:exc} predicts: the zero can only move up, and then its norming constant is not $0$. With the stronger forcing $\varepsilon=1$ the same zero moves to about $y=0.2516$ (this value was computed by an independent referee and not by us).
\item In case D the zero starts as a ghost at $iq/2$, is moved up by the forcing, as far as $y=0.75$, and settles at $y=0.4912$ with a norming constant of size $0.75$: the forcing has created a stationary soliton at the wall, as described in Remark~\ref{rem:exc}.
\item In case C the zero moves between $y=0.60$ and $y=0.95$ before it settles. The number of zeros found on the axis does not change, although the forcing is not small.
\end{itemize}

\emph{Limits of the experiment.} It compares a forced with an unforced half-line solution; it does not test the asymptotic form of $U$, nor a situation in which a soliton leaves the wall. The zeros of $\Delta$ were searched only on the imaginary axis; zeros off the axis and real zeros were not looked for, so that ``the zeros stay on the axis'' means that their number on the axis is constant. For $t$ larger than about $20$ the bound of Proposition~\ref{prop:weakrobin} for $|W_{30}-U|$ is not smaller than the plotted distance, so there the curves show the distance to $W_{30}$ and not necessarily to $U$; they reach $0$ at $t=30$ by construction. The norming constant in case C drifts by about $1\%$ between $t=20$ and $t=30$, where it should be constant; this indicates the size of the discretization error.

\section{Remarks on integrability: comparison with Deift--Zhou and McKean--Shatah}\label{sec:int}

\subsection{The shape of the result}
By \eqref{eq:dtr} and Corollary~\ref{cor:limit}, the limit reflection coefficient is
\[
\tr_\infty=\tr(0)+\int_0^\infty\frac{e^{-4ik^2t}\,\bar p+\tr\,P}{\Delta}\,dt ,
\]
and the limits of the zeros $\xi_j$ and of the norming constants $\tc_j$ have the same form. The first term is an explicit transform of the data, given by Volterra integral equations for $v(\cdot,0)$. The second is a time integral of quantities that are computed from the solution itself (from its half-line spectral functions and from its values next to the wall), and it converges because the forcing decays. The long-time behaviour of the forced problem is then that of an integrable problem with the data $\ts_\infty$. So the limit data are ``an explicit transform of the data plus a correction defined only through the solution''. This shape is not new, and a comparison is instructive.

\subsection{Deift--Zhou and McKean--Shatah}
Deift and Zhou \cite{DZ} study the perturbation $i\psi_t+\psi_{xx}-2|\psi|^2\psi-\varepsilon|\psi|^l\psi=0$, $l>\frac72$, of the defocusing NLS equation on the line. Under the scattering map of NLS the reflection coefficient of the solution, after removal of the free oscillation, satisfies
\[
r(t)=r_0+\varepsilon\int_0^tF(s,r(s))\,ds
\]
\cite[(3.8)]{DZ}. For $\varepsilon>0$ small enough, depending on the size of the data (or for small data at a given $\varepsilon$), the solution disperses, the integrand is integrable in time, and $r_\infty=\lim r(t)$ exists. The solution then has the long-time asymptotics of the NLS solution with reflection coefficient $r_\infty$ \cite[Theorem~1.29 and its corollary]{DZ}. As with our $\tr_\infty$, the limit is the explicit transform $r_0$ of the data plus a time integral of a nonlinear functional of the solution; it is a fixed point, not a formula.

Their perturbation is autonomous and Hamiltonian, and this gives much more. The wave operator, which is the limit as $t\to\infty$ of the perturbed flow followed by the NLS flow run backwards, is symplectic and conjugates the perturbed flow to the NLS flow; it has an inverse; and the perturbed equation is completely integrable on an open set, with action variables $-\frac1{2\pi}\log|a|$ evaluated at the image of the datum under the wave operator \cite[Theorems~1.30, 1.34]{DZ}. These statements hold on the open set of data for which the wave operator exists, and the proof that the limit is symplectic is left to the reader in \cite{DZ}. They rest on a remark which the authors attribute to Moser: a Hamiltonian system whose solutions are asymptotically free is itself integrable. The price is that the actions, and the Lax pair that they write down, involve the wave operator; in our reading, they cannot be computed from the datum without solving the equation.

The earlier result of McKean and Shatah \cite{MKS}, as described in \cite{DZ}, is the corresponding statement for a perturbation of the \emph{linear} Schr\"odinger equation: for $i\psi_t+\psi_{xx}-2\varepsilon|\psi|^l\psi=0$, $l>2$, data in the unit ball of a weighted Sobolev space and $\varepsilon$ small, the wave operator to the free flow exists, is one-to-one onto an open ball, and conjugates the flows.

The present problem differs from these in three ways.
\begin{itemize}
\item \emph{Where the perturbation acts and why it dies out.} In \cite{DZ,MKS} the perturbation acts everywhere and becomes negligible because the solution disperses. Here it acts at the wall, and it becomes negligible because $h$ decays, by assumption \eqref{eq:hyp}. The data may be large, and the solution does not decay at the wall.
\item \emph{Structure.} A time-dependent boundary forcing is not an autonomous Hamiltonian perturbation. One does not expect a conjugation of flows, action variables or an inverse of the map from the data to $\ts_\infty$, and none is known. What we prove is the one-way statement: the map from $(u_0,h)$ to $\ts_\infty$ is defined, under the spectral hypothesis, and the solution is asymptotically the integrable solution with these data, with an error bound (Theorem~\ref{thm:main}).
\item \emph{Discrete spectrum.} In \cite{DZ} the unperturbed equation is defocusing and there are no solitons. Here the equation is focusing, and the eigenvalues and norming constants drift under the forcing and have to be followed as well (Proposition~\ref{prop:drift}(c)); this is where the spectral hypothesis enters.
\end{itemize}
The defocusing problem on the half-line with decaying Dirichlet data, treated in \cite{ACK}, has the same shape as the present one. In the unified transform method the same lack of explicitness appears in another form, as the unknown boundary values.

\subsection{Three degrees of integrability}
These results suggest the following gradation.
\begin{enumerate}
\item[(I)] \emph{Integrable and effective.} The unperturbed problem on the line, and the linearizable problems on the half-line such as the homogeneous Robin problem: the scattering transform is given by Volterra integral equations, which are solved by a convergent iteration; the evolution of the scattering data is explicit; the inverse is a Riemann--Hilbert problem.
\item[(II)] \emph{Integrable but not effective.} The setting of \cite{DZ}: the flow is conjugate to an integrable one and there are action--angle variables, but the conjugating map is a limit of the dynamics.
\item[(III)] \emph{Asymptotically integrable.} The forced half-line problems of \cite{ACK} and of this paper: there is a map from the data to limit data, and the solution is asymptotically a solution of an integrable problem, with an error bound.
\end{enumerate}
So, as far as the available results go, the forced problem is not as integrable as the unperturbed one, and less so than a Hamiltonian perturbation. The ``near integrability'' of the title means (III). For long-time asymptotics, which is the purpose in all three cases, (III) is enough: the asymptotic analysis needs the limit data and their regularity, not a formula for them.

\section*{Conclusion}
For the homogeneous Robin problem there are continua of solutions with different asymptotics at the wall $x=0$, and numerical evidence indicates that the same situation persists under a small, smooth, decaying non-homogeneity. For non-homogeneities that are small in the norm $\|h\|_{\cH}$ and vanish at $t=0$, the survival of the breathers is proved here: by Corollary~\ref{cor:small} and Theorem~\ref{thm:main} they persist as stationary solitons with slightly shifted eigenvalues, possibly together with one additional stationary soliton with eigenvalue near $i|q|/2$ and small norming constant (Remark~\ref{rem:exc}); the form of the boundary values then follows from the known asymptotics of the full-line solution. This renders a unified transform impossible! On the other hand, by Theorem~\ref{thm:main}, under the spectral hypothesis, the solution of the forced problem approaches, at a rate determined by the decay of the forcing, a solution of a full-line problem, which on the half-line solves the NLS equation with the homogeneous Robin condition, in the weak sense (Proposition~\ref{prop:weakrobin}). There the continuum of wall behaviours is just a continuum of spectral data.

We interpret this as a kind of integrability of the non-homogeneous Robin problem for the focusing NLS equation: under the spectral hypothesis, its long time behaviour is governed by a Riemann--Hilbert problem that can be analyzed by the known methods. It is a weaker kind of integrability than that of the full-line problem (degree (III) in the terms of Section~\ref{sec:int}), because the scattering data of the asymptotically equivalent full-line problem are not computed from the initial data alone; they are limits that depend on the whole evolution. Still, we expect that they can be approximated numerically. Under the spectral hypothesis they are the limits of the scattering data at finite times, at the rate given in Corollary~\ref{cor:limit} (with constants that we have not quantified), and the solution depends on them Lipschitz continuously (Proposition~\ref{prop:lip}). In the four runs of Section~\ref{sec:num} we saw no instability.

\section*{Acknowledgements}
Claude, an AI system developed by Anthropic, helped with the proofs in this paper, including their checking, and with the presentation, and conducted the numerics. The authors take responsibility for the content. AC is supported by JST [Moonshot R\&D][Grant Number JPMJMS25A5].

\appendix
\section{Notation}\label{app:notation}
\begin{center}\small
\begin{tabular}{p{0.24\textwidth}p{0.68\textwidth}}
\hline
Symbol&Meaning\\\hline
$u$, $u_0$, $h$, $q$&solution on the half-line; initial data; forcing in the Robin condition; Robin constant\\
$u^{\br}$&explicit Robin $N$-breather of Section~2\\
$\zeta_j=i\eta_j$, $c_j$&eigenvalues and norming constants of the breather\\
$A_j=2\eta_j$, $\omega_j=A_j^2$&amplitudes and frequencies of the breather\\
$\varphi$, $v=u-h\varphi$&cutoff supported in $[0,1)$; the solution after subtraction of $h\varphi$; it satisfies the homogeneous Robin condition\\
$G$, $g(t)=\|G(t)\|_{H^1}$&force in the equation for $v$, supported in $[0,1]$; its size\\
$k$&spectral parameter; $\mathbb C_\pm$ are the open upper and lower half-planes\\
$\langle k\rangle$&$(1+k^2)^{1/2}$, for real $k$\\
$\psi$, $\psi_1$, $\psi_2$&Jost solution of the $x$-part of the Lax pair, normalized at $+\infty$; its columns\\
$\hpsi$, $\hS$&$\psi$ with the phase $e^{-2ik^2t\sigma_3}$; its value at the wall $x=0$\\
$a$, $b$&half-line spectral functions: $(b,a)^T$ is the second column of $\psi$ at $x=0$\\
$T$, $\cT$&$t$-part of the Lax pair at the wall; at a general point $x$\\
$R$, $F_j$, $K$&forcing terms in the evolution of $\hS$\\
$N(k)$&constant diagonal matrix in the Robin symmetry $T(-k)N(k)=N(k)T(k)$\\
$a^\sharp$, $b^\sharp$&$f^\sharp(k)=\overline{f(\bar k)}$\\
$\Phi(x,y,t,k)$&transfer matrix of the $x$-part of the Lax pair from $y$ to $x$\\
$L$, $D$&local matrices in the proof of Proposition~\ref{prop:drift}(d), determined by $v$ and $G$ on $[0,1]$\\
$N^\flat(k)$&$\mathrm{diag}(2k-iq,\,-(2k+iq))$, so that $N^\flat N=(4k^2+q^2)I$\\
$\Omega$&$\hS(-k)^{-1}N(k)\hS(k)$, the matrix that carries the scattering data\\
$\Delta$, $\xi_j$&function \eqref{eq:Delta}; its zeros in $\mathbb C_+$\\
$\Delta_0$, $\Delta_\infty$&the function $\Delta$ at $t=0$; its limit as $t\to\infty$\\
$\hl_j$&constant in $N^\flat(\xi_j)\hS_1(-\xi_j)=\hl_j\hS_2(\xi_j)$; then $\tc_j=\hl_j/\dot\Delta(\xi_j)$\\
$r$, $c_j$; $\tr$, $\tc_j$&reflection coefficient and norming constants; the same with the explicit phases removed\\
$\sigma$, $\ts_\infty$, $\sigma_\infty(t)$&a set of data $(r,\{\xi_j,c_j\})$; the limit data; the limit data evolved freely to time $t$\\
$m_\sigma$, $u_\sigma$&solution of the Riemann--Hilbert problem with data $\sigma$; the function reconstructed from it\\
$B$, $\beta_j$, $\gamma_j$, $\phi_j$, $\Gamma$&Blaschke product of the zeros and the quantities of the dressing formula \eqref{eq:dress}\\
$U$&full-line solution with the limit data\\
$t_0$&a time from which the conclusions of Corollary~\ref{cor:limit} hold (in the proof of Theorem~\ref{thm:main}, also such that Proposition~\ref{prop:lip} applies)\\
$t_*$&the first time after which $g$ vanishes identically, if there is one (proof of Theorem~\ref{thm:main})\\
$m^\natural$, $D(k)$&solution of the Riemann--Hilbert problem without poles, and the dressing matrix, in the proof of Proposition~\ref{prop:lip}\\
$\mathcal N(t)$, $\varsigma(k)$&$\|\langle k\rangle^{-1}\partial_kS(\cdot;t)\|_{L^2}$ and $|\partial_kS(k;t)|+|\partial_kS(-k;t)|$, in the proof of Proposition~\ref{prop:drift}(d)\\
$W_{t_1}$&unforced Robin solution through $v(\cdot,t_1)$ (Proposition~\ref{prop:weakrobin})\\
$H^{1,1}$&functions with $f,f_x,xf\in L^2$\\
$\|h\|_{\cH}$&$\int_0^\infty(1+t)\bigl(|h(t)|+|h'(t)|\bigr)\,dt$, the norm of the forcing in \eqref{eq:hyp}\\
$C$&a constant that may change from line to line and does not depend on $t$\\\hline
\end{tabular}
\end{center}

\section{Standard facts used}\label{app:facts}
\begin{itemize}
\item \emph{Gronwall's inequality.} If a quantity grows at a rate at most proportional to itself plus a source, it is bounded by an exponential of the integrated rate.
\item \emph{Phragm\'en--Lindel\"of principle.} A function that is analytic and bounded in a half-plane, and bounded by $1$ on its boundary, is bounded by $1$ in the whole half-plane.
\item \emph{Cauchy estimates.} A bound on an analytic function in a disc gives a bound on its derivative at the centre.
\item \emph{Hurwitz's and Rouch\'e's theorems.} If analytic functions converge uniformly near a simple zero of the limit, then each function close to the limit has exactly one zero nearby, and it is simple.
\item \emph{Riemann--Hilbert problem.} The problem of finding a matrix function of $k$ that is analytic off the real axis, tends to the identity at infinity, has prescribed poles, and whose values from above and below the axis differ by a prescribed factor, the jump. The solution of the nonlinear equation is read off from its behaviour as $k\to\infty$.
\item \emph{Darboux dressing.} An algebraic procedure that adds solitons to a solution of a Riemann--Hilbert problem by solving a finite linear system.
\item \emph{Cauchy operators.} The operators $\mathcal C$ and $\mathcal C_\pm$ that produce a function analytic off the real axis with a given jump, and its boundary values. They are bounded on $L^2$.
\item \emph{Zhou's vanishing lemma} \cite{Z}. A criterion for the unique solvability of a Riemann--Hilbert problem, satisfied by the jump matrices of the focusing equation.
\end{itemize}

\section{Proofs}\label{app:proofs}
This appendix contains the proofs that were postponed in Section~\ref{sec:reduction}. Each begins with a paragraph headed ``Idea'', which says what is done and why; the computations follow, step by step. The notation is that of Appendix~\ref{app:notation}, and the standard facts used are listed in Appendix~\ref{app:facts}.

\begin{proof}[Proof of Lemma~\ref{lem:apriori}]
\emph{Idea.} On the whole line NLS conserves the mass $\int|u|^2\,dx$ and the energy $\int(|u_x|^2-|u|^4)\,dx$. On the half-line both change, but only through terms at the wall, and these terms contain $h$ or $h'$. We compute them. This gives an inequality that has the unknown norm on both sides, with a smaller power on the right, and such an inequality can be solved. For the Dirichlet problem the same method is used in \cite[Proposition 5.1]{BSZ}. Norms without a subscript are $L^2(\mathbb R_+)$ norms. The computations in Steps 1, 2 and 6 are written formally; Lemma~\ref{lem:reg}(i), (ii) justifies them.

\emph{Step 1: the mass.} Write the equation as $u_t=iu_{xx}+2i|u|^2u$. Then
\[
\frac{d}{dt}\int_0^\infty|u|^2\,dx=2\re\int_0^\infty\bar u\,u_t\,dx=2\re\Bigl(i\int_0^\infty\bar u\,u_{xx}\,dx\Bigr)=-2\im\int_0^\infty\bar u\,u_{xx}\,dx,
\]
because the nonlinear term contributes $2\re(2i|u|^4)=0$. Integrating by parts, $\int_0^\infty\bar uu_{xx}\,dx=-\bar u(0)u_x(0)-\int_0^\infty|u_x|^2\,dx$, and the last integral is real. With $u_x(0)=h-qu(0)$ and $q$ real,
\[
\frac{dM}{dt}=2\im\bigl(\bar u(0)u_x(0)\bigr)=2\im\bigl(\bar u(0,t)h(t)\bigr),\qquad M:=\|u\|^2 .
\]

\emph{Step 2: the energy.} Similarly,
\[
\begin{aligned}
\frac{d}{dt}\int_0^\infty|u_x|^2\,dx&=2\re\int_0^\infty\bar u_xu_{xt}\,dx=-2\re\bigl(\bar u_x(0)u_t(0)\bigr)-2\re\int_0^\infty\bar u_{xx}u_t\,dx,\\
\frac{d}{dt}\int_0^\infty|u|^4\,dx&=4\re\int_0^\infty|u|^2\bar u\,u_t\,dx .
\end{aligned}
\]
Subtracting, the integrals combine to $-2\re\int_0^\infty(\bar u_{xx}+2|u|^2\bar u)u_t\,dx$. By the equation $\bar u_{xx}+2|u|^2\bar u=i\bar u_t$, so this is $-2\re(i\int_0^\infty|u_t|^2\,dx)=0$. Hence
\[
\frac{d}{dt}\int_0^\infty\bigl(|u_x|^2-|u|^4\bigr)\,dx=-2\re\bigl(\overline{u_x(0,t)}\,u_t(0,t)\bigr).
\]
Insert $\overline{u_x(0)}=\bar h-q\bar u(0)$. The term with $q$ is $2q\re(\bar u(0)u_t(0))=q\frac{d}{dt}|u(0)|^2$. In the term with $h$ write $\bar hu_t(0)=\frac{d}{dt}(\bar hu(0))-\bar h'u(0)$. Moving the two exact derivatives to the left,
\[
\tilde E:=\int_0^\infty\bigl(|u_x|^2-|u|^4\bigr)\,dx-q|u(0)|^2+2\re\bigl(\bar hu(0)\bigr)\qquad\text{satisfies}\qquad\frac{d\tilde E}{dt}=2\re\bigl(\bar h'u(0)\bigr).
\]

\emph{Step 3: two inequalities on the half-line.} For $f\in H^1(\mathbb R_+)$, $|f(x)|^2=-\int_x^\infty(|f|^2)'\,dy\le2\|f\|\,\|f_x\|$. Hence
\[
|u(0)|^2\le2\|u\|\,\|u_x\|,\qquad\|u\|_{L^4}^4\le\sup|u|^2\,\|u\|^2\le2\|u\|^3\|u_x\| .
\]

\emph{Step 4: an inequality for $\|u_x\|$, and its solution.} We now combine Steps 1 to 3 into an inequality that has $\|u_x\|$ on both sides, with a smaller power on the right. Let $A=\|u_x\|$, $Z(t)=\sup_{s\le t}M(s)$ and $Y(t)=\sup_{s\le t}A(s)$. By Step 3, $|u(0,s)|\le\sqrt2\,Z^{1/4}Y^{1/2}$ for $s\le t$. Integrate the identity for $\tilde E$ over $[0,s]$, and write the definition of $\tilde E$ as a formula for $\|u_x\|^2$. This gives
\[
A(s)^2=\tilde E(s)+\|u\|_{L^4}^4+q|u(0)|^2-2\re(\bar hu(0))\le C\bigl(1+Z^{1/4}Y^{1/2}+Z^{3/2}Y+Z^{1/2}Y\bigr),
\]
with $C$ depending on $\tilde E(0)$, $q$, $\|h'\|_{L^1}$ and $\sup|h|$. The four terms are bounded as follows: $\tilde E(s)\le\tilde E(0)+2\|h'\|_{L^1}\sup_{\tau\le s}|u(0,\tau)|$ by the identity for $\tilde E$; $\|u\|_{L^4}^4\le2Z^{3/2}Y$ and $|q|\,|u(0)|^2\le2|q|Z^{1/2}Y$ by Step 3; and $2|h|\,|u(0)|\le2\sqrt2\,\sup|h|\,Z^{1/4}Y^{1/2}$. Take the supremum over $s\le t$. The left side becomes $Y^2$. On the right, $CZ^{1/4}Y^{1/2}\le\frac14Y^2+C'Z^{1/3}$ and $C(Z^{3/2}+Z^{1/2})Y\le\frac14Y^2+C'(Z^{3}+Z)$. Therefore $Y^2\le C(1+Z^3)$, that is,
\[
Y\le C(1+Z^{3/2}).
\]
So the mass controls the energy norm. Now return to Step 1: $|u(0)|\le\sqrt2Z^{1/4}Y^{1/2}\le C(1+Z)$, hence
\[
M(t)\le M(0)+2\int_0^t|h(s)|\,|u(0,s)|\,ds\le M(0)+C\int_0^t|h(s)|\,(1+Z(s))\,ds .
\]
The right side is increasing in $t$, so it also bounds $Z(t)$. By Gronwall's inequality, $1+Z(t)\le(1+Z(0))\,e^{C\|h\|_{L^1}}$ for all $t$. Then $Y$ is bounded as well.

\emph{Step 5: the solution is global.} By (WP)(2), a strong solution can be continued as long as its $H^1$ norm stays bounded. The bound of Step 4 holds on every interval on which the strong solution exists, with a constant that does not depend on the interval. So the solution exists for all times.

\emph{Step 6: the weight.} As in Step 1, but with the weight $x^2$,
\[
\frac{d}{dt}\|xu\|^2=-2\im\int_0^\infty x^2\bar u\,u_{xx}\,dx=2\im\int_0^\infty(x^2\bar u)_xu_x\,dx=4\im\int_0^\infty x\,\bar u\,u_x\,dx\le4\|xu\|\,\|u_x\| .
\]
There is no boundary term, because $x^2$ vanishes at $x=0$. So $\|xu(t)\|\le\|xu_0\|+2\int_0^t\|u_x(s)\|\,ds\le\|xu_0\|+Ct$, which is finite for every $t$.
\end{proof}

\begin{proof}[Proof of Lemma~\ref{lem:LL}]
\emph{Idea.} Everything is obtained by writing the columns of $\hS$ in terms of $a$ and $b$ and multiplying out. We use the notation $a^\sharp(k)=\overline{a(\bar k)}$, $b^\sharp(k)=\overline{b(\bar k)}$.

\emph{The columns.} The second column of $\psi(0,t,k)$ is $(b(k),a(k))^T$ by definition. By the focusing symmetry $\psi(k)=\sigma_2\overline{\psi(\bar k)}\sigma_2$ of \cite[Lemma 3.1(d)]{LL}, where $\sigma_2=\begin{pmatrix}0&-i\\i&0\end{pmatrix}$, the first column of $\psi(0,t,k)$ is $(a^\sharp(k),-b^\sharp(k))^T$. Since $\hpsi=\psi e^{-2ik^2t\sigma_3}$, the first column is multiplied by $e^{-2ik^2t}$ and the second by $e^{2ik^2t}$; these factors are the same at $k$ and at $-k$. Therefore
\[
\hS_1(t,-k)=e^{-2ik^2t}\begin{pmatrix}a^\sharp(-k)\\-b^\sharp(-k)\end{pmatrix},\qquad N(k)\hS_2(t,k)=e^{2ik^2t}\begin{pmatrix}(2k+iq)\,b(k)\\-(2k-iq)\,a(k)\end{pmatrix}.
\]

\emph{(i).} The two phases cancel in the determinant, and
\[
\det\bigl[\hS_1(-k),N\hS_2(k)\bigr]=-(2k-iq)\,a(k)\,a^\sharp(-k)+(2k+iq)\,b(k)\,b^\sharp(-k)=-\Delta(k;t),
\]
by \eqref{eq:Delta}, since $a^\sharp(-k)=\overline{a(-\bar k)}$. For real $k$, $\det\hS=1$, so the inverse of $\hS(-k)$ has second row $(-\hS_{21},\hS_{11})(-k)$. Multiplying this row with the column $N\hS_2(k)$ gives the same determinant. Hence $\Omega_{22}=-\Delta$.

\emph{(ii).} The first row of $\hS(-k)^{-1}$ is $(\hS_{22},-\hS_{12})(-k)=e^{2ik^2t}(a(-k),-b(-k))$. Multiplying with $N\hS_2(k)$,
\[
\Omega_{12}=e^{4ik^2t}\bigl[(2k+iq)\,a(-k)\,b(k)+(2k-iq)\,b(-k)\,a(k)\bigr].
\]
For real $k$ the complex conjugate of the bracket is the numerator of the reflection coefficient in \cite[(2.3)]{LL}, and its denominator is $\Delta$. With $\Omega_{22}=-\Delta$ this gives $e^{-4ik^2t}r=-\overline{\Omega_{12}}/\Omega_{22}$.

\emph{(iii).} Multiplying out as in (i), for every $k\in\Cp$,
\[
\det\bigl[N^\flat(k)\hS_1(-k),\hS_2(k)\bigr]=(2k-iq)\,a(k)\,a^\sharp(-k)-(2k+iq)\,b(k)\,b^\sharp(-k)=\Delta(k;t).
\]
At a zero $\xi$ the two columns are therefore parallel. The second one, $\hS_2(\xi)$, is not zero, because it is the value at $x=0$ of a non-trivial solution of a linear ODE. So the first column is a multiple $\hl$ of the second, for every zero, without exception. Comparing the second components,
\[
(2\xi+iq)\,b^\sharp(-\xi)\,e^{-2i\xi^2t}=\hl\,a(\xi)\,e^{2i\xi^2t}.
\]
If $a(\xi)\ne0$ this gives $\hl\,e^{4i\xi^2t}=(2\xi+iq)\,b^\sharp(-\xi)/a(\xi)$, and the norming constant of \cite[(2.10)]{LL} is $c=b^\sharp(-\xi)(2\xi+iq)/\bigl(a(\xi)\dot\Delta(\xi)\bigr)$. So $c\,e^{-4i\xi^2t}=\hl/\dot\Delta(\xi)$.

Now let $\xi=iy$ with $y>0$. Then $a^\sharp(-\xi)=\overline{a(\xi)}$, $b^\sharp(-\xi)=\overline{b(\xi)}$, and the phases $e^{\pm2i\xi^2t}$ have modulus $1$. So
\[
|N^\flat\hS_1(-\xi)|^2=(2y-q)^2|a|^2+(2y+q)^2|b|^2,\qquad|\hS_2(\xi)|^2=|a|^2+|b|^2 ,
\]
with $a=a(\xi)$, $b=b(\xi)$. By \eqref{eq:Deltaiy}, at a zero $(2y-q)|a|^2=(2y+q)|b|^2=:\mu$. The first quantity is then $(2y-q)\mu+(2y+q)\mu=4y\mu$. If $y>|q|/2$ the second is $\mu/(2y-q)+\mu/(2y+q)=4y\mu/(4y^2-q^2)$, and the quotient is $|\hl|^2=4y^2-q^2$. If $y=|q|/2$, consequence (c) of \eqref{eq:Deltaiy} shows that $N^\flat\hS_1(-\xi)=0$, so $\hl=0$. By consequence (c) there is no other case.

\emph{The last sentence.} If $h\equiv0$ then $G=0$, so $F_j=0$ and $K=0$, and Lemma~\ref{lem:robin} says that $\Omega$ and the determinant in (i) are constant in time. By (i)--(iii), so are $\Delta$, its zeros and $\tr$. For the $\tc_j$ this is not enough, because $\hl_j$ is defined by a relation between vectors at the point $\xi_j$ and is not a function of $\Omega$. But the computation in the proof of Proposition~\ref{prop:drift}(c), which uses only that the zero is simple, gives with $F_j=0$ and $\dot\xi_j=0$ that $\partial_t\hl_j\,\hS_2(\xi_j)=0$; and $\hS_2(\xi_j)\ne0$, since it is the value at $x=0$ of a non-trivial solution of a linear system. So $\hl_j$ and $\tc_j=\hl_j/\dot\Delta(\xi_j)$ are constant.
\end{proof}

\begin{lemma}[an $L^2$ bound for $b$]\label{lem:bL2}
Let $v\in L^1\cap L^2(\mathbb R_+)$ and let $a,b$ be its half-line spectral functions. Then
\[
\int_{\mathbb R}|b(k)|^2\,dk\le-\int_{\mathbb R}\log|a(k)|^2\,dk\le\pi\,\|v\|_{L^2(\mathbb R_+)}^2 .
\]
\end{lemma}
\begin{proof}
\emph{Idea.} This is one half of the classical trace formula for the mass. We need only an inequality, so the zeros of $a$ play no role.

For real $k$, $|a|^2+|b|^2=1$, so $|b|^2=1-|a|^2\le-\log|a|^2$. This is the first inequality. By the proof of Lemma~\ref{lem:two}, $a=\psi_{22}(0,k)$ is analytic in $\mathbb C_+$ and continuous on $\Cp$, with $|a|\le1$. For such a function, $\log|a|$ at a point of $\mathbb C_+$ is at most the Poisson integral of its boundary values:
\[
\log|a(iY)|\le\frac1\pi\int_{\mathbb R}\frac{Y}{s^2+Y^2}\,\log|a(s)|\,ds\qquad(Y>0).
\]
Multiply by $Y$ and let $Y\to\infty$. On the right, $Y^2/(s^2+Y^2)$ increases to $1$ and $\log|a|\le0$, so the right side tends to $\frac1\pi\int\log|a(s)|\,ds$. On the left we use the expansion of $a$ at infinity. From the $x$-system, with $n=\psi_{22}e^{-iky}$,
\[
a(k)=1+\int_0^\infty\overline{v(y)}\,\psi_{12}(y,k)e^{-iky}\,dy,\qquad\psi_{12}(y,k)e^{-iky}=-\int_y^\infty e^{2ik(s-y)}v(s)\,n(s,k)\,ds .
\]
For $k=iY$ the kernel $2Ye^{-2Y(s-y)}$ is an approximate identity and $n\to1$, so $a(iY)=1-\frac1{2Y}\bigl(\|v\|^2+o(1)\bigr)$. Hence $Y\log|a(iY)|\to-\frac12\|v\|^2$, and the limit of the inequality is $-\frac12\|v\|^2\le\frac1\pi\int_{\mathbb R}\log|a(k)|\,dk$, which is the second inequality.
\end{proof}

\begin{proof}[Proof of Proposition~\ref{prop:drift}]
\emph{Idea.} By Lemmas~\ref{lem:robin} and \ref{lem:LL} every piece of the data is an explicit expression in $\Omega$ or in the determinant $\det[\hS_1(-k),N\hS_2(k)]$, and the time derivatives of these contain only the force. So it is enough to bound the forcing terms $F_j$ and $K$. The bounds of Lemma~\ref{lem:two} do this with constants that do not depend on $t$.

\emph{What is used, part by part.} The reason behind everything is that without forcing the data do not move at all (Lemma~\ref{lem:robin}); hence their time derivative is linear in the force, and the force lives on $0\le x\le1$. For real $k$ the Jost matrix is unitary, so sandwiching the force between Jost matrices does not enlarge it; this is why the constants do not grow in time. Part (a) is this remark applied to the determinant that gives $\Delta$. Part (b) is the same for the quotient $\tr=-\overline{\Omega_{12}}/\Omega_{22}$, and it needs the denominator $\Delta$ bounded below. Part (c) treats the zeros by the implicit function theorem and the norming constants through the vector relation of Lemma~\ref{lem:LL}(iii); the Cauchy estimates turn bounds for analytic functions into bounds for their $k$-derivatives. Part (d) asks for more: decay and smoothness in $k$. There unitarity is not enough, and one has to look at the size of the forcing terms for large $k$. Integration by parts on $[0,1]$ shows which entries decay; a bound for $b$ in $L^2(dk)$ (Lemma~\ref{lem:bL2}) replaces the pointwise decay that is not available on the half-line; and the $k$-derivative of the Jost matrix is controlled by an inequality in time. We use $|\det[x,y]|\le|x|\,|y|$ for vectors $x,y\in\mathbb C^2$, and $\int_0^1|R|\,dy=\int_0^1|G|\,dy\le g(t)$.

(a) By Lemma~\ref{lem:LL}(i) and the last formula of Lemma~\ref{lem:robin},
\[
\partial_t\Delta(k;t)=\det\bigl[F_1(t,-k),N\hS_2(t,k)\bigr]+\det\bigl[\hS_1(t,-k),NF_2(t,k)\bigr].
\]
Consider the first determinant, for $k$ in a compact set $E\subset\Cp$. By definition $F_1(t,-k)=\int_0^1\Phi(0,y,t,-k)\,R\,\hpsi_1(y,t,-k)\,dy$. Here $\hpsi_1(y,-k)=\psi_1(y,-k)e^{-2ik^2t}$ and $\hS_2(k)=\psi_2(0,k)e^{2ik^2t}$, so in the product the two exponentials cancel, whatever their size. Since $-k$ lies in the closed lower half-plane, Lemma~\ref{lem:two} gives $|\psi_1(y,-k)|\le\sqrt2$, $|\psi_2(0,k)|\le\sqrt2$ and $|\Phi|\le C_E$. With $|N(k)|\le C(1+|k|)$,
\[
\bigl|\det[F_1(-k),N\hS_2(k)]\bigr|\le C_E\cdot\sqrt2\cdot\sqrt2\cdot C(1+|k|)\int_0^1|R|\,dy\le C_E\,g(t).
\]
The second determinant is bounded in the same way. For real $k$ the transfer matrix $\Phi$ is unitary, so $C_E$ can be replaced by $1$, and the bound is $C(1+|k|)g(t)$.

(b) Let $k$ be real. Then $\hpsi$ and $\hS$ are unitary by Lemma~\ref{lem:two}. So $|K(t,\pm k)|=\bigl|\int_0^1\hpsi^{-1}R\hpsi\,dy\bigr|\le g(t)$, and $|\Omega|=|N(k)|\le C(1+|k|)$. By Lemma~\ref{lem:robin},
\[
|\partial_t\Omega|=|K(-k)\Omega-\Omega K(k)|\le2|N(k)|\,g(t)\le C(1+|k|)\,g(t).
\]
By Lemma~\ref{lem:LL}, $\tr=-\overline{\Omega_{12}}/\Omega_{22}$ and $|\Omega_{22}|=|\Delta|\ge c(1+|k|)$. The quotient rule gives
\[
|\partial_t\tr|\le\frac{|\partial_t\Omega_{12}|}{|\Omega_{22}|}+\frac{|\Omega_{12}|\,|\partial_t\Omega_{22}|}{|\Omega_{22}|^2}\le Cg(t),
\]
because every factor $1+|k|$ in a numerator is matched by one in a denominator.

(c) \emph{The zeros.} A simple zero $\xi_j(t)$ of $\Delta(\cdot;t)$ is continuously differentiable in $t$, by the implicit function theorem; $\partial_t\Delta$ and $\partial_k\Delta$ are continuous in $(t,k)$ by Lemma~\ref{lem:reg}(iii). Differentiating $\Delta(\xi_j(t);t)=0$ gives $\dot\xi_j=-\partial_t\Delta(\xi_j)/\dot\Delta(\xi_j)$, where the dot on $\Delta$ is the $k$-derivative. The numerator is bounded by (a). The denominator is bounded below by $\delta$, by hypothesis, and the zeros stay in a fixed compact subset of $\mathbb C_+$, because $|q|/2\le\im\xi_j\le1/\delta$ by consequence (c) of \eqref{eq:Deltaiy}. So $|\dot\xi_j|\le Cg$, with $C$ depending on $\delta$.

\emph{The norming constants.} By Lemma~\ref{lem:LL}(iii), $\tc_j=\hl_j/\dot\Delta(\xi_j;t)$, where $N^\flat(\xi_j)\hS_1(-\xi_j)=\hl_j\hS_2(\xi_j)$. The denominator is bounded below, and its derivative along $\xi_j(t)$ is bounded by $Cg$, by (a), the Cauchy estimates and $|\dot\xi_j|\le Cg$. So it is enough to bound the derivative of $\hl_j$. Note that the zeros stay at distance at least $|q|/2$ from the real axis, by consequence (c) of \eqref{eq:Deltaiy}, so the Cauchy estimates apply with fixed constants.

\emph{A lower bound for $\hS_2(\xi_j)$.} By the proof of Lemma~\ref{lem:LL}(iii), $\Delta(k)=\det[N^\flat(k)\psi_1(0,-k),\psi_2(0,k)]$. Differentiating in $k$ at $\xi=\xi_j$,
\[
\dot\Delta(\xi)=\det\bigl[\partial_k\bigl(N^\flat(k)\psi_1(0,-k)\bigr)\big|_{k=\xi},\,\psi_2(0,\xi)\bigr]+\det\bigl[N^\flat(\xi)\psi_1(0,-\xi),\,\partial_k\psi_2(0,\xi)\bigr].
\]
The $k$-derivatives are bounded, by the Cauchy estimates applied to the bounds of Lemma~\ref{lem:two}. For $\xi\in i\mathbb R_+$ we have $|\psi_1(0,-\xi)|=|\psi_2(0,\xi)|$, as in the proof of Lemma~\ref{lem:LL}(iii). So both determinants are bounded by $C|\psi_2(0,\xi)|$, and
\[
|\hS_2(\xi_j)|=|\psi_2(0,\xi_j)|\ge|\dot\Delta(\xi_j)|/C\ge c>0 .
\]

\emph{The derivative of $\hl_j$.} The Robin symmetry of Lemma~\ref{lem:robin} can be written $N^\flat(k)T(-k)=T(k)N^\flat(k)$; this follows on multiplying $T(-k)N=NT(k)$ by $N^\flat$ from both sides, or directly from the entries. Differentiate $N^\flat(\xi_j)\hS_1(-\xi_j)=\hl_j\hS_2(\xi_j)$ in $t$ along $\xi_j(t)$, using Lemma~\ref{lem:wall}. The terms containing $T$ are
\[
N^\flat(\xi)T(-\xi)\hS_1(-\xi)-\hl\,T(\xi)\hS_2(\xi)=T(\xi)\bigl(N^\flat(\xi)\hS_1(-\xi)-\hl\,\hS_2(\xi)\bigr)=0 .
\]
What remains is
\[
\dot{\hl}_j\,\hS_2(\xi_j)=-N^\flat F_1(-\xi_j)+\hl_jF_2(\xi_j)+\dot\xi_j\Bigl[\partial_k\bigl(N^\flat(k)\hS_1(-k)\bigr)-\hl_j\,\partial_k\hS_2(k)\Bigr]_{k=\xi_j}.
\]
We bound each ingredient.
\begin{itemize}
\item $|\hS_2(\xi_j)|\ge c$, as just shown, and $|\hl_j|=\sqrt{4\eta_j^2-q^2}\le C$ by Lemma~\ref{lem:LL}(iii).
\item For $\xi_j=i\eta_j$ the number $\xi_j^2$ is real, so the phases $e^{\pm2i\xi_j^2t}$ have modulus $1$.
\item $F_1$ and $F_2$ are bounded by $Cg(t)$ as in (a).
\item The $k$-derivatives of $\psi_1(0,-k)$ and $\psi_2(0,k)$ near $\xi_j$ are bounded, by the Cauchy estimates.
\item Differentiating the phases $e^{\pm2ik^2t}$ in $k$ produces the terms $\pm4i\xi_jt$. With $|\dot\xi_j|\le Cg$ this is the origin of the factor $1+t$.
\end{itemize}
Together, $|\dot{\hl}_j|\le C(1+t)g(t)$, and hence $|\partial_t\tc_j|\le C(1+t)g(t)$. No lower bound on $|\hl_j|$ was used, so the estimate holds also when a zero is at, or passes through, the exceptional point.

(d) \emph{Idea.} Part (b) bounds $\partial_t\tr$ at each $k$. For (d) we need decay as $k\to\pm\infty$, and a bound on the $k$-derivative. Three observations make this possible with constants that do not depend on $t$.
\begin{itemize}
\item The derivative $\partial_t\Omega$ is a \emph{local} matrix $D(k)$, built from $v$ and $G$ on $0\le y\le1$ only, multiplied on both sides by unitary matrices.
\item For large $k$ the entries of $D$ are computed by integration by parts, as for the Fourier transform of a smooth function on an interval. The Robin structure cancels the leading terms.
\item The rest of the solution enters only through $b(\pm k)$ and through the $k$-derivative of $\psi(0,t,k)$. These are controlled in $L^2(dk)$, by the mass and by an evolution inequality.
\end{itemize}
Throughout, $k$ is real, $\langle k\rangle=(1+k^2)^{1/2}$, and we write $a=a(k;t)$, $b=b(k;t)$, $a'=a(-k;t)$, $b'=b(-k;t)$. We write $S(k)=\psi(0,t,k)$, so that $\hS=Se^{-2ik^2t\sigma_3}$ and, for real $k$, $S=\begin{pmatrix}\bar a&b\\-\bar b&a\end{pmatrix}$.

\emph{Step 1: an exact formula.} For $0\le y\le1$, $\hpsi(y)=\Phi(y,0)\hS$, where $\Phi(y,0)$ is the transfer matrix from $0$ to $y$. Put
\[
L(k)=\int_0^1\Phi(y,0,t,k)^{-1}R(y,t)\,\Phi(y,0,t,k)\,dy,\qquad D(k)=L(-k)N(k)-N(k)L(k).
\]
Then $K=\hS^{-1}L\hS$, and Lemmas~\ref{lem:wall} and \ref{lem:robin} become
\begin{equation}\label{eq:exact}
\partial_t\hS=(T-L)\,\hS,\qquad\partial_t\Omega=\hS(-k)^{-1}D(k)\,\hS(k).
\end{equation}
The matrix $L$ is anti-Hermitian and has trace $0$, and $|L|\le g$, because $\Phi$ is unitary. We call $\Phi(y,0)$ for $0\le y\le1$, $L$ and $D$ the \emph{local matrices}: they are determined by the values of $v$ and $G$ on the interval $[0,1]$ next to the wall alone, whereas $\hS$ depends on $v$ on the whole half-line.

\emph{Step 2: the local matrices for large $k$.} Let $|k|\ge1$ and $M(y)=e^{iky\sigma_3}\Phi(y,0)$. Then $M$ is unitary, $M(0)=I$, and $M'=\begin{pmatrix}0&ve^{2iky}\\-\bar ve^{-2iky}&0\end{pmatrix}M$. We claim that, with $C$ depending only on $\sup_t\|v(t)\|_{H^1}$,
\begin{equation}\label{eq:Mexp}
\begin{aligned}
&|M-I|+|\partial_k M|\le\frac{C}{|k|}\quad\text{for the off-diagonal entries, and}\\
&|M_{jj}-1|+|\partial_kM_{jj}|+|\partial_yM_{jj}|+|\partial_y\partial_kM_{jj}|\le\frac C{|k|}.
\end{aligned}
\end{equation}
Indeed $M_{12}(y)=\int_0^yv\,e^{2iks}M_{22}\,ds$. Integrating by parts, with $|M_{22}|\le1$ and $|\partial_sM_{22}|\le|v|$, gives $|M_{12}|\le\bigl(2\sup|v|+\|v'\|_{L^1(0,1)}+\|v\|^2_{L^2(0,1)}\bigr)/(2|k|)$, and the same for $M_{21}$. Then $\partial_yM_{11}=ve^{2iky}M_{21}=O(1/k)$, so $M_{11}-1=O(1/k)$; similarly for $M_{22}$. The matrix $\partial_kM$ is bounded, by Gronwall's inequality for the differentiated system, and repeating the integration by parts for $\partial_kM_{12}=\int_0^ye^{2iks}v\,(2isM_{22}+\partial_kM_{22})\,ds$ gives the bounds on the $k$-derivatives.

Now $\Phi^{-1}R\,\Phi=M^*\tilde RM$ with $\tilde R=\begin{pmatrix}0&-iGe^{2iky}\\-i\bar Ge^{-2iky}&0\end{pmatrix}$. The diagonal entry $(M^*\tilde RM)_{11}$ contains a factor $M_{21}$ or $\overline{M_{21}}$ in each term, so by \eqref{eq:Mexp}
\begin{equation}\label{eq:L11}
|L_{11}(k)|+|\partial_kL_{11}(k)|\le\frac{Cg}{|k|},\qquad L_{22}=-L_{11}.
\end{equation}
For the off-diagonal entry, $(M^*\tilde RM)_{12}=-iGe^{2iky}(1+\varepsilon)+O(|G|/k^2)$ with $\varepsilon=\overline{M_{11}}M_{22}-1$. The main term is computed by one integration by parts, using $G(1,t)=0$:
\[
-i\int_0^1G\,e^{2iky}\,dy=\frac{G(0,t)}{2k}+\frac{f(k)}{k},\qquad f(k)=\frac12\int_0^1G_y\,e^{2iky}\,dy .
\]
The term with $\varepsilon$ is integrated by parts once more; there is no boundary term, because $\varepsilon(0)=0$ and $G(1)=0$, and $\varepsilon$, $\partial_y\varepsilon$ are $O(1/k)$. Hence
\begin{equation}\label{eq:L12}
L_{12}(k)=\frac{G(0,t)}{2k}+\frac{f(k)}{k}+\rho(k),\qquad|\rho|+|\partial_k\rho|\le\frac{Cg}{k^2},\qquad|f|+|\partial_kf|\le Cg,\quad\|f\|_{L^2(\mathbb R)}\le Cg,
\end{equation}
where the last bound is Plancherel's theorem. Also $L_{21}=-\overline{L_{12}}$.

\emph{Step 3: the matrix $D$.} With $N=\diag(2k+iq,-(2k-iq))$ and \eqref{eq:L11},
\[
D_{11}=(2k+iq)\bigl(L_{11}(-k)-L_{11}(k)\bigr),\qquad D_{22}=(2k-iq)\bigl(L_{11}(-k)-L_{11}(k)\bigr),
\]
so $|D_{11}|+|D_{22}|+|\partial_kD_{11}|+|\partial_kD_{22}|\le Cg$. These entries need not decay as $k\to\infty$. For the off-diagonal entry, \eqref{eq:L12} gives
\[
D_{12}=-(2k-iq)L_{12}(-k)-(2k+iq)L_{12}(k)=-\frac{iq\,G(0,t)}{k}+\frac{(2k-iq)f(-k)-(2k+iq)f(k)}{k}+O\Bigl(\frac gk\Bigr).
\]
The two terms $\pm G(0,t)$ of order $1$ have cancelled. This is the Robin structure again: the entries of $N$ are $2k\pm iq$ with opposite signs, and $L_{12}$ is odd in $k$ to leading order. For $|k|\le1$ we use simply $|L|+|\partial_kL|\le Cg$. Altogether, for all real $k$,
\begin{equation}\label{eq:Dbounds}
|D|+|\partial_kD|\le Cg,\qquad D_{12}=d_1+d_2,\quad|d_1|\le\frac{Cg}{\langle k\rangle},\quad\|d_2\|_{L^2(\mathbb R)}\le Cg,
\end{equation}
and the same for $D_{21}$.

\emph{Step 4: three global bounds.} First, by Lemmas~\ref{lem:bL2} and \ref{lem:apriori},
\[
\|b(\cdot;t)\|_{L^2(\mathbb R)}\le\sqrt\pi\,\|v(t)\|_{L^2}\le C\qquad\text{for all }t .
\]
Second, since $\Omega$ is $N$ between two unitary matrices, $|\Omega_{12}|\le C\langle k\rangle$; more precisely Lemma~\ref{lem:LL}(ii) gives $|\Omega_{12}|\le C\langle k\rangle(|b|+|b'|)$. With $|\Omega_{22}|=|\Delta|\ge c\langle k\rangle$,
\[
|\tr(k;t)|\le C,\qquad\|\tr(\cdot;t)\|_{L^2}\le C .
\]
Third, let $\mathcal N(t)=\bigl\|\langle k\rangle^{-1}\partial_kS(\cdot;t)\bigr\|_{L^2(\mathbb R)}$. By \eqref{eq:exact}, $S$ satisfies $\partial_tS=-2ik^2[\sigma_3,S]+(T_1-L)S$, where $T_1=T+2ik^2\sigma_3$ is anti-Hermitian and $\partial_kT_1=2\begin{pmatrix}0&v(0,t)\\-\overline{v(0,t)}&0\end{pmatrix}$. Differentiating in $k$, $W=\partial_kS$ satisfies
\[
\partial_tW=-2ik^2[\sigma_3,W]+(T_1-L)W\;-\;4ik\,[\sigma_3,S]+(\partial_kT_1-\partial_kL)\,S .
\]
The first two terms preserve the norm of $W$: they multiply $W$ by anti-Hermitian matrices on the left and on the right. The commutator $[\sigma_3,S]$ contains only the off-diagonal entries of $S$, so $|[\sigma_3,S]|\le4|b|$. Therefore
\[
|\partial_kS(k;t)|\le|\partial_kS(k;0)|+C\int_0^t\bigl(|k|\,|b(k;s)|+|v(0,s)|+g(s)\bigr)\,ds .
\]
Divide by $\langle k\rangle$ and take the $L^2(dk)$ norm. The first global bound gives
\begin{equation}\label{eq:Nt}
\mathcal N(t)\le\mathcal N(0)+C(1+t).
\end{equation}
Here $\mathcal N(0)<\infty$, because $\partial_k\psi(0,0,\cdot)\in L^2$ when $xv(\cdot,0)\in L^2$: extend $v(\cdot,0)$ by zero to the whole line; the extension is in $L^2$ with weight $x$, and for such potentials the Jost solutions at a fixed point have $k$-derivative in $L^2$ \cite{Z}. Note that we do not need, and do not have, a bound on $k\,b(k;t)$ at each $k$; the bound in $L^2(dk)$ is enough.

\emph{Step 5: the formula for $\partial_t\tr$.} Since $\hS(-k)^{-1}=\hS(-k)^*$, the second formula in \eqref{eq:exact} gives
\[
\partial_t\Omega_{12}=e^{4ik^2t}\,p,\qquad p=a'aD_{12}+a'bD_{11}-b'aD_{22}-b'bD_{21},
\]
\[
\partial_t\Omega_{22}=P,\qquad P=\bar a'aD_{22}+\bar b'bD_{11}+\bar b'aD_{12}+\bar a'bD_{21}.
\]
By Lemma~\ref{lem:LL}, $\tr=-\overline{\Omega_{12}}/\Omega_{22}$ and $\Omega_{22}=-\Delta$. Hence
\begin{equation}\label{eq:dtr}
\partial_t\tr=\frac{e^{-4ik^2t}\,\bar p+\tr\,P}{\Delta}.
\end{equation}
By \eqref{eq:Dbounds} and $|a|,|b|\le1$,
\[
|p|\le|d_1|+|d_2|+Cg\,(|b|+|b'|),\qquad|p|+|P|\le Cg .
\]

\emph{Step 6: the bounds in $L^1\cap L^2$ and the weight.} By the first global bound, $\|p\|_{L^2}\le Cg$. Since $|\Delta|\ge c\langle k\rangle$ and $\langle k\rangle^{-1}\in L^2$, formula \eqref{eq:dtr} gives
\[
\|\partial_t\tr\|_{L^1}\le C\bigl(\|p\|_{L^2}+g\|\tr\|_{L^2}\bigr)\le Cg,\qquad\|\partial_t\tr\|_{L^2}+\|k\,\partial_t\tr\|_{L^2}\le C\bigl(\|p\|_{L^2}+g\|\tr\|_{L^2}\bigr)\le Cg .
\]
Also $|\partial_t\tr|\le Cg/\langle k\rangle$ at each $k$.

\emph{Step 7: the $k$-derivative.} Let $\varsigma(k)=|\partial_kS(k;t)|+|\partial_kS(-k;t)|$, so that $\|\varsigma/\langle k\rangle\|_{L^2}\le2\mathcal N(t)$. Differentiating the expressions of Step 5 and using \eqref{eq:Dbounds},
\[
|\partial_kp|+|\partial_kP|\le Cg\,(1+\varsigma),\qquad|\partial_k\Delta|\le C\,(1+\langle k\rangle\varsigma).
\]
Differentiate \eqref{eq:dtr}. The derivative of the phase $e^{-4ik^2t}$ produces the factor $-8ikt$. We obtain
\[
|\partial_k\partial_t\tr|\le C\Bigl(t\,|p|+\frac{g\,(1+\varsigma)}{\langle k\rangle}+\frac{g\,|\partial_k\tr|}{\langle k\rangle}+\frac{|\partial_k\Delta|\,|\partial_t\tr|}{\langle k\rangle}\Bigr),
\]
and the last term is at most $Cg(\langle k\rangle^{-2}+\varsigma\langle k\rangle^{-1})$ by Step 6. So, for each $k$,
\[
|\partial_t\partial_k\tr(k;t)|\le A(k;t)+\frac{Cg(t)}{\langle k\rangle}\,|\partial_k\tr(k;t)|,\qquad\|A(\cdot;t)\|_{L^2}\le Cg(t)(1+t),
\]
where $A$ collects the other terms and its norm is bounded by \eqref{eq:Nt}. Let $[t_1,t_2]$ be the time interval of the statement, on which $|\Delta|\ge c(1+|k|)$ holds. Gronwall's inequality, applied for each fixed $k$, gives
\[
|\partial_k\tr(k;t)|\le e^{C\int_0^\infty g(s)\,ds}\Bigl(|\partial_k\tr(k;t_1)|+\int_{t_1}^tA(k;s)\,ds\Bigr).
\]
Now take $L^2$ norms in $k$. The function $\tr(\cdot;t_1)$ is in $H^{1,1}$, by \cite[Lemma 3.11]{LL} applied to $v(\cdot,t_1)$, and $\int_0^\infty(1+s)g(s)\,ds<\infty$. So $\|\partial_k\tr(\cdot;t)\|_{L^2}$ is bounded uniformly in $t\ge t_1$. Inserting this in the inequality for $\partial_t\partial_k\tr$ gives $\|\partial_k\partial_t\tr\|_{L^2}\le C(1+t)g(t)$. Together with Step 6 this is (d).
\end{proof}

\begin{proof}[Proof of Lemma~\ref{lem:rep}]
\emph{Idea.} On the full line the Riemann--Hilbert problem is built from two Jost solutions, one normalized at $+\infty$ and one at $-\infty$. On the half-line only the first exists; this is $\psi_2$. The second is manufactured from the mirror image: the first column of $M$ is the solution of the $x$-part whose value at the wall is $N^\flat(k)\psi_1(0,-k)$, that is, the Jost vector at the reflected frequency $-k$, weighted by the reflection factors of the Robin wall. The Wronskian of the two columns is $\Delta$, so $\Delta$ plays the role that $a(k)$ plays on the full line; this is why its zeros are the poles and why the half-line problem has the same form as a full-line one. We check the defining properties of the Riemann--Hilbert problem one by one: analyticity, the jump, the residues, and the behaviour at infinity. Uniqueness then identifies $M$ with $m_{\sigma(t)}$. Nowhere do we divide by $a$, which is why the lemma also holds at the exceptional point. Throughout, $t$ is fixed and omitted, and $E=e^{ikx\sigma_3}$.

\emph{Analyticity.} The transfer matrix $\Phi(x,0,k)$ is entire in $k$, $N^\flat$ is a polynomial, and $\psi_1(0,-k)$ and $\psi_2(x,k)$ are analytic for $k\in\mathbb C_+$ and continuous on $\Cp$. So $M$ is analytic in $\mathbb C_+$ except at the zeros of $\Delta$, and continuous up to the real axis.

\emph{The jump.} Let $k$ be real. Both columns of $ME^{-1}$ solve the $x$-part of the Lax pair, so $ME^{-1}=\psi(x,k)\,C(k)$ with a matrix $C$ that does not depend on $x$. At $x=0$ we find $C=\psi(0,k)^{-1}\bigl(N^\flat\psi_1(0,-k)/\Delta,\ \psi_2(0,k)\bigr)$. Its second column is $(0,1)^T$. Since $\det\psi=1$, the rows of $\psi(0,k)^{-1}$ are $(a,-b)$ and $(b^\sharp,a^\sharp)$, and $N^\flat\psi_1(0,-k)=\bigl((2k-iq)a^\sharp(-k),(2k+iq)b^\sharp(-k)\bigr)^T$. The first row gives $\Delta$, as in the proof of Lemma~\ref{lem:LL}(iii). The second row gives
\[
(2k-iq)\,b^\sharp(k)\,a^\sharp(-k)+(2k+iq)\,a^\sharp(k)\,b^\sharp(-k),
\]
which for real $k$ is the complex conjugate of the bracket in the formula for $\Omega_{12}$ in the proof of Lemma~\ref{lem:LL}(ii). Dividing by $\Delta=-\Omega_{22}$, the first column of $C$ is $(1,r)^T$ with $r=e^{4ik^2t}\tr$. Hence
\[
M_+=\psi\begin{pmatrix}1&0\\r&1\end{pmatrix}E,\qquad M_-=\sigma_2\overline{M_+}\sigma_2=\psi\begin{pmatrix}1&-\bar r\\0&1\end{pmatrix}E,
\]
because $\sigma_2\bar\psi\sigma_2=\psi$ and $\sigma_2\bar E\sigma_2=E$ for real $k$. Therefore
\[
M_-^{-1}M_+=E^{-1}\begin{pmatrix}1&\bar r\\0&1\end{pmatrix}\begin{pmatrix}1&0\\r&1\end{pmatrix}E=\begin{pmatrix}1+|r|^2&\bar re^{-2ikx}\\re^{2ikx}&1\end{pmatrix}.
\]

\emph{The residues.} Let $\xi$ be a zero of $\Delta$ in $\mathbb C_+$. By Lemma~\ref{lem:LL}(iii), $N^\flat(\xi)\psi_1(0,-\xi)=\lambda\,\psi_2(0,\xi)$ with $\lambda=\hl\,e^{4i\xi^2t}$. Since $\Phi(x,0,\xi)\psi_2(0,\xi)=\psi_2(x,\xi)$, the first column of $M$ has at $\xi$ the residue
\[
\frac{\lambda}{\dot\Delta(\xi)}\,\psi_2(x,\xi)\,e^{i\xi x}=c\,e^{2i\xi x}\,M_2(x,\xi),\qquad c=\frac{\lambda}{\dot\Delta(\xi)}=e^{4i\xi^2t}\,\tc,
\]
where $M_2$ is the second column. The second column has no pole. This is the residue condition, at $\theta=kx$. The condition at $\bar\xi$ holds by the symmetry.

\emph{Infinity.} Let $n=(n_1,n_2)^T$ be the first column of $M$. It satisfies $n_1'=vn_2$, $n_2'=2ikn_2-\bar vn_1$, and $n(0)=N^\flat\psi_1(0,-k)/\Delta$. As $k\to\infty$ in $\Cp$ we have $a^\sharp(-k)\to1$, $b^\sharp(-k)\to0$ and $\Delta/(2k)\to1$, so $n(0)\to(1,0)^T$. In integral form,
\[
n_2(x)=e^{2ikx}n_2(0)-\int_0^xe^{2ik(x-y)}\bar v(y)n_1(y)\,dy,\qquad n_1(x)=n_1(0)+\int_0^xv(y)n_2(y)\,dy ,
\]
and $|e^{2ik(x-y)}|\le1$ for $0\le y\le x$ and $\im k\ge0$. Since $v\in L^1$, Gronwall's inequality gives $|n(x)|\le|n(0)|e^{\|v\|_{L^1}}$, and the usual argument for Volterra equations with an oscillatory kernel gives $n_2\to0$ and then $n_1\to1$ as $k\to\infty$. The second column $\psi_2e^{-ikx}$ tends to $(0,1)^T$ and satisfies $2i\lim k\,(\psi_2e^{-ikx})_1=v(x)$; these are standard properties of the Jost solution. So $M\to I$.

\emph{Conclusion.} We have $\det M\equiv1$: by the proof of Lemma~\ref{lem:LL}(iii) and $\det\Phi=1$, the determinant of the two columns is $\Delta/\Delta$. The zeros of $\Delta$ in $\mathbb C_+$ are finite in number, because $\Delta(k)/k\to2$ and there are no real zeros. The solution of the Riemann--Hilbert problem is unique: if $m$ is another solution, then $\det m\equiv1$, and $Mm^{-1}$ has no jump on $\mathbb R$, no poles (the residue conditions cancel), and tends to $I$; by Liouville's theorem it is $I$. So $M=m_{\sigma(t)}(x,0,\cdot)$, and $u_{\sigma(t)}(x,0)=2i\lim k\,M_{12}=v(x,t)$.
\end{proof}

\begin{proof}[Proof of Lemma~\ref{lem:uniform}]
\emph{Idea.} The matrix $m^{\rad}$ solves the Riemann--Hilbert problem of the radiation alone, without solitons. Its columns are Jost solutions of a potential. For real $k$ these have constant length, as in Lemma~\ref{lem:two}, and this gives a bound that holds for all $x$ and $t$ at once. Usually such bounds are obtained from the long-time analysis of the Riemann--Hilbert problem by steepest descent. Here that is not needed: we only want boundedness, not asymptotics. On the real axis boundedness follows from unitarity and from $|1/a|^2=1+|r|^2$; inside the half-plane it follows from the Phragm\'en--Lindel\"of principle, since the columns are analytic and bounded there for each fixed $(x,t)$. The price is that we must know that the solution of the Riemann--Hilbert problem comes from a potential, which is Zhou's theorem.

By Zhou's theory \cite{Z}, the Riemann--Hilbert problem with data $(e^{4ik^2t}r_\infty,\emptyset)$ has a unique solution for every $(x,t)$. The function $u^{\rad}(x,t)=2i\lim k\,m^{\rad}_{12}$ lies in $H^{1,1}(\mathbb R)$ for each $t$, and its scattering data are $(e^{4ik^2t}r_\infty,\emptyset)$. Let $(\tilde\chi,\chi)$ and $(\phi,\tilde\phi)$ be the Jost matrices of $u^{\rad}(\cdot,t)$ normalized by $e^{-ikx\sigma_3}$ at $x=+\infty$ and at $x=-\infty$, and let $a(k)$ be the corresponding coefficient, $\phi=a\tilde\chi+b\chi$. Then
\[
m^{\rad}_+=\bigl(\phi\,e^{ikx}/a,\ \chi\,e^{-ikx}\bigr),\qquad m^{\rad}_-=\bigl(\tilde\chi\,e^{ikx},\ \tilde\phi\,e^{-ikx}/\bar a\bigr)\qquad\text{on }\mathbb R ;
\]
one checks directly from $\phi=a\tilde\chi+b\chi$ and $\tilde\phi=-\bar b\tilde\chi+\bar a\chi$ that these have the jump $\begin{pmatrix}1+|r|^2&\bar re^{-2ikx}\\re^{2ikx}&1\end{pmatrix}$ with $r=b/a$.

\emph{On the real axis.} For real $k$ both Jost matrices are in $SU(2)$, so each of their columns has length $1$. Also $|a|^2+|b|^2=1$, so $1/|a|^2=1+|r|^2$. Hence each column of $m^{\rad}_\pm$ has length at most $(1+\|r_\infty\|_\infty^2)^{1/2}$, for all $x$, $t$ and $k$. This is the first statement.

\emph{In the upper half-plane.} There $m^{\rad}=(\phi e^{ikx}/a,\chi e^{-ikx})$. For fixed $(x,t)$ the entries of $\phi e^{ikx}$ and $\chi e^{-ikx}$ are analytic and bounded in $\mathbb C_+$ and have modulus at most $1$ on $\mathbb R$; by the Phragm\'en--Lindel\"of principle they have modulus at most $1$ in $\mathbb C_+$. The function $a$ does not depend on $x$ or $t$. It is continuous on $\Cp$, tends to $1$ at infinity, and has no zeros in $\Cp$, because there are no discrete data and $|a|^{-2}=1+|r_\infty|^2$ on $\mathbb R$. So $1/a$ is bounded and analytic in $\mathbb C_+$, and by the same principle $|1/a|\le(1+\|r_\infty\|_\infty^2)^{1/2}$ there. Hence $|m^{\rad}|\le C$ on $\mathbb C_+$, uniformly in $(x,t)$. On a compact subset of $\mathbb C_+$ the Cauchy estimates bound the $k$-derivative.
\end{proof}

\begin{proof}[Proof of Proposition~\ref{prop:lip}]
\emph{Idea.} The data are of two kinds, and they call for different tools. The reflection coefficient gives a jump on the real axis; if it changes a little, the jump changes a little, and such problems can be compared by a perturbation series. The zeros and norming constants give poles; a pole is not a small perturbation of no pole, so a series is of no use, but there are only finitely many of them and their conditions can be solved exactly. The proof therefore separates the two.

\emph{The solitons: an exact formula (Step 1).} The poles are removed by the classical device known as dressing, or as the Darboux or B\"acklund transformation: the solution with $N$ poles equals a rational matrix $D(k)$ times the solution $m^\natural$ of a problem without poles. For one pole $\xi$,
\[
D(k)=I+\frac{\bar\xi-\xi}{k-\bar\xi}\,P,
\]
where $P$ is the orthogonal projection onto a vector $\phi$. On the range of $P$ this is the Blaschke factor $(k-\xi)/(k-\bar\xi)$, and on its orthogonal complement it is $1$; so $D$ is a matrix version of a Blaschke factor, and the direction of $\phi$ carries the norming constant. For $N$ poles, $D$ is a product of $N$ such factors, and the conditions that determine it form an $N\times N$ linear system. All that this step needs from the radiation is the matrix $m^\natural$ at the $N$ points $\xi_j$. The one thing to prove is that the linear system can be solved with a bound that does not depend on $x$ or $t$. For zeros on the imaginary axis its matrix is, up to the factor $i$, positive definite, and it is bounded below because the vectors $\phi_j$ have length at least a fixed constant when $x\ge0$. This is where the two restrictions of the proposition are used: the zeros lie on $i\mathbb R_+$, and $x\ge0$.

\emph{The radiation: a small-norm argument (Step 2).} For two problems without poles, the quotient of the solutions has a jump close to the identity, and a Riemann--Hilbert problem with such a jump is solved by a Neumann series. The tools are the boundedness of the Cauchy projection on $L^2$ and a bound for one of the two solutions on the real axis, uniform in $x$ and $t$; the latter is Lemma~\ref{lem:uniform}.

\emph{Putting them together (Step 3).} A small change of the reflection coefficient changes $m^\natural$ a little, both in the term that gives the radiation part of the solution and at the points $\xi_j$. The soliton part is a smooth function of finitely many quantities with bounded derivatives. Note that no long-time analysis enters: both solutions are reconstructed at time $0$ from data that are close, and the uniformity in $t$ comes only from the two bounds just mentioned.

\emph{Step 1 (adding the poles).} Let $\sigma=(r,\{\xi_j,c_j\})$ with $\xi_j=i\eta_j$, and let
\[
B(k)=\prod_l\frac{k-\xi_l}{k-\bar\xi_l},\qquad\beta_j=\dot B(\xi_j)=\frac{\prod_{l\ne j}(\xi_j-\xi_l)}{\prod_l(\xi_j-\bar\xi_l)}.
\]
On the real axis $|B|=1$. Let $m^\natural$ be the solution of the problem \emph{without poles} whose reflection coefficient is $rB$. Put $\gamma_j=c_je^{2i\theta(\xi_j)}$ and
\[
\phi_j=m^\natural(\xi_j)\begin{pmatrix}1\\-\beta_j\gamma_j\end{pmatrix},\qquad\Gamma_{jl}=\frac{\langle\phi_j,\phi_l\rangle}{\xi_l-\bar\xi_j},\qquad D(k)=I-\sum_{j,l}\frac{\phi_j\,(\Gamma^{-1})_{jl}\,\phi_l^*}{k-\bar\xi_l},
\]
where $\langle\phi_j,\phi_l\rangle=\phi_j^*\phi_l$. Then
\[
m_\sigma(k)=D(k)\,m^\natural(k)\begin{pmatrix}1/B(k)&0\\0&1\end{pmatrix}.
\]
We check this. Conjugation by $\diag(1/B,1)$ turns the jump with $rB$ into the jump with $r$, because $\bar B=1/B$ on $\mathbb R$, and $D$ has no jump. By the definition of $\Gamma$, $D(\xi_j)\phi_j=0$ for every $j$. In $\mathbb C_+$ the second column of $m_\sigma$ is $Dm^\natural_2$, which is analytic, and the first column $Dm^\natural_1/B$ has at $\xi_j$ the residue $D(\xi_j)m^\natural_1(\xi_j)/\beta_j$. Since $D(\xi_j)\phi_j=0$, this equals $\gamma_jD(\xi_j)m^\natural_2(\xi_j)$, which is the residue condition. The dressing matrix satisfies $D(\bar k)^*=D(k)^{-1}$ and $\det D=B$. For a $2\times2$ matrix $A$ we have $\sigma_2\bar A\sigma_2=\overline{\det A}\,(A^*)^{-1}$, so $\sigma_2\overline{D(\bar k)}\sigma_2=\overline{B(\bar k)}\,D(k)=D(k)/B(k)$. This gives the symmetry of $m_\sigma$, and with it the condition at $\bar\xi_j$. If $c_j=0$ the residue at $\xi_j$ vanishes, so there is no pole there, as it should be. Reading off the coefficient of $1/k$,
\begin{equation}\label{eq:dress}
u_\sigma=u^\natural-2i\sum_{j,l}(\phi_j)_1\,(\Gamma^{-1})_{jl}\,\overline{(\phi_l)_2},
\end{equation}
where $u^\natural$ is the function reconstructed from $m^\natural$.

\emph{Step 2 (two problems without poles).} Let $m'$ and $m''$ be solutions without poles, with reflection coefficients $\rho'$, $\rho''$ and jump matrices $v'$, $v''$, so that $m'_+=m'_-v'$ and $m''_+=m''_-v''$. Suppose that $m''_\pm$ is bounded on $\mathbb R$ by a constant $C_0$. Consider the quotient $\nu=m'(m'')^{-1}$. On the real axis
\[
\nu_+=m'_-v'(v'')^{-1}(m''_-)^{-1}=\nu_-\bigl(I+W\bigr),\qquad W=m''_-\,(v'v''^{-1}-I)\,(m''_-)^{-1} .
\]
So $\nu$ solves a Riemann--Hilbert problem whose jump $I+W$ is close to the identity. Since $|e^{2i\theta}|=1$ on $\mathbb R$ and $|\rho'|,|\rho''|$ are bounded, $|v'v''^{-1}-I|\le C|\rho'-\rho''|$ pointwise; and $\det m''=1$, so the inverse of $m''_-$ is bounded as well. Hence $\|W\|_{L^1\cap L^\infty}\le C\|\rho'-\rho''\|_{L^1\cap L^\infty}$. Now write $\mu=\nu_-$. The jump relation is equivalent to the integral equation $\mu=I+\mathcal C_-(\mu W)$ (Appendix~\ref{app:facts}). The operator $f\mapsto\mathcal C_-(fW)$ has norm at most $\|W\|_\infty$ on $L^2$. For $\|W\|_\infty\le1/2$ the equation is solved by a Neumann series, and $\|\mu-I\|_{L^2}\le2\|W\|_{L^2}$. Then $\nu(k)-I=\frac1{2\pi i}\int_{\mathbb R}\frac{(\mu W)(s)}{s-k}\,ds$, and $\int_{\mathbb R}|\mu W|\,ds\le\int_{\mathbb R}|W|\,ds+\|\mu-I\|_{L^2}\|W\|_{L^2}\le C\|W\|_{L^1\cap L^2}$. This gives two estimates, with constants depending only on $C_0$ and the sup norms of $\rho'$, $\rho''$. Letting $k\to\infty$,
\[
|u'-u''|=\Bigl|\frac1\pi\int_{\mathbb R}(\mu W)_{12}\,ds\Bigr|\le C\|\rho'-\rho''\|_{L^1\cap L^\infty},
\]
and, for $k\in\mathbb C_+$ at distance at least $d$ from the real axis,
\[
|m'(k)-m''(k)|=|(\nu(k)-I)m''(k)|\le\frac{C}{d}\,\|\rho'-\rho''\|_{L^1\cap L^\infty}\,|m''(k)| .
\]

\emph{Step 3 (comparison).} Apply Step 1 to $\sigma$ and to $\sigma_\infty(t)$, with Blaschke products $B$ and $B_\infty$, and reconstruction at time $0$, so that $\theta(\xi_j)=\xi_jx$. The corresponding problems without poles have reflection coefficients $\rho'=rB$ and $\rho''=r_\infty(t)B_\infty$. Since $B$ depends smoothly on the zeros,
\[
\|\rho'-\rho''\|_{L^1\cap L^\infty}\le\|r-r_\infty(t)\|_{L^1\cap L^\infty}+C\sum_j|\xi_j-\xi_{j,\infty}| .
\]
The function $\tr_\infty B_\infty$ is in $H^{1,1}$ and has the same modulus as $\tr_\infty$. So Lemma~\ref{lem:uniform}, applied to it, bounds $m''=m^\natural_\infty$ on $\mathbb R$, and bounds $m^\natural_\infty$ and its $k$-derivative near the points $\xi_{j,\infty}$, uniformly in $(x,t)$. Step 2 then shows that $u^\natural$ and the vectors $m^\natural(\xi_j)$ of the two problems differ by at most $C(\|r-r_\infty(t)\|_{L^1\cap L^\infty}+\sum_j|\xi_j-\xi_{j,\infty}|)$. By \eqref{eq:dress} it remains to see that the sum in \eqref{eq:dress} is a Lipschitz function of the quantities $m^\natural(\xi_j)$, $\xi_j$ and $c_j$, uniformly in $x\ge0$ and $t$.
\begin{itemize}
\item For $\xi_j=i\eta_j$ and $x\ge0$, $|e^{2i\xi_jx}|=e^{-2\eta_jx}\le1$, so $|\gamma_j|\le|c_j|$. The constants $c_{j,\infty}(t)=e^{4i\xi_{j,\infty}^2t}\tc_{j,\infty}$ have modulus $|\tc_{j,\infty}|$ for every $t$, since $\xi_{j,\infty}^2$ is real.
\item The vector $(1,-\beta_j\gamma_j)^T$ has length between $1$ and $(1+|\beta_jc_j|^2)^{1/2}$, whatever the value of $c_j$; so no lower bound on $|c_j|$ is needed, and $c_j=0$ is allowed. The numbers $\beta_j$ are smooth and bounded functions of the zeros, because the $\eta_j$ are separated.
\item $m^\natural(\xi_j)$ is bounded, and so is its inverse, since $\det m^\natural=1$. So $|\phi_j|$ is bounded above and below.
\item The matrix $i\Gamma$ has the entries $\langle\phi_j,\phi_l\rangle/(\eta_j+\eta_l)$. It is the entrywise product of a Gram matrix with positive diagonal and the positive-definite Cauchy matrix $(1/(\eta_j+\eta_l))$, so it is positive definite, with smallest eigenvalue at least $\min_j|\phi_j|^2$ times that of the Cauchy matrix. Hence $\Gamma^{-1}$ is bounded uniformly.
\item The only place where $x$ enters explicitly is $e^{2i\xi_jx}$, with $\partial_\xi e^{2i\xi x}=2ix\,e^{2i\xi x}$, and $xe^{-2\eta x}\le C$ on $x\ge0$.
\end{itemize}
We now put these facts together. Write $\Sigma$ for the sum in \eqref{eq:dress}, and collect its arguments in one point
\[
p=\bigl(M_j,\eta_j,c_j\bigr)_{j=1,\dots,n},\qquad M_j=m^\natural(\xi_j)\in\mathbb C^{2\times2},\quad\xi_j=i\eta_j ;
\]
$x\ge0$ is a parameter. Let $p''$ be the point of the limit data, with $M_j''=m^\natural_\infty(\xi_{j,\infty})$, and let $\mathcal K$ be the set of points $p$ with $|M_j-M_j''|\le\epsilon_1$, $|\eta_j-\eta_{j,\infty}|\le\epsilon_1$ and $|c_j|\le|\tc_{j,\infty}|+1$. The set $\mathcal K$ is convex. If $\epsilon_1$ is small, then on $\mathcal K$ the $\eta_j$ are separated from each other and from $0$, the $M_j$ are bounded, and $|\det M_j|\ge\frac12$, so the $M_j^{-1}$ are bounded as well; all this uniformly in $x$ and $t$, because the $M_j''$ are bounded uniformly. The sum $\Sigma$ is built from $p$ in five steps, and at each step the result and its first derivatives with respect to $p$ and $\bar p$ are bounded on $\mathcal K$, uniformly in $x\ge0$:
\begin{enumerate}
\item $\gamma_j=c_je^{-2\eta_jx}$. Here $|\gamma_j|\le|c_j|$, $|\partial\gamma_j/\partial c_j|\le1$ and $|\partial\gamma_j/\partial\eta_j|=2x|c_j|e^{-2\eta_jx}\le|c_j|/(e\,\eta_j)$. This is the only place where $x$ enters.
\item $\beta_j=\dot B(\xi_j)=\frac1{2i\eta_j}\prod_{l\ne j}\frac{\eta_j-\eta_l}{\eta_j+\eta_l}$, a rational function of the $\eta$'s whose denominators are bounded away from $0$.
\item $\phi_j=M_j(1,-\beta_j\gamma_j)^T$, a polynomial in the previous quantities. Moreover $|\phi_j|\ge|M_j^{-1}|^{-1}\ge c_*>0$, because the vector $(1,-\beta_j\gamma_j)^T$ has length at least $1$.
\item $\Gamma_{jl}=\langle\phi_j,\phi_l\rangle/\bigl(i(\eta_j+\eta_l)\bigr)$, and then $\Gamma^{-1}$. The entries of $\Gamma$ are bounded with bounded derivatives. By the fourth point above, the smallest eigenvalue of $i\Gamma$ is at least $c_*^2$ times that of the Cauchy matrix, so $\|\Gamma^{-1}\|\le C$. The derivatives of the inverse are given by $\partial(\Gamma^{-1})=-\Gamma^{-1}(\partial\Gamma)\Gamma^{-1}$, and are therefore bounded.
\item $\Sigma=-2i\sum_{j,l}(\phi_j)_1(\Gamma^{-1})_{jl}\overline{(\phi_l)_2}$, a polynomial in the entries of $\phi$, $\bar\phi$ and $\Gamma^{-1}$.
\end{enumerate}
By the chain rule, $\Sigma$ is continuously differentiable on $\mathcal K$ as a function of the real and imaginary parts of $p$, with gradient bounded by a constant $L$ that does not depend on $x\ge0$ or on $t$. Let $p$ be the point of the data $\sigma$. If the $\epsilon$ of the statement is small enough, then $p\in\mathcal K$, and so is the segment from $p''$ to $p$. The mean value theorem along this segment gives
\[
|\Sigma(p)-\Sigma(p'')|\le L\,|p-p''|\le L\sum_j\bigl(|M_j-M_j''|+|\eta_j-\eta_{j,\infty}|+|c_j-c_{j,\infty}(t)|\bigr).
\]
Finally $|M_j-M_j''|\le|m'(\xi_j)-m''(\xi_j)|+|m''(\xi_j)-m''(\xi_{j,\infty})|$, where $m'$ and $m''$ are the solutions without poles for $\rho'$ and $\rho''$. The first term is at most $C\|\rho'-\rho''\|_{L^1\cap L^\infty}$ by Step 2, and the second is at most $C|\xi_j-\xi_{j,\infty}|$ by the bound on the $k$-derivative in Lemma~\ref{lem:uniform}. Together with the bound for $u^\natural$, this is the estimate of the proposition. The time enters $r_\infty(t)$ only through the factor $e^{4ik^2t}$ of modulus $1$, which does not change the norms.
\end{proof}

\begin{proof}[Proof of Theorem~\ref{thm:main}]
\emph{Idea.} At a late time $t$ we freeze the picture. The function $v(\cdot,t)$ is reconstructed from its own data $\sigma(t)$, and $U(\cdot,t)$ from the limit data $\sigma_\infty(t)$. The two sets of data are close by Corollary~\ref{cor:limit}, so the two functions are close by Proposition~\ref{prop:lip}. Three results are combined: the reconstruction of $v(\cdot,t)$ from its data at each fixed time (Lemma~\ref{lem:rep}), the convergence of the data with a rate (Corollary~\ref{cor:limit}), and the stability of the reconstruction (Proposition~\ref{prop:lip}). The only point that needs care is the phase $e^{4i\xi^2t}$ of the norming constants: a small error in a zero $\xi_j$ is multiplied by $t$, and this is the origin of the weight $1+s$ in the estimate.

\emph{Step 1: $v(\cdot,t)$ is reconstructed from $\sigma(t)$.} Fix $t\ge t_0$. By Corollary~\ref{cor:limit}, $\Delta(\cdot;t)$ has no real zeros and its zeros in $\mathbb C_+$ are simple, and $v(t)\in H^{1,1}(\mathbb R_+)$ by Lemma~\ref{lem:apriori}. So Lemma~\ref{lem:rep} gives
\[
v(x,t)=u_{\sigma(t)}(x,0)\qquad(x\ge0).
\]

\emph{Step 2: compare the data.} By definition $U(x,t)=u_{\sigma_\infty(t)}(x,0)$. In Proposition~\ref{prop:lip} we need the distance between $\sigma(t)$ and $\sigma_\infty(t)$. The reflection coefficients are $e^{4ik^2t}\tr(t)$ and $e^{4ik^2t}\tr_\infty$, so $\|r(t)-r_\infty(t)\|_{L^1\cap L^\infty}=\|\tr(t)-\tr_\infty\|_{L^1\cap L^\infty}$. The norming constants are $e^{4i\xi_j(t)^2t}\tc_j(t)$ and $e^{4i\xi_{j,\infty}^2t}\tc_{j,\infty}$. Both exponentials have modulus $1$, and they differ by at most $Ct\,|\xi_j(t)-\xi_{j,\infty}|$. Hence
\[
|c_j(t)-c_{j,\infty}(t)|\le|\tc_j(t)-\tc_{j,\infty}|+Ct|\xi_j(t)-\xi_{j,\infty}|.
\]

\emph{Step 3: conclude.} By Proposition~\ref{prop:lip} and Corollary~\ref{cor:limit}, for $t\ge t_0$,
\[
\begin{aligned}
\sup_{x\ge0}|v(x,t)-U(x,t)|&\le C\int_t^\infty g(s)\,ds+C(1+t)\int_t^\infty g(s)\,ds+C\int_t^\infty(1+s)g(s)\,ds\\
&\le C\int_t^\infty(1+s)g(s)\,ds ,
\end{aligned}
\]
because $t\int_t^\infty g(s)\,ds\le\int_t^\infty sg(s)\,ds$.
Since $u-v=h\varphi$, this is (ii) for $t\ge t_0$. Here $t_0$ is a time from which the conclusions of Corollary~\ref{cor:limit} hold and the bounds of that corollary are small enough for Proposition~\ref{prop:lip} to apply. On the bounded interval $[0,t_0]$ both $u$ and $U$ are bounded ($u$ by Lemma~\ref{lem:apriori}, and $U$ by part (i), proved below: $U\in C(\mathbb R;H^1(\mathbb R))$, so $\sup_{t\le t_0}\|U(\cdot,t)\|_{H^1}<\infty$, and $H^1(\mathbb R)$ functions are bounded), and the estimate holds after enlarging $C$, provided $\int_{t_0}^\infty(1+s)g(s)\,ds>0$. If $g$ vanishes identically on $[t_*,\infty)$ for some finite $t_*$, which we take as small as possible, this requires $t_0<t_*$. That choice is possible: for $t\ge t_*$ the data $\ts(t)$ are equal to $\ts_\infty$, by Lemmas~\ref{lem:robin} and \ref{lem:LL} with $G=0$, and they depend continuously on $t$, so the conditions under which Steps 1 to 3 were carried out hold for all $t$ in a neighbourhood of $[t_*,\infty)$. (If $t_*=0$, the data are constant for all $t\ge0$, and Steps 1 to 3 apply for every $t\ge0$.) For part (i), $\tr_\infty\in H^{1,1}$ is in Corollary~\ref{cor:limit}. By the bijectivity of the scattering transform between $H^{1,1}(\mathbb R)$ and the scattering data \cite{Z}, for each $t$ the data $\sigma_\infty(t)$, with the zeros whose norming constant vanishes omitted, are the scattering data of a unique function $U(\cdot,t)\in H^{1,1}(\mathbb R)$. The dependence of $\sigma_\infty(t)$ on $t$ is the evolution of scattering data under the NLS flow, so $U$ is the solution of the Cauchy problem on the line, in $C(\mathbb R;H^1(\mathbb R))$, with initial datum $U(\cdot,0)$; this is the standard solution of that problem by inverse scattering; for the time evolution of the data see \cite{BJM}. Here we rely on two facts that we quote and do not re-prove: the bijectivity of the scattering transform on $H^{1,1}(\mathbb R)$ for data with finitely many simple eigenvalues and no spectral singularities (\cite{Z}, as used in \cite{BJM}), and the fact that the function so constructed is the solution of the Cauchy problem in $C(\mathbb R;H^1(\mathbb R))$. The boundedness of $U$ on $[0,t_0]$, used above, depends on the second. (For $t\ge t_0$, part (ii) does not use that $U$ solves the equation.) Part (iii) follows from (ii) and the known asymptotics of $U$.
\end{proof}

\begin{proof}[Proof of Corollary~\ref{cor:small}]
\emph{Idea.} By Proposition~\ref{prop:drift}(a) the function $\Delta(\cdot;t)$ never moves farther from $\Delta_0$ than a constant times the total force $\int_0^\infty g(t)\,dt$, and this is small when $h$ is small. A function that is close to $\Delta_0$ on the real axis has the same number of zeros in $\mathbb C_+$, and if it is also close to $\Delta_0$ on small circles about the zeros of $\Delta_0$, its zeros lie inside these circles. The symmetry $\overline{\Delta(-\bar k)}=-\Delta(k)$, which is the reflection in the imaginary axis, then keeps them on that axis: a zero off the axis would come with its mirror image, and the circle would contain two zeros instead of one.

\emph{Step 1 (uniform constants).} Since $h(0)=0$ we have $v(\cdot,0)=u_0$, so $\Delta(\cdot;0)=\Delta_0$. Let $\|h\|_{\cH}\le1$. By Lemma~\ref{lem:apriori}, $\sup_t\|u(t)\|_{H^1}\le M$ with $M$ depending only on $u_0$ and $q$. Hence the constants $C$ and $C_E$ in Proposition~\ref{prop:drift}(a) depend only on $u_0$, $q$, $\varphi$ and $E$, and
\[
\int_0^\infty g(t)\,dt\le C_1\int_0^\infty\bigl(|h|+|h'|\bigr)\,dt\le C_1\|h\|_{\cH}.
\]
Integrating Proposition~\ref{prop:drift}(a) in time, for all $t\ge0$,
\begin{equation}\label{eq:close}
|\Delta(k;t)-\Delta_0(k)|\le CC_1\|h\|_{\cH}\,(1+|k|)\quad(k\in\mathbb R),\qquad\sup_E|\Delta(\cdot;t)-\Delta_0|\le C_EC_1\|h\|_{\cH}.
\end{equation}

\emph{Step 2 (no real zeros).} Since $\Delta_0(k)/k\to2$ as $k\to\pm\infty$ and $\Delta_0$ is continuous without real zeros, there is $c_0>0$ with $|\Delta_0(k)|\ge c_0(1+|k|)$ on $\mathbb R$. If $CC_1\|h\|_{\cH}\le c_0/2$, then by \eqref{eq:close} $|\Delta(k;t)|\ge\frac12c_0(1+|k|)$ for all real $k$ and all $t$.

\emph{Step 3 (the number of zeros).} Fix $t$ and put $F_t(k)=\Delta(k;t)/(k+i)$. It is analytic in $\mathbb C_+$ and continuous on $\Cp$. Since $v(\cdot,t)\in L^1$, we have $a\to1$ and $b\to0$ as $k\to\infty$ in $\Cp$, so $F_t(k)\to2$. By the argument principle the number of zeros of $\Delta(\cdot;t)$ in $\mathbb C_+$, counted with multiplicity, is the winding number about $0$ of the closed curve $F_t(\mathbb R\cup\{\infty\})$. By Step 2, $|F_t-F_0|<|F_0|$ on this curve, so the winding numbers of $F_t$ and $F_0$ agree. Hence $\Delta(\cdot;t)$ has as many zeros in $\mathbb C_+$ as $\Delta_0$, say $n$.

\emph{Step 4 (where they are).} Let $\xi_1,\dots,\xi_n\in i\mathbb R_+$ be the zeros of $\Delta_0$. Choose closed discs $D_j\subset\mathbb C_+$ centred at $\xi_j$, pairwise disjoint and not containing the point $i|q|/2$ unless it is one of the $\xi_j$, and let $c_1>0$ be the minimum of $|\Delta_0|$ on their boundaries. Apply \eqref{eq:close} with $E=\bigcup D_j$. If $C_EC_1\|h\|_{\cH}<c_1$, Rouch\'e's theorem shows that $\Delta(\cdot;t)$ has exactly one zero in each $D_j$, and it is simple. By Step 3 there are no other zeros in $\mathbb C_+$. Each $D_j$ is invariant under $k\mapsto-\bar k$, and by the symmetry $\overline{\Delta(-\bar k;t)}=-\Delta(k;t)$ the zeros are invariant too. So the zero in $D_j$ equals its own image, that is, it lies on $i\mathbb R_+$.

\emph{Step 5 (the limit).} Since $\int_0^\infty g(t)\,dt<\infty$, $\Delta(\cdot;t)$ converges to $\Delta_\infty$, uniformly on compact subsets of $\Cp$, and \eqref{eq:close} holds for $\Delta_\infty$. So Steps 2 and 4 apply to $\Delta_\infty$: it has no real zeros, and exactly one zero in each $D_j$, simple and on $i\mathbb R_+$. It has no other zero in $\mathbb C_+$: by Hurwitz's theorem such a zero would be a limit of zeros of $\Delta(\cdot;t)$, and these all lie in the discs. The corollary holds with $\varepsilon=\min\bigl(1,\,c_0/(2CC_1),\,c_1/(2C_EC_1)\bigr)$.
\end{proof}

\begin{proof}[Proof of Proposition~\ref{prop:Nbr}]
\emph{Idea.} The Jost solutions of a breather are rational functions of $k$, up to the factors $e^{\pm ikx}$. Without forcing the matrix $\Omega$ does not depend on time, although its entry $\Omega_{12}$ carries the factor $e^{4ik^2t}$. A rational function cannot absorb this factor, so $\Omega_{12}=0$: the breather has no reflection. The remaining relation between the Jost solutions at $k$ and at $-k$ then determines $\Delta_0$.

\emph{Step 1: the Jost solution is rational.} The breather \eqref{eq:breather} is the reflectionless potential with eigenvalues $i\eta_j$; see \cite{Y1}, \cite{Y2}. For every $t$, the second column of its Jost solution has the form
\[
\psi_2(x,t,k)=e^{ikx}\Bigl[\begin{pmatrix}0\\1\end{pmatrix}+\sum_{j=1}^N\frac{B_j(x,t)}{k+i\eta_j}\Bigr],\qquad B_j(x,t)\ne0 .
\]
(For $N=1$ this is the formula in the proof of Lemma~\ref{lem:onebr}.) The residues do not vanish: $e^{\eta_jx}B_j(x,t)$ solves the $x$-part of the Lax pair at $k=-i\eta_j$, and it is not the zero solution, because as $x\to-\infty$ the second entry of $\psi_2e^{-ikx}$ tends to $\prod_l(k-i\eta_l)/(k+i\eta_l)$, whose residue at $-i\eta_j$ is not zero. So $a(k;t)$ and $b(k;t)$ are rational functions of $k$ whose only poles are simple poles at the points $-i\eta_j$. By the symmetry used in the proof of Lemma~\ref{lem:LL}, the first column $\psi_1(0,t,k)=(a^\sharp(k),-b^\sharp(k))^T$ is rational with simple poles at the points $i\eta_j$, and its residues there are not zero.

\emph{Step 2: no reflection.} The breather satisfies the homogeneous Robin condition for all $t$, so $\Omega$ is constant in time, by Lemma~\ref{lem:robin} with $G=0$. By the proof of Lemma~\ref{lem:LL}(ii), $\Omega_{12}(k)=e^{4ik^2t}\rho_t(k)$ for real $k$, where
\[
\rho_t(k)=(2k+iq)\,a(-k;t)\,b(k;t)+(2k-iq)\,b(-k;t)\,a(k;t)
\]
is a rational function of $k$ for each $t$. Hence $\rho_t(k)=e^{-4ik^2t}\rho_0(k)$ for all real $k$ and all $t$. If $\rho_0$ were not identically zero, then for $t\ne0$ the function $e^{-4ik^2t}=\rho_t/\rho_0$ would be rational, which it is not. So $\rho_t\equiv0$ and $\Omega_{12}\equiv0$.

\emph{Step 3: consequences on the real axis.} From now on $t=0$. For real $k$ the matrix $\psi(0,k)$ is unitary, so the second column of $\Omega$ has length $|N(k)\psi_2(0,k)|=(4k^2+q^2)^{1/2}$. Since $\Omega_{12}=0$ and $\Omega_{22}=-\Delta_0$,
\begin{equation}\label{eq:modD}
|\Delta_0(k)|^2=4k^2+q^2\qquad(k\in\mathbb R).
\end{equation}
In particular $\Delta_0$ has no real zeros. Next, the vector $\psi(0,k)^{-1}N^\flat(k)\,\psi_1(0,-k)$ was computed in the proof of Lemma~\ref{lem:rep}. Its first entry is $\Delta_0$, and its second entry is $\overline{\rho_0(k)}=0$. Therefore
\begin{equation}\label{eq:mirror}
N^\flat(k)\,\psi_1(0,-k)=\Delta_0(k)\,\psi_1(0,k).
\end{equation}
Both sides are rational, so \eqref{eq:mirror} holds for all complex $k$.

\emph{Step 4: the zeros.} The left side of \eqref{eq:mirror} is analytic in $\Cp$, because the poles of $\psi_1(0,-k)$ are at the points $-i\eta_j$. On the right, $\psi_1(0,k)$ has a simple pole with non-zero residue at $i\eta_j$. So $\Delta_0(i\eta_j)=0$. The zero is simple: otherwise the right side would vanish at $i\eta_j$, hence $N^\flat(i\eta_j)\psi_1(0,-i\eta_j)=0$; but $N^\flat(i\eta_j)$ is invertible, because $2\eta_j\ne|q|$, and $\psi_1(0,-i\eta_j)\ne0$. Since $\Delta_0$ is a rational function, \eqref{eq:modD} gives $\Delta_0(k)\,\overline{\Delta_0(\bar k)}=4k^2+q^2$ for all $k$. So the simple zero of $\Delta_0$ at $i\eta_j$ corresponds to a simple pole at $-i\eta_j$, and $\Delta_0$ has no other poles, by Step 1 and \eqref{eq:Delta}. Consequently
\[
P(k)=\Delta_0(k)\prod_{j=1}^N\frac{k+i\eta_j}{k-i\eta_j}
\]
is a rational function without poles, that is, a polynomial. Since $\Delta_0(k)=2k+O(1)$, we get $P(k)=2k+P(0)$. Finally $\Delta_0(0)=-iq$ (Remark~\ref{rem:hyp}), so $P(0)=(-1)^N\Delta_0(0)=(-1)^{N+1}iq$. This is the formula. The zero of $P$ is $(-1)^Niq/2$, which lies in $\mathbb C_+$ exactly when $(-1)^Nq>0$, and then equals $i|q|/2$.
\end{proof}

\subsection*{Justification of the time derivatives}
The proofs above differentiate in time. Here we check that this is legitimate for the solutions we consider.

\begin{lemma}\label{lem:reg}
Let $h\in C^1([0,T])$, and let $u\in C([0,T];H^2(\mathbb R_+))\cap C^1([0,T];L^2(\mathbb R_+))$ solve \eqref{eq:robin}, with $xu_0\in L^2$. Then:
\begin{itemize}
\item[(i)] the mass identity of Step 1 and the identity $\tilde E(t)-\tilde E(s)=\int_s^t2\re(\bar h'u(0,\tau))\,d\tau$ of Step 2 in the proof of Lemma~\ref{lem:apriori} hold;
\item[(ii)] $\|xu(t)\|\le\|xu_0\|+2\int_0^t\|u_x(s)\|\,ds$, as in Step 6 of that proof;
\item[(iii)] for real $k$, and for each column in its closed half-plane, $\hS_j(t,k)$ is continuously differentiable in $t$, the formula of Lemma~\ref{lem:wall} holds, and $\partial_t\hS_j$ is continuous in $(t,k)$;
\item[(iv)] the estimates of Steps 4 and 7 in the proof of Proposition~\ref{prop:drift}(d), which involve $\partial_kS$ and $\partial_k\tr$, hold, with the $k$-derivatives understood in $L^2(dk)$.
\end{itemize}
\end{lemma}
\begin{proof}
\emph{Idea.} Each formal differentiation is replaced by an identity in integrated form, which needs less regularity. For the energy, the formal computation uses the boundary value $u_t(0,t)$, which need not exist, since $u_t$ is only in $L^2$. We avoid it: we take differences in time over the intervals of a partition of $[s,t]$ and add them, so that only the differences $u(0,t_{i+1})-u(0,t_i)$ of the boundary values of $u$ occur, and never $u_t(0,t)$. For the weight we first use a bounded weight. For the Jost solution we work on a finite interval, where differentiation in $t$ is harmless, and then let the interval grow. For $k$-derivatives we use difference quotients. These devices are standard. Identities in integrated form for solutions with a weak time derivative, and difference quotients in place of derivatives, are treated in \cite{Ev}; truncated weights are used for the variance identity of NLS in \cite{Caz}; and the passage from a finite interval to the half-line is the usual construction of the Jost solutions \cite{FT}. For the energy, the more common route is to regularize the data; we use a partition instead because the boundary term with $h$ makes regularization awkward. The Dirichlet problem is treated in \cite{BSZ}.

\emph{(i).} The mass is differentiable, because $u\in C^1([0,T];L^2)$, and $\frac{d}{dt}\|u\|^2=2\re\langle u,u_t\rangle$. The computation of Step 1 uses only $u(t)\in H^2$. For the energy the formal computation uses $u_t(0,t)$ and $u_{xt}$, which need not exist. Instead, for $s<t$ write
\[
\|u_x(t)\|^2-\|u_x(s)\|^2=\re\bigl\langle u_x(t)+u_x(s),\,u_x(t)-u_x(s)\bigr\rangle ,
\]
and integrate by parts in $x$, which is allowed for functions in $H^2$:
\[
\|u_x(t)\|^2-\|u_x(s)\|^2=-\re\bigl\langle u_{xx}(t)+u_{xx}(s),\,u(t)-u(s)\bigr\rangle-\re\Bigl[\overline{\bigl(u_x(0,t)+u_x(0,s)\bigr)}\,\bigl(u(0,t)-u(0,s)\bigr)\Bigr].
\]
Insert $u_x(0,\cdot)=h-qu(0,\cdot)$ in the boundary term. Since $\re[(\bar a+\bar b)(a-b)]=|a|^2-|b|^2$, the part with $q$ is exactly $q\,(|u(0,t)|^2-|u(0,s)|^2)$. Now divide $[s,t]$ into small intervals, apply the identity on each, and add. The terms with $q$ telescope. The first term on the right tends to $-2\re\int_s^t\langle u_{xx},u_t\rangle\,d\tau$, because $u_{xx}$ is continuous and $u$ is continuously differentiable with values in $L^2$. The boundary terms with $h$ form a Riemann--Stieltjes sum for $-2\re\int_s^t\bar h\,d\bigl(u(0,\tau)\bigr)$, which converges because $h$ is $C^1$ and $u(0,\cdot)$ is continuous, and equals $-2\re[\bar hu(0)]_s^t+2\re\int_s^t\bar h'u(0,\tau)\,d\tau$. The term $\|u\|_{L^4}^4$ is differentiable with derivative $4\re\int_0^\infty|u|^2\bar uu_t\,dx$. Combining as in Step 2, the integrals with $u_t$ cancel by the equation, and the stated identity follows. The boundary value $u_t(0,t)$ does not occur in it.

\emph{(ii).} Let $\rho_R(x)=x^2/(1+x^2/R^2)$. It is bounded and smooth, $\rho_R(0)=0$, and $0\le\rho_R'\le2\rho_R^{1/2}$. As in Step 1, now with a bounded weight,
\[
\frac{d}{dt}\int_0^\infty\rho_R|u|^2\,dx=-2\im\int_0^\infty\rho_R\bar uu_{xx}\,dx=2\im\int_0^\infty\rho_R'\,\bar uu_x\,dx\le4\|\rho_R^{1/2}u\|\,\|u_x\|,
\]
with no boundary term because $\rho_R(0)=0$. For $y(t)=\|\rho_R^{1/2}u(t)\|$ this says $\frac{d}{dt}y^2\le4y\|u_x\|$, hence $\frac{d}{dt}(y^2+\epsilon)^{1/2}\le2\|u_x\|$ for every $\epsilon>0$. So $\|\rho_R^{1/2}u(t)\|\le\|\rho_R^{1/2}u_0\|+2\int_0^t\|u_x(s)\|\,ds\le\|xu_0\|+2\int_0^t\|u_x(s)\|\,ds$. Let $R\to\infty$ and use monotone convergence.

\emph{(iii).} Put $v=u-h\varphi$, as in Section~\ref{sec:reduction}: $\varphi\in C_c^\infty([0,1))$ is the fixed cutoff with $\varphi'(0)+q\varphi(0)=1$, so that $v$ satisfies the homogeneous Robin condition and the equation with the force $G$ supported in $[0,1]$. Then $v\in C([0,T];H^2)\cap C^1([0,T];L^2)$, and by (ii) $\sup_{t\le T}\|xv(t)\|<\infty$. The matrices $X$ and $\cT$ of Lemma~\ref{lem:wall} are continuous in $(x,t)$, and the relation $X_t-\cT_x+[X,\cT]=R$ holds in $L^2(\mathbb R_+)$ for each $t$. Let $k$ be real. On a finite interval $[0,\ell]$ the potential is continuously differentiable in $t$ with values in $L^1(0,\ell)$, so the transfer matrix $\Phi(\ell,0,t,k)$ is continuously differentiable in $t$, with
\[
\partial_t\Phi(\ell,0)=\int_0^\ell\Phi(\ell,y)\,X_t(y)\,\Phi(y,0)\,dy .
\]
Insert $X_t=\cT_y-[X,\cT]+R$. Since $\partial_y\bigl[\Phi(\ell,y)\cT(y)\Phi(y,0)\bigr]=\Phi(\ell,y)\bigl(\cT_y-X\cT+\cT X\bigr)\Phi(y,0)$ and $\cT(\cdot,t)\in H^1$,
\[
\partial_t\Phi(\ell,0)=\cT(\ell)\Phi(\ell,0)-\Phi(\ell,0)T+\int_0^\ell\Phi(\ell,y)R(y)\Phi(y,0)\,dy .
\]
For the inverse matrix $\Phi(0,\ell)$ this gives $\partial_t\Phi(0,\ell)=T\Phi(0,\ell)-\Phi(0,\ell)\cT(\ell)-\int_0^1\Phi(0,y)R(y)\Phi(y,\ell)\,dy$; recall that $R$ vanishes for $y\ge1$. Now let $\hS^{(\ell)}(t)=\Phi(0,\ell,t,k)\,e^{-ik\ell\sigma_3}e^{-2ik^2t\sigma_3}$. Then
\[
\partial_t\hS^{(\ell)}=T\hS^{(\ell)}-\Phi(0,\ell)\bigl[\cT(\ell,t)+2ik^2\sigma_3\bigr]e^{-ik\ell\sigma_3}e^{-2ik^2t\sigma_3}-\int_0^1\Phi(0,y)R(y)\Phi(y,\ell)\,e^{-ik\ell\sigma_3}e^{-2ik^2t\sigma_3}\,dy .
\]
Integrate over $[s,t]$ and let $\ell\to\infty$. First, $\Phi(y,\ell)e^{-ik\ell\sigma_3}\to\psi(y,\tau,k)$ uniformly in $y\ge0$ and $\tau\le T$, because the difference is bounded by $C\int_\ell^\infty|v(x,\tau)|\,dx\le C\ell^{-1/2}\sup_\tau\|xv(\tau)\|$. So $\hS^{(\ell)}\to\hS$ and the last integral tends to $F(\tau,k)$, uniformly in $\tau$. Second, the entries of $\cT(\ell,\tau)+2ik^2\sigma_3$ are bounded by $C(1+|k|)(|v|+|v_x|+|v|^2)(\ell,\tau)$. For each $\tau$ this tends to $0$ as $\ell\to\infty$, because $v(\tau)\in H^2$, and it is bounded by $C\sup_\tau\|v(\tau)\|_{H^2}$; by dominated convergence its integral over $[s,t]$ tends to $0$. Hence
\[
\hS(t,k)-\hS(s,k)=\int_s^t\bigl(T\hS-F\bigr)(\tau,k)\,d\tau .
\]
This holds for real $k$. Now fix $s<t$ and a column $j$. Both sides of the identity for $\hS_j$ are analytic in $k$ in the open half-plane of that column and continuous up to the real axis, because $\psi_j$ is, $\Phi(0,y,\tau,k)$ is entire, and all bounds are locally uniform in $\tau$. They agree on the real axis. A function that is analytic in a half-plane, continuous up to the boundary and zero on the boundary vanishes identically, by the reflection principle. So the identity holds in the closed half-plane.

Finally, $v\in C([0,T];L^1(\mathbb R_+))$: this follows from $\|w\|_{L^1}\le2\|w\|^{1/2}\|xw\|^{1/2}$, the continuity of $v$ in $L^2$, and the bound on $\|xv\|$. The Jost solutions depend continuously on the potential in $L^1$, locally uniformly in $k$. So the integrand $T\hS_j-F_j$ is continuous in $(\tau,k)$. Hence $\hS_j$ is continuously differentiable in $t$, Lemma~\ref{lem:wall} holds, and $\partial_t\hS_j$ is continuous in $(t,k)$.

\emph{(iv).} For real $k$, the matrix $S(k;t)=\psi(0,t,k)$ is continuously differentiable in $t$ by (iii), and it satisfies the equation $\partial_tS=-2ik^2[\sigma_3,S]+(T_1-L)S$ of Step 4 for every $k$. Its $k$-derivative exists in $L^2(dk)$ but perhaps not at each $k$. So we replace $\partial_kS$ by the difference quotient $W^\delta(k)=\bigl(S(k+\delta)-S(k)\bigr)/\delta$, $0<|\delta|\le1$. Subtracting the equations at $k+\delta$ and at $k$,
\[
\begin{aligned}
\partial_tW^\delta={}&-2ik^2[\sigma_3,W^\delta]+(T_1-L)(k)\,W^\delta\\
&-2i(2k+\delta)[\sigma_3,S(k+\delta)]+\frac{(T_1-L)(k+\delta)-(T_1-L)(k)}{\delta}\,S(k+\delta).
\end{aligned}
\]
This has the same structure as the equation for $W$ in Step 4: the first two terms preserve the norm, and the others are bounded by $C\bigl((1+|k|)|b(k+\delta)|+|v(0)|+g\bigr)$, because $T_1$ and $L$ are smooth in $k$. So the argument of Step 4 gives $\|\langle k\rangle^{-1}W^\delta(t)\|_{L^2}\le C\,\mathcal N(0)+C(1+t)$, with constants independent of $\delta$. Letting $\delta\to0$ we obtain \eqref{eq:Nt}, with $\mathcal N(0)$ replaced by $C\mathcal N(0)$ and with $\partial_kS$ the derivative in $L^2$. Step 7 is treated in the same way. For each $k$, $\Delta$ and $\tr$ are continuously differentiable in $t$, with $\partial_t\tr$ given by \eqref{eq:dtr}; the quantities $p$ and $P$ are continuous in $(k,t)$ and Lipschitz in $k$. (They contain $h'$, so they need not be differentiable in $t$, and their $t$-derivative is not used.) The difference quotients in $k$ satisfy the inequalities of Step 7 with $\varsigma$ replaced by the corresponding difference quotients of $S$. Indeed, in \eqref{eq:dtr} the difference quotient of the phase $e^{-4ik^2t}$ is at most $4t(2|k|+1)$ for $|\delta|\le1$, those of $p$ and $P$ are bounded like their derivatives, and that of $1/\Delta$ is $-\Delta^\delta/(\Delta(k)\Delta(k+\delta))$, where $\Delta^\delta$ is the difference quotient of $\Delta$ and $|\Delta(k)|,|\Delta(k+\delta)|\ge c\langle k\rangle/2$; these are the bounds used in Step 7 for the derivatives, with constants independent of $\delta$. Gronwall's inequality is then applied to the difference quotient of $\tr$ at each fixed $k$. The resulting bounds do not depend on $\delta$ and pass to the limit.
\end{proof}

\section{Well-posedness}\label{app:wp}
We prove the statements (WP) of Section~\ref{sec:ingredients}. The equation in \cite{HM} is $iw_t+w_{xx}\pm|w|^2w=0$ with the Robin condition $w_x(0,t)+\gamma w(0,t)=$ a given boundary datum, $\gamma\in\mathbb R$; ours is the case $w=\sqrt2\,u$, $\gamma=q$, with boundary datum $\sqrt2\,h$. (In \cite{HM} the boundary datum is denoted by $\varphi$; we do not use this notation, since here $\varphi$ is the cutoff of Section~\ref{sec:reduction}.) The linear results of \cite{HM} are stated on time intervals of length less than $1$ and with constants that depend only on $s$ and $\gamma$; since the equation does not depend on $t$ explicitly, they apply on every interval $[t_1,t_1+T]$ with $T<1$. We write $A_s(I)$ for the norm of $H^{(2s-1)/4}(I)$ of a function on a time interval $I$, as defined in \cite[(1.2), (1.3)]{HM}. For $|I|\le1$,
\begin{equation}\label{eq:bdnorms}
A_1(I)[f]=\|f\|_{H^{1/4}(I)}\le C\bigl(\sup_I|f|+\|f'\|_{L^1(I)}\bigr),\qquad A_2(I)[f]=\|f\|_{H^{3/4}(I)}\le C\|f\|_{C^1(I)},
\end{equation}
with $C$ independent of $I$. For the first bound, extend $f$ by its boundary values and multiply by a cut-off of unit width; the result $F$ has $\|F\|_{L^1(\mathbb R)}+\|F'\|_{L^1(\mathbb R)}\le C(\sup|f|+\|f'\|_{L^1})$, so $|\hat F(\tau)|\le C\min(1,1/|\tau|)(\sup|f|+\|f'\|_{L^1})$, and $(1+\tau^2)^{1/4}\min(1,\tau^{-2})$ is integrable. For the second bound the same $F$ is Lipschitz with support of length at most $3$, so $\|F\|_{H^1(\mathbb R)}\le C\|f\|_{C^1(I)}$, and $\|F\|_{H^{3/4}}\le\|F\|_{H^1}$.

\begin{lemma}[the forced linear problem]\label{lem:lin}
Let $0<T<1$, $u_0\in H^2(\mathbb R_+)$, $h\in C^1([0,T])$ with $u_0'(0)+qu_0(0)=h(0)$, and $f\in C([0,T];H^2(\mathbb R_+))$. Then the problem
\[
iu_t+u_{xx}=f,\qquad u(x,0)=u_0(x),\qquad u_x(0,t)+qu(0,t)=h(t)
\]
has a unique strong solution $u\in C([0,T];H^2(\mathbb R_+))\cap C^1([0,T];L^2(\mathbb R_+))$, and for $s=1$ and $s=2$
\begin{equation}\label{eq:linest}
\sup_{t\in[0,T]}\|u(t)\|_{H^s}\le c\Bigl(\|u_0\|_{H^s}+A_s([0,T])[h]+\sqrt T\sup_{t\in[0,T]}\|f(t)\|_{H^s}\Bigr),
\end{equation}
with $c$ depending only on $q$.
\end{lemma}
\begin{proof}
\emph{Idea.} We build the solution from the same four pieces as in \cite[Section 3]{HM}. Each piece is a strong solution of its own problem, and each is estimated in \cite{HM}. So the estimate \eqref{eq:linest}, which is \cite[(1.13)]{HM}, holds for a function that we know to be a strong solution.

\emph{Uniqueness.} Let $d$ be the difference of two strong solutions. Then $id_t+d_{xx}=0$, $d(0)=0$ and $d_x(0,t)=-qd(0,t)$. So $\int_0^\infty\bar d\,d_{xx}\,dx=-\bar d(0)d_x(0)-\|d_x\|^2=q|d(0)|^2-\|d_x\|^2$ is real, and $\frac{d}{dt}\|d\|^2=2\re\langle d,id_{xx}\rangle=0$. Hence $d=0$.

\emph{The pieces on the whole line.} Fix one linear extension operator that is bounded from $H^s(\mathbb R_+)$ to $H^s(\mathbb R)$ for both $s=1$ and $s=2$, for instance $u(x)\mapsto3u(-x)-2u(-2x)$ for $x<0$, and let $U_0$ and $F(t)$ be the extensions of $u_0$ and $f(t)$. Let $P_1(t)=e^{it\partial_x^2}U_0$ and $P_2(t)=-i\int_0^te^{i(t-t')\partial_x^2}F(t')\,dt'$. Since $U_0\in H^2(\mathbb R)$ and $F\in C([0,T];H^2(\mathbb R))$, both are in $C([0,T];H^2(\mathbb R))\cap C^1([0,T];L^2(\mathbb R))$, and $i\partial_tP_1+\partial_x^2P_1=0$, $i\partial_tP_2+\partial_x^2P_2=F$, $P_1(0)=U_0$, $P_2(0)=0$. Their norms in $H^s(\mathbb R)$ are bounded by the first and third terms on the right of \eqref{eq:linest} \cite[(3.10a), (3.11a)]{HM}. Let $g_j(t)=(\partial_x+q)P_j(0,t)$. These functions are continuous, $g_1(0)=u_0'(0)+qu_0(0)=h(0)$, $g_2(0)=0$, and by \cite[(3.10b), (3.11b)]{HM}, for $s=1,2$,
\[
A_s([0,T])[g_1]+A_s([0,T])[g_2]\le c\bigl(\|u_0\|_{H^s}+\sqrt T\sup_t\|f(t)\|_{H^s}\bigr).
\]

\emph{The boundary piece.} Put $g=h-g_1-g_2$. Then $g\in H^{3/4}(0,T)$ and $g(0)=0$. By \cite[(3.16)--(3.19)]{HM} there is $\hat g\in H^{3/4}(\mathbb R)$ with support in $[0,2]$, equal to $g$ on $[0,T]$, with $\|\hat g\|_{H^{3/4}(\mathbb R)}\le cA_2([0,T])[g]$. For a function $\eta$ on $\mathbb R$ with support in $[0,2]$ let $v[\eta]$ be defined by the formula \cite[(2.3)]{HM},
\[
v[\eta](x,t)=-\frac i\pi\int_Le^{ikx-ik^2t}\,\frac{k}{k-iq}\,\hat\eta(-k^2)\,dk,\qquad\hat\eta(-k^2)=\int e^{ik^2t'}\eta(t')\,dt',
\]
where $L$ is the boundary of the first quadrant, oriented from $i\infty$ to $0$ and then to $+\infty$. When $q>0$ the contour is indented at the point $k=iq$ by a semicircle into the first quadrant, so that $iq$ lies outside the region bounded by $L$ \cite[Fig.~1]{HM}; when $q\le0$ the point $iq$ is not in the open upper half-plane. We claim:
\begin{itemize}
\item[(a)] if $\eta\in H^{3/4}(\mathbb R)$ has support in $[0,2]$, then $v[\eta]\in C([0,2];H^2(\mathbb R_+))\cap C^1([0,2];L^2(\mathbb R_+))$, and $iv_t+v_{xx}=0$, $v(0)=0$, $v_x(0,t)+qv(0,t)=\eta(t)$ for all $t$;
\item[(b)] if $\eta\in H^{1/4}(\mathbb R)$ has support in $[\tau_0,2]$, then $v[\eta](\cdot,t)=0$ for $t\le \tau_0$.
\end{itemize}
First let $\eta\in C_c^\infty(0,2)$. Then $\hat\eta(-k^2)$ decays faster than any power of $k$ along $L$, so one may differentiate under the integral, and $(i\partial_t+\partial_x^2)e^{ikx-ik^2t}=0$ gives the equation. For the boundary condition, $(\partial_x+q)$ removes the factor $1/(k-iq)$, the contour can then be taken to be the boundary of the first quadrant, and with $\tau=-k^2$ on its two rays the integral becomes $\frac1{2\pi}\int_{\mathbb R}e^{i\tau t}\hat\eta(\tau)\,d\tau=\eta(t)$; this is \cite[(2.20), (2.25)]{HM}. For the initial condition and for (b): if $t\le \tau_0$ and $\eta$ vanishes for $t'<\tau_0$, the function $e^{-ik^2t}\hat\eta(-k^2)=\int e^{ik^2(t'-t)}\eta(t')\,dt'$ is analytic in $k$, and in the closed first quadrant, where $\im k^2\ge0$, it is $O(|k|^{-2n})$ for every $n$, by integration by parts. The integrand is analytic inside $L$, so the integral vanishes by Cauchy's theorem. For general $\eta$ we use density and the estimate \cite[Theorem 2.1, (2.4)]{HM}: $\sup_t\|v[\eta](t)\|_{H^s}\le c\|\eta\|_{H^{(2s-1)/4}(\mathbb R)}$. In \cite{HM} this theorem is stated for $\eta$ with support in the open interval $(0,2)$, but its proof uses only that $\eta$ vanishes outside $[0,2]$, and it is applied in this way in \cite[Section 3]{HM}. We also need a density statement: for every real $\sigma$ and every interval $[a,b]$, $C_c^\infty(a,b)$ is dense in the set of $\eta\in H^\sigma(\mathbb R)$ with support in $[a,b]$. To see it, contract $\eta$ slightly towards the midpoint of $[a,b]$, which moves its support into the open interval and changes it little in $H^\sigma$, and then mollify. This gives (b). For (a), let $\eta_n\to\eta$ in $H^{3/4}(\mathbb R)$. Then $v[\eta_n]\to v[\eta]$ in $C([0,2];H^2)$, so the limit satisfies the equation in the sense of distributions, and then $v_t=iv_{xx}\in C([0,2];L^2)$. The initial value passes to the limit. So does the boundary condition, because $\eta_n\to\eta$ uniformly, as $H^{3/4}(\mathbb R)$ consists of continuous functions, and the trace of $v_x+qv$ at $x=0$ is continuous on $H^2$.

\emph{The solution.} Put $u=(P_1+P_2)\big|_{x>0}+v[\hat g]$ on $[0,T]$. By the above it is a strong solution: the equation and the initial condition are clear, and $u_x(0,t)+qu(0,t)=g_1+g_2+\hat g=h$ on $[0,T]$.

\emph{The estimate.} For $s=2$, \cite[(2.4)]{HM} and the bound for $\hat g$ give $\sup_t\|v[\hat g]\|_{H^2}\le cA_2([0,T])[g]$, and \eqref{eq:linest} follows from the bounds for $g_1$, $g_2$, $P_1$, $P_2$. For $s=1$, let $g^0$ be the extension of $g$ by zero. By \cite[(3.15)]{HM}, $\|g^0\|_{H^{1/4}(\mathbb R)}\le cA_1([0,T])[g]$. The difference $\hat g-g^0$ is in $H^{1/4}(\mathbb R)$ and has support in $[T,2]$, so by (b) $v[\hat g]=v[g^0]$ on $[0,T]$. Now \cite[(2.4)]{HM} with $s=1$ gives $\sup_{t\le T}\|v[\hat g]\|_{H^1}\le cA_1([0,T])[g]$, and \eqref{eq:linest} follows as before.
\end{proof}

\begin{lemma}\label{lem:wp}
Statements (1) to (4) of (WP) in Section~\ref{sec:ingredients} hold.
\end{lemma}
\begin{proof}
\emph{Idea.} With Lemma~\ref{lem:lin} in hand the scheme is the standard one for semilinear equations. The nonlinear problem is a fixed point problem for the linear solution operator, and the estimate \eqref{eq:linest} with $s=2$ makes it a contraction on a short interval. The solution is continued step by step; the length of a step can be chosen in terms of the $H^1$ norm alone, because the nonlinear term is bounded in $H^2$ by the square of the $H^1$ norm times the $H^2$ norm. Differences of solutions are estimated by \eqref{eq:linest} with $s=1$. Uniqueness comes from an energy identity, which is available because we work with strong solutions.

We use two product estimates on the half-line, for functions with $\|u\|_{H^1},\|w\|_{H^1}\le M$:
\begin{equation}\label{eq:prod}
\bigl\||u|^2u-|w|^2w\bigr\|_{H^1}\le CM^2\|u-w\|_{H^1},\qquad\bigl\||u|^2u\bigr\|_{H^2}\le CM^2\|u\|_{H^2}.
\end{equation}
The first holds because $H^1(\mathbb R_+)$ is an algebra. For the second, the second derivative of $|u|^2u$ consists of terms such as $|u|^2u''$, bounded by $\|u\|_\infty^2\|u''\|$, and of terms with two first derivatives, bounded by $\|u\|_\infty\|u'\|_{L^4}^2$. Since $\|g\|_{L^4}^4\le\|g\|_\infty^2\|g\|^2\le2\|g\|^3\|g'\|$, the latter is at most $C\|u\|_{H^1}^{5/2}\|u\|_{H^2}^{1/2}\le C\|u\|_{H^1}^2\|u\|_{H^2}\le CM^2\|u\|_{H^2}$, because $\|u\|_{H^1}\le\|u\|_{H^2}$.

\emph{Uniqueness.} Let $u$, $w$ be strong solutions with the same data on $[0,T']$, bounded by $M$ in $H^1$, and $d=u-w$. As in the proof of Lemma~\ref{lem:lin}, $\langle d,d_{xx}\rangle$ is real, so $\frac{d}{dt}\|d\|^2=-4\im\langle d,|u|^2u-|w|^2w\rangle\le CM^2\|d\|^2$, and $d=0$ by Gronwall's inequality.

\emph{(1).} Let $R=\|u_0\|_{H^2}+C\|h\|_{C^1}$, with $C$ from \eqref{eq:bdnorms}; it bounds $\|u_0\|_{H^2}+A_2(I)[h]$ for every interval $I\subset[0,T]$ of length at most $1$. For $u\in C([0,\tau];H^2)$ let $\Lambda u$ be the strong solution, given by Lemma~\ref{lem:lin}, of the linear problem with data $(u_0,h)$ and forcing $f=-2|u|^2u$; this forcing is in $C([0,\tau];H^2)$ because $H^2(\mathbb R_+)$ is an algebra. By \eqref{eq:linest} with $s=2$ and the algebra property, exactly as in \cite[Section 4]{HM}, $\Lambda$ maps the ball of radius $2cR$ in $C([0,\tau];H^2)$ into itself and is a contraction there, if $\tau=\min\{T,1/2,c'R^{-4}\}$ with $c'$ depending only on $q$. Its fixed point is a strong solution of \eqref{eq:robin}, by the definition of $\Lambda$. It is the only one, by the uniqueness just proved.

\emph{(2).} Let $T_2$ be the supremum of the times $t\le T'$ such that a strong solution exists on $[0,t]$, and suppose $\|u(t)\|_{H^1}\le M$ for $t<T_2$. For $t_1<T_2$ the function $u(t_1+\cdot)$ is the strong solution with initial datum $u(t_1)$ and boundary datum $h(t_1+\cdot)$; the compatibility condition holds at $t_1$ because the boundary condition holds for every $t$. Lemma~\ref{lem:lin} with $s=2$ and \eqref{eq:prod} give, on an interval $[t_1,t_1+\tau]\subset[0,T_2)$,
\[
\sup_{[t_1,t_1+\tau]}\|u\|_{H^2}\le c\bigl(\|u(t_1)\|_{H^2}+C\|h\|_{C^1}\bigr)+2c\sqrt\tau\,CM^2\sup_{[t_1,t_1+\tau]}\|u\|_{H^2}.
\]
Choose $\tau$, depending only on $M$ and $q$, with $2c\sqrt\tau\,CM^2\le1/2$. Then $\sup_{[t_1,t_1+\tau]}\|u\|_{H^2}\le2c(\|u(t_1)\|_{H^2}+C\|h\|_{C^1})$. Since $[0,T_2)$ is covered by at most $T'/\tau+1$ such intervals, $\|u(t)\|_{H^2}\le K$ for all $t<T_2$, with $K$ independent of $t$. By (1), started at a time $t_1>T_2-\tau_K$, where $\tau_K>0$ depends only on $K$ and $\|h\|_{C^1}$, there is a strong solution on $[t_1,\min(t_1+\tau_K,T')]$. This interval contains $T_2$. By uniqueness it agrees with $u$ where both are defined, so together they give a strong solution on $[0,\min(t_1+\tau_K,T')]$. By the definition of $T_2$ this forces $T_2=T'$, and the solution exists on the closed interval $[0,T']$.

\emph{(3).} Let $u$ be a strong solution on $[0,T']$ with data $(u_0,h)$, bounded by $M$ in $H^1$, and let $w$ be a strong solution with data $(w_0,\tilde h)$, where $\|w_0-u_0\|_{H^1}<1$, on some interval on which $\|w\|_{H^1}\le M+1$; the forcing below is estimated with the bound $M+1$. The difference $d=u-w$ is the strong solution of the linear problem with data $(u_0-w_0,h-\tilde h)$ and forcing $-2(|u|^2u-|w|^2w)$. By \eqref{eq:linest} with $s=1$, \eqref{eq:bdnorms} and \eqref{eq:prod}, on a step $[t_1,t_1+\tau]$ whose length $\tau$ depends only on $M$ and $q$,
\[
\sup_{[t_1,t_1+\tau]}\|d\|_{H^1}\le2c\bigl(\|d(t_1)\|_{H^1}+C_{T'}\|h-\tilde h\|_{W^{1,1}(0,T')}\bigr).
\]
Here we used $\sup|f|\le\frac1{T'}\|f\|_{L^1(0,T')}+\|f'\|_{L^1(0,T')}$. Let $N$ be the number of steps needed to cover $[0,T']$, and let $\delta=\|u_0-w_0\|_{H^1}+\|h-\tilde h\|_{W^{1,1}(0,T')}$. Iterating, $\|d(t)\|_{H^1}\le C_*\delta$ with $C_*=(2c)^N(1+NC_{T'})$ (we may take $c\ge1/2$), as long as $\|w\|_{H^1}\le M+1$. If $C_*\delta\le1/2$, this gives $\|w\|_{H^1}\le M+1/2$ there. So the bound $M+1$ is never reached; by (2), $w$ exists on all of $[0,T']$, and $\sup_{[0,T']}\|u-w\|_{H^1}\le C_*\delta$.

\emph{(4).} If $u$ is a strong solution on $[0,T_0]$ with boundary datum $h$, then $\overline{u(x,T_0-t)}$ is a strong solution of the same equation, with the same real $q$, with boundary datum $\overline{h(T_0-t)}$, which is $C^1$. So (1) to (3) apply to the reversed problem.
\end{proof}

\section{Density of the generic conditions}\label{app:dense}
We show that the first two conditions of Remark~\ref{rem:hyp} hold on a dense set of data. The statements are Lemma~\ref{lem:var} and Proposition~\ref{prop:dense}; the lemma is used only in the proof of the proposition.

\emph{The idea, and how it compares with Proposition~\ref{prop:lip}.} There the data were split into a part with finitely many degrees of freedom, the zeros and norming constants, which was handled by exact algebra, and a continuous part, which was handled by a perturbation argument. The same division of labour appears here. The obstructions to being generic are finite in number: finitely many real zeros and finitely many multiple zeros, once the state has compact support. Each of them is removed by an explicit perturbation with finitely many parameters, placed far from the wall, whose effect on $\Delta$ is computed exactly (Lemma~\ref{lem:var}): it enters only through a Fourier transform of the perturbation. Everything else is continuity: a small change of the forcing, and the passage from a late state back to the initial datum, are controlled by the well-posedness statements (WP). Write $a^\sharp(k)=\overline{a(\bar k)}$ and $b^\sharp(k)=\overline{b(\bar k)}$, so that $\overline{a(-\bar k)}=a^\sharp(-k)$, and
\[
\Delta(k)=p\,a(k)\,a^\sharp(-k)-p'\,b(k)\,b^\sharp(-k),\qquad p=2k-iq,\quad p'=2k+iq .
\]

\begin{lemma}[first variation]\label{lem:var}
Let $u\in L^1(\mathbb R_+)$ vanish for $x>R$. Then $a,b,a^\sharp,b^\sharp$ and $\Delta$ are entire, and $a\,a^\sharp+b\,b^\sharp=1$. Let $\delta u\in C_c^\infty(R,\infty)$ and put
\[
J(k)=\int e^{2iky}\,\delta u(y)\,dy,\qquad\tilde J(k)=\int e^{2iky}\,\overline{\delta u(y)}\,dy .
\]
Then the derivative of $\Delta[u+s\,\delta u](k)$ with respect to the real parameter $s$ at $s=0$ is
\begin{equation}\label{eq:var}
\delta\Delta(k)=\alpha(k)J(k)+\beta(k)\tilde J(k),\qquad\beta(k)=p\,a(k)\,b(-k)+p'\,b(k)\,a(-k),\quad\alpha(k)=\overline{\beta(\bar k)} .
\end{equation}
Moreover:
\begin{itemize}
\item[(i)] If $\Delta(k_0)=\beta(k_0)=0$, then $k_0=iq/2$ or $k_0=-iq/2$. In particular $\beta\ne0$ at every real zero of $\Delta$.
\item[(ii)] At a real zero $k_0$ of $\Delta$, the real-linear map $\delta u\mapsto\delta\Delta(k_0)$ maps $C_c^\infty(R,\infty)$ onto $\mathbb C$.
\item[(iii)] A zero of $\Delta$ at $iq/2$ (when $q>0$) or at $-iq/2$ (when $q<0$) is simple.
\end{itemize}
\end{lemma}
\begin{proof}
\emph{Idea.} A perturbation placed beyond the support of $u$ sees the free Jost solution $e^{-ikx\sigma_3}$, so its effect on the data at the wall is given by a Fourier transform of the perturbation, by variation of constants. Parts (i) to (iii) are then algebra with the resulting formula.

For $x>R$ the Jost matrix is $\psi=e^{-ikx\sigma_3}$, so everything is entire in $k$, and $\psi(0,k)=\begin{pmatrix}a^\sharp&b\\-b^\sharp&a\end{pmatrix}$ has determinant $1$; for real $k$ this is the statement $\psi\in SU(2)$ of Lemma~\ref{lem:two}, with second column $(b,a)^T$, and it continues analytically. Variation of constants gives $\delta\psi(0)=-\psi(0)\int_0^\infty\psi^{-1}\,\delta Q\,\psi\,dy$ with $\delta Q=\begin{pmatrix}0&\delta u\\-\overline{\delta u}&0\end{pmatrix}$. On the support of $\delta u$, $\psi^{-1}\delta Q\,\psi=e^{iky\sigma_3}\delta Q\,e^{-iky\sigma_3}$, whose upper right entry is $e^{2iky}\delta u$. Reading off the second column,
\[
\delta a=b^\sharp J,\qquad\delta b=-a^\sharp J,\qquad\text{hence}\qquad\delta\bigl[a^\sharp(-k)\bigr]=b(-k)\,\tilde J(k),\qquad\delta\bigl[b^\sharp(-k)\bigr]=-a(-k)\,\tilde J(k).
\]
Inserting this in $\Delta$ gives \eqref{eq:var} with $\alpha(k)=p\,b^\sharp(k)a^\sharp(-k)+p'\,a^\sharp(k)b^\sharp(-k)=\overline{\beta(\bar k)}$.

(i) Put $c=a(-k_0)$, $d=b(-k_0)$, $C=a^\sharp(-k_0)$, $D=b^\sharp(-k_0)$, so $cC+dD=1$, and write $a,b$ for $a(k_0),b(k_0)$. The two equations are $paC=p'bD$ and $pad=-p'bc$. Therefore
\[
pa=pa\,(cC+dD)=c\,(paC)+D\,(pad)=c\,p'bD-D\,p'bc=0 .
\]
If $p\ne0$ then $a=0$, so $b\ne0$, and the two equations give $p'D=p'c=0$. As $c$ and $D$ cannot both vanish, $p'=0$, that is $k_0=-iq/2$. If $p=0$ then $k_0=iq/2$. Neither point is real, because $q\ne0$.

(ii) For real $k_0$ we have $\alpha=\bar\beta$ and $\tilde J=\overline{\int e^{-2ik_0y}\delta u(y)\,dy}$. If the map were not onto, there would be $\omega$ with $|\omega|=1$ and $\im(\bar\omega\,\delta\Delta(k_0))=0$ for all $\delta u$, that is,
\[
\im\int\bigl(\bar\omega\bar\beta\,e^{2ik_0y}-\omega\bar\beta\,e^{-2ik_0y}\bigr)\,\delta u\,dy=0\qquad\text{for all }\delta u\in C_c^\infty(R,\infty).
\]
Then the bracket vanishes for all $y>R$. As $\beta\ne0$ by (i), $e^{4ik_0y}=\omega^2$ for all $y>R$, so $k_0=0$. This contradicts $\Delta(0)=-iq\ne0$.

(iii) Let $q>0$ and $k_0=iq/2$, so $p(k_0)=0$ and $-\bar k_0=k_0$. Then $\Delta(k_0)=-2iq\,|b(k_0)|^2$. If this vanishes, then $b(k_0)=b^\sharp(-k_0)=0$, the second term of $\Delta$ has a double zero, and $\Delta'(k_0)=2\,a(k_0)a^\sharp(-k_0)=2|a(k_0)|^2\ne0$, because $a\,a^\sharp=1$ where $b=0$. The case $q<0$, $k_0=-iq/2$ is the same with the two terms exchanged: $\Delta(k_0)=-2iq\,|a(k_0)|^2$ and, at a zero, $\Delta'(k_0)=-2|b(k_0)|^2\ne0$.
\end{proof}

\begin{proposition}[density]\label{prop:dense}
Consider data $(u_0,h)$ with $u_0\in H^2(\mathbb R_+)$, $xu_0\in L^2$, $h$ as in \eqref{eq:hyp}, and the compatibility condition. The set of such data for which $\Delta_\infty$ has no real zeros and only simple zeros in $\mathbb C_+$ is dense, for the norm of $H^1(\mathbb R_+)$ on $u_0$ and the norm $\|\cdot\|_{\cH}$ on $h$.
\end{proposition}
\begin{plain}
Replace the forcing $h$ by one that agrees with $h$ up to a large time $T$ and is zero after time $2T$. Because $h$ decays, the two forcings differ very little. From then on the problem is the unforced one, in which the spectral function no longer moves. A small change of the solution at that late time, made far from the wall, pushes any real zeros off the axis and pulls any multiple zeros apart. Running the equation backwards turns this late change into a small change of the initial data.
\end{plain}
\begin{proof}
\emph{Idea.} The limit data are hard to reach directly, because they depend on the whole history of the forcing. So we first make the problem unforced after a finite time, at the cost of a small change of $h$ (Step 1). From then on $\Delta$ is constant, and it is the function $\Delta$ of the state at that time. By solving the equation backwards, a small change of that state is a small change of the initial datum (Step 2); here the well-posedness statements (WP) are used. It remains to perturb a state so that its $\Delta$ becomes generic, and this is done far from the wall, where Lemma~\ref{lem:var} gives the effect of a perturbation explicitly (Steps 3 to 5). Real zeros are removed by a transversality argument, which is a count of dimensions (Step 4), and multiple zeros are split by Rouch\'e's theorem (Step 5).

Fix $(u_0,h)$ and $\epsilon>0$.

\emph{Step 1: stop the forcing.} Let $\chi$ be smooth, $\chi=1$ on $[0,1]$ and $\chi=0$ on $[2,\infty)$, and put $h_T(t)=h(t)\chi(t/T)$. Then $\|h_T-h\|_{\cH}\to0$ as $T\to\infty$: the difference vanishes on $[0,T]$, the terms with $h$ and $h'$ are bounded by the tail of the integral in \eqref{eq:hyp}, and the term $h\,\chi'(t/T)/T$ contributes at most $C\int_T^{2T}|h(t)|\,dt$. Fix $T$ with $\|h_T-h\|_{\cH}<\epsilon$. For $t\ge2T$ the subtracted function $h_T\varphi$ and the force $G$ vanish, so $\Delta(\cdot;t)$ is constant by Proposition~\ref{prop:drift}(a). Hence, for any initial datum, $\Delta_\infty$ for the forcing $h_T$ is the function \eqref{eq:Delta} of the state at time $2T$.

\emph{Step 2: every nearby state is reached.} If $u$ solves \eqref{eq:robin} with data $h_T$ on $[0,2T]$, then $\overline{u(x,2T-t)}$ solves the same equation with Robin data $\overline{h_T(2T-t)}$. So the problem can be solved backwards from time $2T$, and (WP), applied to the reversed problem, shows that the map from the state at time $2T$ back to the state at time $0$ is locally Lipschitz in the norm of $H^1(\mathbb R_+)$, on states in $H^2$ that satisfy the homogeneous Robin condition. Let $s$ be the state at time $2T$ for the data $(u_0,h_T)$. There is $\eta>0$ such that every state $\tilde s\in H^2(\mathbb R_+)$ with $\|\tilde s-s\|_{H^1}<\eta$, satisfying the homogeneous Robin condition, comes from an initial datum $\tilde u_0$ with $\|\tilde u_0-u_0\|_{H^1}<\epsilon$. If $x\tilde s\in L^2$, then $x\tilde u_0\in L^2$, by the weight estimate of Lemma~\ref{lem:apriori} for the reversed problem, and if $\tilde s\in H^2$ satisfies the homogeneous Robin condition, then the reversed solution is a strong solution, by (WP), so $\tilde u_0\in H^2$ and $(\tilde u_0,h_T)$ satisfies the compatibility condition, since the boundary condition holds at every time. The states constructed in Steps 3 to 5 differ from $s$ by a smooth cut-off and by smooth functions of compact support, so they are in $H^2$ with $x\tilde s\in L^2$. It remains to find such an $\tilde s$ for which $\Delta[\tilde s]$ has the two properties.

\emph{Step 3: compact support.} Multiply $s$ by a cut-off equal to $1$ on $[0,R]$ and to $0$ on $[R+1,\infty)$. For large $R$ the result $s_1$ is within $\eta/3$ of $s$, and it has the same values near the wall. By Lemma~\ref{lem:var}, $\Delta[s_1]$ is entire. It equals $2k+O(1)$ in $\Cp$, so it has finitely many zeros there, each of finite order.

\emph{Step 4: remove the real zeros.} The idea is a count of dimensions. A real zero is a real number $k$ with $\Delta(k)=0$, which is two real equations for one real unknown. If we add $m$ real parameters $c$, the solutions $(c,k)$ form a set of dimension $m+1-2=m-1$, provided the equations are independent (this is the transversality). Its shadow in the space $\mathbb R^m$ of parameters then has dimension at most $m-1$, so almost every $c$ is not in it, and for such $c$ there is no real zero. The details are as follows.

\emph{(a) The parameters.} Let $k_1,\dots,k_n$ be the real zeros of $\Delta[s_1]$; they are finitely many by Step 3. By Lemma~\ref{lem:var}(ii) the real-linear map $\delta u\mapsto\delta\Delta(k_j)$ maps $C_c^\infty(R+1,\infty)$ onto $\mathbb C$. So for each $j$ we can choose two functions in $C_c^\infty(R+1,\infty)$ whose images under this map are linearly independent over $\mathbb R$. Call the $m=2n$ functions $g_1,\dots,g_m$, and put
\[
F(c,k)=\Delta\Bigl[s_1+\sum_{l=1}^mc_lg_l\Bigr](k),\qquad c\in\mathbb R^m,\ k\in\mathbb R .
\]
We regard $F$ as a map into $\mathbb C=\mathbb R^2$. It is real-analytic, because the Jost solutions depend analytically on the potential in $L^1$ and on $k$.

\emph{(b) Transversality.} By Lemma~\ref{lem:var}, $\partial F/\partial c_l(0,k_j)=\delta\Delta(k_j)[g_l]$. By the choice of the $g_l$, the derivative $D_cF(0,k_j)$, a real $2\times m$ matrix, has rank $2$. By continuity there are $\epsilon_1>0$ and open intervals $I_j\ni k_j$ such that $D_cF$ has rank $2$ on $\{|c|<\epsilon_1\}\times I_j$, for every $j$.

\emph{(c) All real zeros stay in the intervals $I_j$.} Outside $\bigcup_jI_j$ the function $\Delta[s_1]$ has no real zeros, and $|\Delta[s_1](k)|\ge|k|$ for large $|k|$; so $|\Delta[s_1](k)|\ge\kappa(1+|k|)$ there, for some $\kappa>0$. On the other hand $|F(c,k)-\Delta[s_1](k)|\le C|c|(1+|k|)$ for real $k$, because $a$ and $b$ depend Lipschitz continuously on the potential in $L^1$, uniformly in real $k$. After decreasing $\epsilon_1$, we get $F(c,k)\ne0$ for $|c|<\epsilon_1$ and $k\notin\bigcup_jI_j$.

\emph{(d) The zero set and its shadow.} Let $Z=\{(c,k):|c|<\epsilon_1,\ k\in\mathbb R,\ F(c,k)=0\}$. By (c), $Z$ lies in the set where, by (b), the full derivative of $F$ has rank $2$. By the implicit function theorem, $Z$ is a $C^1$ manifold of dimension $(m+1)-2=m-1$. The projection $(c,k)\mapsto c$ is a smooth map from $Z$ into $\mathbb R^m$, and the image of a manifold of dimension $m-1$ under a $C^1$ map into $\mathbb R^m$ has Lebesgue measure zero. So there are points $c$, as close to $0$ as we wish, that are not in the image. For such $c$ there is no real $k$ with $F(c,k)=0$.

Choose such a $c$, so small that $s_2=s_1+\sum c_lg_l$ is within $\eta/3$ of $s_1$. Then $\Delta[s_2]$ has no real zeros. This persists under small perturbations of $s_2$ in $L^1$, by the argument of (c): $|\Delta[s_2](k)|\ge\kappa'(1+|k|)$ on $\mathbb R$ for some $\kappa'>0$.

\emph{Step 5: split the multiple zeros.} Let $s_2$ vanish for $x>R_2$, and let $k_0$ be a zero of $\Delta[s_2]$ in $\mathbb C_+$ of order $n\ge2$. By Lemma~\ref{lem:var}(iii), $k_0\ne\pm iq/2$, so $\beta(k_0)\ne0$ by (i). The map $\phi\mapsto\delta\Delta(k_0)[\phi]$ is then not identically zero on $C_c^\infty(R_2,\infty)$: for real $g$ we have $\tilde J=J$, and if $\delta\Delta(k_0)$ vanished on $g$ and on $ig$ then $(\alpha+\beta)J=(\alpha-\beta)J=0$, so $J=\int e^{2ik_0y}g\,dy=0$ for every real $g$, which is false. A real vector space is not a finite union of proper subspaces, so there is one $\phi$ with $\gamma(k_0):=\delta\Delta(k_0)[\phi]\ne0$ at every multiple zero $k_0$. For real $\sigma$ put $\Delta_\sigma=\Delta[s_2+\sigma\phi]=\Delta+\sigma\gamma+O(\sigma^2)$, uniformly near $k_0$. Near $k_0$, $\Delta(k)=A(k-k_0)^n(1+O(k-k_0))$ with $A\ne0$. By Rouch\'e's theorem $\Delta_\sigma$ has $n$ zeros near $k_0$ for small $\sigma\ne0$, and at each of them $|k-k_0|^n$ is comparable to $|\sigma|$. There
\[
\partial_k\Delta_\sigma(k)=nA(k-k_0)^{n-1}(1+o(1))+O(\sigma),
\]
and the first term has size $|\sigma|^{(n-1)/n}$, which is much larger than $|\sigma|$. So these zeros are simple. Simple zeros of $\Delta[s_2]$ remain simple, and no other zeros appear in $\Cp$. Take $\sigma\ne0$ so small that $\tilde s=s_2+\sigma\phi$ is within $\eta/3$ of $s_2$ and has no real zeros.

Then $\tilde s$ is within $\eta$ of $s$, it agrees with $s$ near the wall, and $\Delta[\tilde s]$ has no real zeros and only simple zeros in $\mathbb C_+$. With $\tilde u_0$ from Step 2, the data $(\tilde u_0,h_T)$ are within $\epsilon$ of $(u_0,h)$ in each component, and their $\Delta_\infty$ is $\Delta[\tilde s]$.
\end{proof}

\end{document}